%% file: Draft1.tex
\documentclass[a4paper,11pt]{article}

\newif\ifjhepformat
\IfFileExists{jheppub.sty}{\jhepformattrue\usepackage{jheppub}}{%
  \jhepformatfalse
  \usepackage[a4paper,margin=27mm,headheight=14pt]{geometry}
  \usepackage{hyperref}
}
\usepackage{adjustbox}
\usepackage{todonotes}
\usepackage{comment}
\includecomment{hideable} 
\usepackage[T1]{fontenc}
\usepackage[utf8]{inputenc}
\usepackage{lmodern}
\usepackage{pgfplots}
\usepackage{mathtools,amssymb,amsthm,bm,mathrsfs}
\usepackage{booktabs,array,microtype}
\usepackage{graphicx,subcaption,placeins}
\usepackage{tikz}
\usetikzlibrary{arrows.meta}
\hypersetup{colorlinks=true,linkcolor=blue!45!black,citecolor=blue!45!black,urlcolor=blue!45!black}
\numberwithin{equation}{section}
\allowdisplaybreaks[2]
\newcommand{\A}{\mathcal A}

\newcommand{\dd}{\mathrm d}
\newcommand{\Jreg}{\mathcal J}
\newcommand{\pFq}[5]{{}_{#1}F_{#2}\!\left(\begin{matrix}#3\\#4\end{matrix};#5\right)}
\DeclareMathOperator{\arccosh}{arccosh}

\newtheorem{theorem}{Theorem}
\newtheorem{lemma}{Lemma}

\theoremstyle{definition}

\newcommand{\papertitle}{Analytic constraints on elastic scattering amplitudes with helicity}
\newcommand{\paperabstract}{

We derive bounds on the masses and spins exchanged in four-dimensional photon and graviton scattering from analyticity, crossing symmetry, spectral positivity, and polynomial Regge boundedness. We work in a weak-coupling regime in which the amplitudes are meromorphic below a cutoff, with finitely many isolated massive levels and finite spin support at each level; a continuum is allowed above the cutoff. In the opposite-helicity channel, the maximum spin at each mass level obeys a sequential bound determined by lower-mass spins, Regge growth, and massless exchange. Crossing further requires sufficiently high-spin equal-helicity states to be accompanied by opposite-helicity states of at least the same spin at an equal or lower mass. We define the spin-$J$ threshold mass as the first mass supporting spin at least $J$. Starting at a spin fixed by Regge growth and massless exchange, the even-spin threshold masses in the opposite-helicity channel form a concave sequence, while each intervening odd-spin threshold mass is at least the average of its neighboring even-spin threshold masses. For weakly-coupled gravity satisfying two subtractions, the opposite-helicity spin-six threshold mass is at most twice the spin-four threshold mass. Under the same assumptions, the spin-four threshold mass in each elastic photon--graviton helicity channel is at least the arithmetic mean of the opposite-helicity photon-pair and graviton-pair spin-four threshold masses. We compare our bounds with two-photon data, assuming observed resonances define the relevant thresholds. Finally, we show that the leading Regge trajectory of the opposite-helicity states can grow asymptotically at most like $m_J^2=\mathcal{O}( J^\nu)$ with $\nu\approx 1.25$. }

\title{\papertitle}
\ifjhepformat
\author[a,b,c]{Yu-tin Huang}
\author[a]{Lukas W. Lindwasser}
\author[a]{Jie-da Tsai}
\affiliation[a]{Department of Physics and Center for Theoretical Physics,
National Taiwan University, Taipei 10617, Taiwan}
\affiliation[b]{Physics Division, National Center for Theoretical Sciences,
Taipei 10617, Taiwan}
\affiliation[c]{Max Planck--IAS--NTU Center for Particle Physics, Cosmology and
Geometry, Taipei 10617, Taiwan}
\abstract{\paperabstract}
\else
\author{Yu-tin Huang$^{a,b,c}$ \qquad Lukas W. Lindwasser$^a$
\qquad Jie-da Tsai$^a$}
\date{}
\fi

\begin{document}
\ifjhepformat
\maketitle
\else
\begin{titlepage}
\hypersetup{pageanchor=false}
\maketitle
\thispagestyle{empty}
\vspace{-1.2em}
\begin{center}\small
$^a$Department of Physics and Center for Theoretical Physics,\\
National Taiwan University, Taipei 10617, Taiwan\\[0.7em]
$^b$Physics Division, National Center for Theoretical Sciences,\\
Taipei 10617, Taiwan\\[0.7em]
$^c$Max Planck--IAS--NTU Center for Particle Physics, Cosmology and Geometry,\\
Taipei 10617, Taiwan
\end{center}
\vspace{1.2em}
\begin{abstract}\noindent\paperabstract\end{abstract}
\vspace{1em}
\end{titlepage}
\hypersetup{pageanchor=true}
\pagenumbering{roman}
\tableofcontents
\clearpage
\pagenumbering{arabic}
\fi
\raggedbottom

\section{Introduction}
\label{sec:intro}

Consistency of scattering amplitudes constrains both low-energy interactions and the
particles that can generate them. Analyticity, unitarity, crossing symmetry, and polynomial Regge
boundedness impose nontrivial bounds on effective field theory Wilson
coefficients~\cite{AdamsEtAl2006,deRhamEtAl2017,deRhamEtAlSpin2018,
EFThedron,CaronHuotVanDuong2021,TolleyWangZhou2021,
BellazziniEtAl2021,CaronHuotEtAl2021}. These constraints emerge from the dispersive representation of the Wilson coefficients, which are integrals over positive spectral densities. The bounds on the allowed region in the space of normalized
Wilson coefficients are then just the image of the crossing symmetry constraint on spectral densities, often referred to as null constraints.   

The same dispersive framework constrains the masses and spins of the exchanged particles. In the numerical bootstrap of the open
superstring, Berman et al.\ found evidence for a maximum spin at the
second massive level~\cite{BermanElvang} (see also~\cite{Albert:2024yap}). Analytic work then established
sequential spin and mass constraints for planar scalar
amplitudes~\cite{Berman}. For fully crossing-symmetric scalar
amplitudes, numerical studies showed how the allowed spin at the
lightest isolated level depends on the number of dispersive
subtractions~\cite{BermanElvangGeiserLin}, and the sequential
constraints were subsequently proved both with and without
gravity~\cite{BermanGeiser}. Once the spectrum contains an exchange
whose spin exceeds the bound at the first massive level, the
sequential spin constraint requires a succession of lighter exchanges
with lower spins. The sequential mass constraints bound the masses at
which higher spins first appear in terms of the corresponding masses
for lower spins. Raising the cutoff brings successively heavier levels
under these constraints, provided the narrow-resonance approximation
continues to describe them as isolated poles with finitely many spins
at each mass. If that description holds at arbitrarily high masses,
the constraints govern the entire sequence of exchanged states.

Analytic control of the low-lying spectrum allows us to formulate
optimization problems that relate several mass levels. For example,
one can maximize the coupling of a higher-spin resonance as a function
of the masses of the lower-spin states required by the sequential
spin constraint. Numerical studies of resonance couplings
have also connected spectral consistency to the emergence of linear
leading Regge trajectories under stronger high-energy
assumptions~\cite{LinearTrajectories}.

Much of the analytic work on sequential constraints has concerned
scalar amplitudes, including supersymmetric amplitudes whose
polarization dependence can be removed to leave a common scalar
function. For particles with helicity, one encounters several distinct spectral
densities organized by the selection rules of the external quantum numbers, here helicity,  while
crossing relates the corresponding amplitudes. Resolving these
channels can therefore constrain both the spectrum within each
channel and the relation between the spectra seen by different
polarizations. A similar setup was studied recently in the context of gravitational scattering with global
symmetries: resolving the exchanged quantum numbers gives restrictions
on which spectral sectors can be absent, with the strength of the
conclusions depending on the high-energy
assumptions~\cite{ColoredGravity,GravitationalCompleteness,
HighEnergyCompleteness,HalfCompleteness}. 

We consider elastic four-photon and graviton scattering in four
dimensions. The external helicities are $\pm h$, with $h=1$ for
photons and $h=2$ for gravitons. The amplitudes with two positive and
two negative helicities (MHV) probe two distinct exchange channels related by
crossing. For equal incoming helicities ($++$), Bose symmetry permits only even spins. For opposite
incoming helicities ($+-$), all integer spins $J\geq 2h$ are allowed. We work at weak coupling and assume finitely many isolated massive
levels below a cutoff $\Lambda$, with finitely many spins at each
level. Above $\Lambda$ the spectrum may include a continuum. In
addition to analyticity and crossing, we assume that at fixed negative
momentum transfer $t$ the amplitude satisfies
$\mathcal A(s,t)/s^\alpha\to0$ as $|s|\to\infty$, for a non-negative
integer $\alpha$. The Regge exponent and the massless exchanges
determine how many subtractions enter the dispersion relations.

Our first result bounds the maximum spin at each successive mass level
in the $+-$-channel. Let $m_n^X$ be the mass of the $n$th isolated
level in channel $X$ and $J_n^X$ its maximum spin. After subtracting
the $+-$ poles below mass $m$, define
\begin{equation}
 \mathcal J(m)=1+\max\bigl(\{\alpha-1,J_0\}\cup
             \{J_p^{+-}:m_p^{+-}<m\}\bigr),
 \qquad
 \mathcal L(m)=2\left\lceil\frac{\mathcal J(m)}2\right\rceil ,
 \label{eq:thresholdintro}
\end{equation}
where $J_0=2$ in the presence of graviton exchange and $J_0=0$
otherwise. The sequential spin constraint is
\begin{equation}
 J_n^{+-}\leq\mathcal L(m_n^{+-}).
 \label{eq:SSCintro}
\end{equation}
At the first massive level the upper bound is $\mathcal L(0)$.
For $\alpha=2$ this is two without gravity and four with gravity. In general, the maximum spin at each massive level in the $+-$-channel is
constrained by the spins exchanged at lower masses. In particular,
for every even $J\geq\mathcal L(0)$, a state of spin greater than $J$
can appear only if a spin-$J$ state already occurs at a lower mass.
The first appearances of even spins are therefore strictly ordered
in mass, as in fully crossing-symmetric scalar
scattering~\cite{BermanGeiser}. The intervening odd spins may be
skipped. In four-graviton scattering the helicity selection rule also requires
$J\geq4$, so the first massive level in the $+-$-channel, if present,
has maximum spin four. 

Crossing relates the order in which spins appear in the two channels.
For an equal-helicity level with $J_n^{++}\geq\mathcal L(0)$, we find
\begin{equation}
 J_n^{++}\leq\max_{p:\,m_p^{+-}\leq m_n^{++}}J_p^{+-}.
 \label{eq:crossintro}
\end{equation}
Thus the $+-$-channel must already have reached spin $J_n^{++}$
by mass $m_n^{++}$. Since the spins in the $++$-channel are even,
\eqref{eq:SSCintro} and \eqref{eq:crossintro} together require an
opposite-helicity exchange of the same spin at an equal or lower
mass. Crossing enforces this ordering even when different particles
couple to the two channels.

The asymmetry between the constraints on the $++$ and $+-$ spectra stems from the structure of the crossing relations. Suitable linear combinations of Wilson coefficients isolate the dispersive contribution from either channel. Crossing symmetry relates the $+-$ combinations among themselves, whereas it relates the $++$ combinations to those in the $+-$ channel.

Our next result constrains the spacing of the masses at which higher
spins appear. Let $\sqrt{\tau_\ell^X}$ denote the spin-$\ell$
threshold in the $X$-channel for $X=++,+-$, the lightest mass supporting spin at least $\ell$. We set $\sqrt{\tau_\ell^X}=\Lambda$ when the channel has no such exchange below the cutoff. For
$\mathcal L(0)\leq\ell<\ell'<\ell''$ with $\ell$ and $\ell''$ even,
we obtain
\begin{equation}
 \sqrt{\tau_{\ell'}^{+-}}
 \geq \vartheta\sqrt{\tau_\ell^{+-}}
      +(1-\vartheta)\sqrt{\tau_{\ell''}^{+-}},
 \qquad
 \vartheta=\frac{\ell''-\ell'}{\ell''-\ell}.
 \label{eq:massintro}
\end{equation}
The even-spin thresholds therefore form a concave sequence starting
at $\mathcal L(0)$. Each intervening odd-spin threshold is at least
the average of its two neighboring even-spin thresholds. For photons
without gravity and $\alpha=2$, the first such inequality reads
\begin{equation}
 \sqrt{\tau_3^{+-}}\geq
 \frac{\sqrt{\tau_2^{+-}}+\sqrt{\tau_4^{+-}}}{2}.
 \label{eq:photonmassintro}
\end{equation}
For even $\ell\geq\mathcal L(0)$, helicity ordering also gives
$\tau_\ell^{+-}\leq\tau_\ell^{++}$.

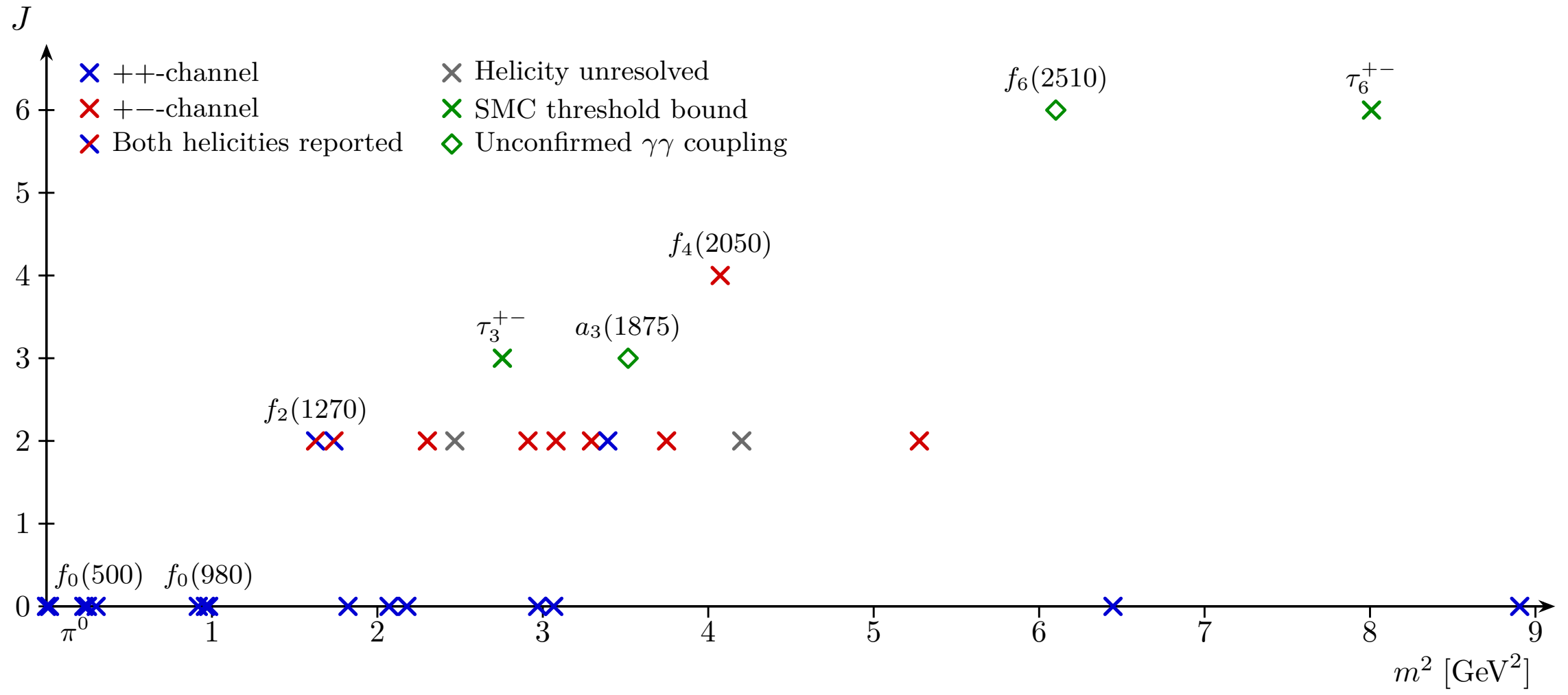
\begin{figure}
    \centering
    \begin{adjustbox}{max width=\linewidth}
\input{figures/Experimentalplot}
  \end{adjustbox}
    \caption{A Chew--Frautschi plot of resonances less than $\sim 3 \text{ GeV}$ with an observed two photon decay rate, resolved into $++$- and $+-$-channels when possible. The green $\times $'s indicate respectively the lower bound on the spin-three threshold and the upper bound on the spin-six threshold predicted by the sequential mass constraint using the $f_2(1270)$ and $f_4(2050)$ resonances as spin-two and -four $+-$-channel thresholds, respectively. The green $\diamond$'s are the lightest observed spin-three and spin-six resonances that could decay into two photons, consistent with both bounds.}
    \label{fig:experiment}
\end{figure}

With gravity and $\alpha=2$, the ordinary mass inequality starts at
spin-four. We obtain an additional bound by extending the
interpolation to zero momentum transfer. The fixed-negative-transfer
Regge bound and convergence of the positive angular sums imply that
the massive forward moments are finite at every order $2+\epsilon$
with $\epsilon>0$. Taking $\epsilon\to 0$ in the resulting
threshold inequality gives
\begin{equation}
 \tau_6^{+-}\leq4\tau_4^{+-}.
 \label{eq:gapintro}
\end{equation}
In particular, if the $+-$-channel first reaches spin-four at mass
$m_4$ and $\Lambda>2m_4$, it must contain a spin-six exchange of
mass at most $2m_4$. Here \eqref{eq:gapintro} supplies the mass
bound and \eqref{eq:SSCintro} fixes the spin at the first level
to reach six.

The spin and mass bounds use positivity in different ways. Large
inverse-mass moments isolate the lightest remaining pole, and angular
derivatives detect the highest spin in its residue. For the spin
bound, crossing introduces a contribution from the other helicity
channel whose sign can be fixed. For the mass bound, the thresholds
control the convergence of positive partial-wave sums. Log-convexity
of the diagonal Wigner functions at imaginary scattering angles then
allows us to interpolate between their convergence domains using
H\"older's inequality.

Finally, we consider elastic photon--graviton scattering. Positivity
of the spectral matrix bounds its off-diagonal entry for
$\gamma\gamma\to gg$ in terms of the opposite-helicity photon-pair and
graviton-pair spectral densities. Crossing turns this into a mass
bound in each elastic photon--graviton helicity channel. With
$\alpha=2$ and $G>0$, the spin-four case of
Theorem~\ref{thm:mixedspinorder} reads
\begin{equation}
 \sqrt{\tau_4^{1,\pm2}}\geq
 \frac{\sqrt{\tau_4^{1,+-}}+\sqrt{\tau_4^{2,+-}}}{2}.
 \label{eq:mixedintro}
\end{equation}
The two signs on the left correspond to the incoming helicity pairs
$(+1,+2)$ and $(+1,-2)$, and the two thresholds on the right correspond to $+-$-channel thresholds in the four-photon and -graviton amplitudes, respectively. Their spin-four thresholds can differ, but
both are bounded below by the arithmetic mean of the spin-four
thresholds for $\gamma\gamma$ and $gg$ on the right. This bound
holds with the same finite-cutoff convention as \eqref{eq:massintro}.
More generally, the Theorem bounds the mixed spin-$\ell'$ threshold
using a photon-pair threshold of even spin $\ell$ and a graviton-pair
threshold of even spin $\ell''$, for any $\ell,\ell''\geq4$ with
$\ell+\ell''=2\ell'$.

Any particle, such as the neutral pion $\pi^0$ or Higgs $H^0$, that has a decay rate into two photons contributes as an exchange in the four-photon scattering amplitude. Figure \ref{fig:experiment} shows all particles/resonances with mass less than 2300 MeV we have observed with a two-photon decay rate, which includes particles with spin up to 4 \cite{PDG2024}. When the data are available, the particular scattering channel can be resolved \cite{Belle2009Pi0Pi0, DaiPennington2014}. The sequential spin and mass constraints are derived assuming the exchanged states are narrow resonances. In applying our theorems to the real world, where resonances are not narrow, we see the observed resonances are nevertheless consistent with the analytic constraints. In particular, the first spin-two resonance $f_2(1270)$ has both $+-$- and $++$-channel contributions, consistent with $\tau_2^{+-}\leq \tau_2^{++}$, and there is a spin-two $+-$-channel resonance before any spin-four resonance. Furthermore, our theorems yield a prediction for the mass of the first spin-three state, if it exists, that decays into two photons. The sequential mass constraint \eqref{eq:photonmassintro} provides a lower bound on the spin-three threshold $\tau_3^{+-}\gtrsim 2.76 \text{ GeV}^2$, assuming $f_2(1270)$ and $f_4(2050)$ are at the spin-two and spin-four thresholds.  The sequential mass constraints also provides an upper bound on the spin-six threshold $\tau_6^{+-}\lesssim 8.01\text{ GeV}^2$. The lightest spin-three and spin-six resonances with the right quantum numbers to decay into two photons are respectively $a_3(1875)$ and $f_6(2510)$, consistent with these bounds.

Section~\ref{sec:setup} develops the ingredients used in the following Sections from the analytic assumptions and dispersion relations of four-photon or -graviton amplitudes.
Sections~\ref{sec:SSCs} and~\ref{sec:SMC} derives the sequential spin and mass
constraints in this setting and tests them numerically. Section~\ref{sec:mixedamplitudes} derives the mixed photon--graviton bound. Section~\ref{sec:Stringamplitudes} illustrates the results by comparing with the exchanged states appearing in photon/graviton string amplitudes. Section~\ref{sec:experimental} compares the sequential spin and mass constraints with experimental data. Section~\ref{sec:regge-helicity-asymptotic} derives an asymptotic bound on the growth of the Regge trajectory in the $+-$-channel in four-photon and -graviton amplitudes. Section~\ref{sec:conclusions} discusses the implications and open questions.

\section{Elastic four-photon and -graviton amplitudes and dispersion relations}
\label{sec:setup}
In this Section we set up the assumptions and ingredients necessary to prove the sequential spin and mass constraints of the massive spectrum in four-photon or -graviton scattering in Sections \ref{sec:SSCs} and \ref{sec:SMC}.   
\subsection{Kinematics and partial-wave decompositions}

We consider elastic scattering amplitudes where all external states are either identical photons or gravitons in four dimensions, with helicities $\pm h$ and $h=1,2$, respectively. In all formulas below, we leave $h$ unspecified, specializing to photons or gravitons when necessary. All momenta and helicity labels on the amplitudes are taken incoming. With
the mostly-plus metric, our Mandelstam variables are
\begin{equation}
 s=-(p_1+p_2)^2,\qquad t=-(p_1+p_4)^2,\qquad
 u=-(p_1+p_3)^2,\qquad s+t+u=0.
 \label{eq:mandelstam}
\end{equation}
In the center-of-mass frame,
\begin{equation}
 s=4E^2,\qquad t=-\frac{s}{2}(1-\cos\theta),\qquad
 z\equiv\cos\theta=1+\frac{2t}{s}.
 \label{eq:COM}
\end{equation}
The explicit momenta, spinors, and index conventions are collected in Appendix~\ref{app:kinematics}.

Little-group covariance fixes the polarization factors of the three
crossing-related elastic amplitudes:
\begin{subequations}
\begin{align}
 \A^h_{++--}(s,t)&=([12]\langle34\rangle)^{2h}f(t,u),\\
 \A^h_{+--+}(s,t)&=([14]\langle23\rangle)^{2h}f(u,s),\\
 \A^h_{+-+-}(s,t)&=([13]\langle24\rangle)^{2h}f(s,t),
 \label{eq:helicityamps}
\end{align}
\end{subequations}
where Bose symmetry gives $f(x,y)=f(y,x)$. In our spinor frame
$[12]\langle34\rangle=-s$, and the other polarization factors similarly
give even powers of $t$ and $u$. Here the helicities as well as Mandelstam variables are defined with respect to incoming momentum. 

These amplitudes admit a partial-wave expansion separating contributions of definite total angular momentum $J$. We write $d^J_{\lambda',\lambda}(z)$ for the usual Wigner $d$-matrix element evaluated at an angle with cosine $z=\cos(\theta)$. With this convention,
\begin{subequations}
\begin{align}
 \A^h_{++--}(s,t)
 &=\sum_{\substack{J\ge0\\J\ \mathrm{even}}}
       8\pi(2J+1)a_J^{++}(s)d^J_{0,0}(z),\label{eq:partialwavesa}\\
 \A^h_{+--+}(s,t)
 &=\sum_{J\ge2h}8\pi(2J+1)a_J^{+-}(s)
       (-1)^{J-2h}d^J_{2h,-2h}(z),\label{eq:partialwavesb}\\
 \A^h_{+-+-}(s,t)
 &=\sum_{J\ge2h}8\pi(2J+1)a_J^{+-}(s)d^J_{2h,2h}(z).
 \label{eq:partialwavesc}
\end{align}
\end{subequations}
The two partial-wave coefficients $a_J^{++}(s)$ and $a_{J}^{+-}(s)$ define the two independent channels amongst the three amplitudes. The partial-wave coefficients of $\mathcal{A}_{+--+}(s,t)$ and $\mathcal{A}_{+-+-}(s,t)$ are related by $(t,u)$ crossing symmetry. The helicity configurations in \eqref{eq:partialwavesa} and \eqref{eq:partialwavesc} translate to scattering processes with $a,b\rightarrow a,b$ quantum numbers. This admits a forward limit and unitarity implies, among other things, that the imaginary parts of these partial-wave coefficients are non-negative, i.e. 
\begin{equation}
 \rho_J^{++}(s)\equiv\operatorname{Im}a_J^{++}(s)\ge0,
 \qquad
 \rho_J^{+-}(s)\equiv\operatorname{Im}a_J^{+-}(s)\ge0.
 \label{eq:unitarity}
\end{equation}
 These are known as \textit{spectral densities}, encoding the spectrum of states/resonances and thresholds that can appear in the scattering amplitudes. 
 In general these spectral densities should be understood as distribution-valued, and so the positivity \eqref{eq:unitarity} condition is more technically about the positivity of weighted averages.
\subsection{Analyticity and spectral assumptions}
\label{ssec:analyticity1}
We work in a weak-coupling approximation in which the amplitudes are assumed meromorphic below a cutoff $\Lambda^2$, with a finite number of prescribed simple poles describing a set of isolated particle states exchanged in the scattering process. 

Above $\Lambda^2$, we assume that the scattering amplitudes are polynomially bounded in the Regge limit. We pick a non-negative integer $\alpha$ such that, for fixed $t<0$,
\begin{equation}
 \lim_{|s|\to\infty}\frac{\A^h_{\lambda_1\lambda_2\lambda_3\lambda_4}(s,t)}{s^\alpha}=0.
 \label{eq:Regge}
\end{equation}
The usual choice is $\alpha=2$, but we leave it unspecified for the purposes of generality.

Throughout the manuscript, in each channel $X=++,+-$ we use the parameters $m_p^X$, $J_p^X$, and $\tau_\ell^X$, to characterize the sub-cutoff isolated states. 
\begin{itemize}
\item $m_p^X$: For each channel there are isolated states with $n^X$ distinct masses below the cutoff $\Lambda$, labeled by an integer $1\leq p\leq n^X$, such that $m_1^X<m_2^X<\cdots<m_{n^X}^X<\Lambda$. $m_0^X$ denotes a non-zero mass smaller than any isolated state in the $X$-channel, i.e. $m_0^X<m_1^X$.
\item $J_p^X$: At each mass there can be finitely many states with spins $J\leq J_p^X$, where $J_p^X$ is the maximum spin exchanged at that mass.
\item $\tau^X_\ell$: We define the $X$-channel spin-$\ell$ \textit{threshold} $\tau_\ell^X$ to be the minimum squared mass $(m_p^X)^2$ in the $X$-channel with a maximum spin $J_p^X\geq \ell$. If no integer $p$ satisfies this condition, then $\tau^X_\ell=\Lambda^2$. As a sequence in $\ell$, $\tau^X_\ell$ is non-decreasing.

\item $m^{X}$: We will often consider IR truncated spectrum, where states in channel $X$ with mass smaller than $m^{X}$ are subtracted.  
\end{itemize}
\begin{figure}
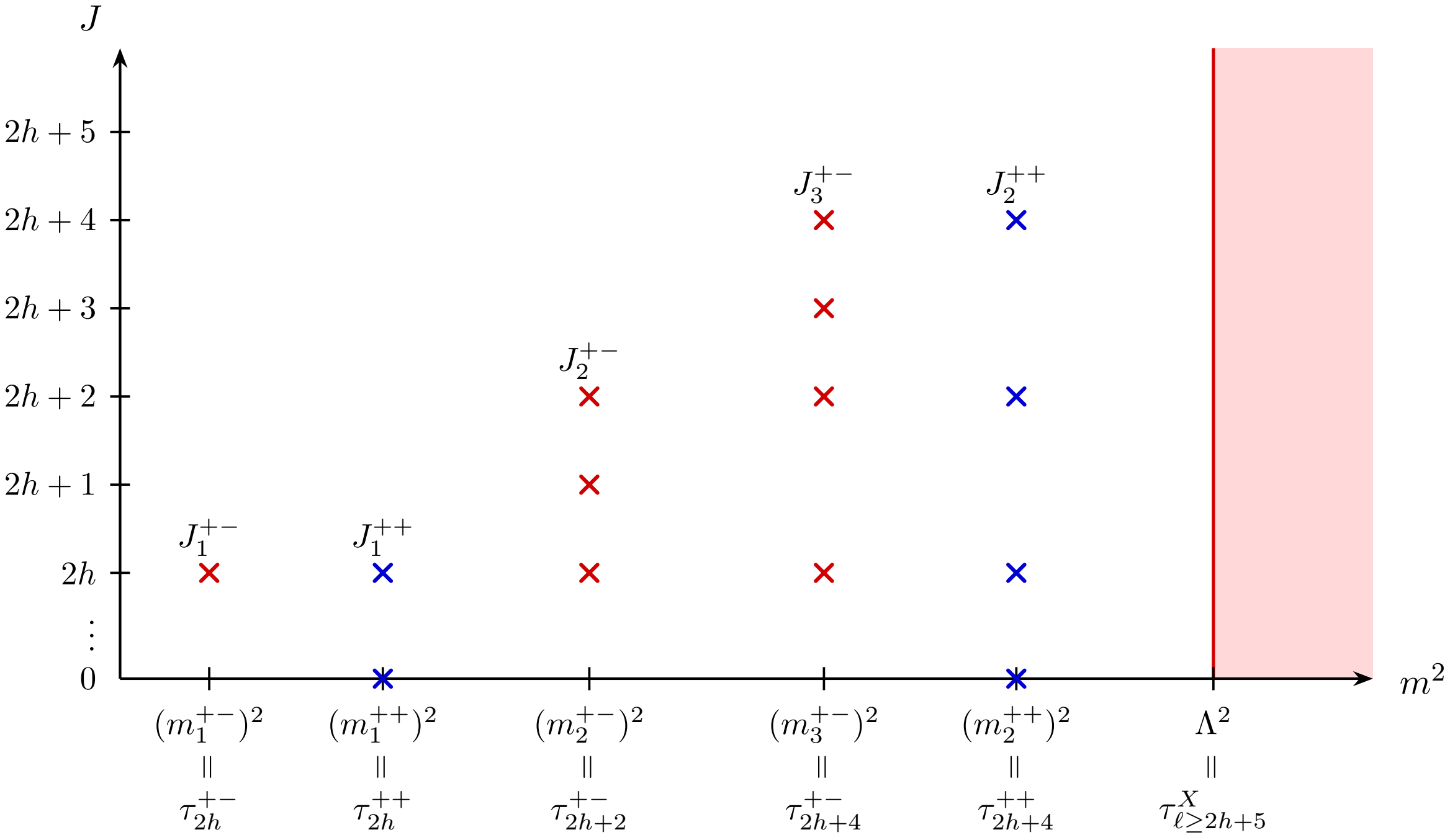

    \centering
    \setlength{\abovecaptionskip}{0pt}
    \include{figures/ChewFrautschi}
    \caption{An example of a Chew--Frautschi plot for a set of weakly-coupled isolated states.}
    \label{fig:chewfrautschi}
\end{figure}
Depending on the scattering channel there are different allowed spins. We denote $\mathcal{S}_X$ to be the set of allowed spins in the $X$-channel, with  
\begin{equation}
 \mathcal S_{++}=\{0,2,4,\ldots\},\qquad
 \mathcal S_{+-}=\{2h,2h+1,2h+2,\ldots\}.
\end{equation}
The isolated states contribute to the spectral densities $\rho_J^X(s)$ as Dirac $\delta$-functions, with the following convention
\begin{equation}
 8\pi(2J+1)\rho_J^X(s)
 =\pi\sum_{p=1}^{n^X}(m_p^X)^{2+4h}
       (g_{p,J}^X)^2\delta\bigl(s-(m_p^X)^2\bigr),
 \qquad s<\Lambda^2,
 \label{eq:spectralpoles}
\end{equation}
where $g_{p,J}^X=0$ outside $J\in\mathcal S_X$ or above the maximum spin $J_p^X$. Positivity \eqref{eq:unitarity} requires that all $(g_{p,J}^X)^2\geq 0$, and by assumption we require $(g_{p,J_p^X}^X)^2>0$. These Dirac $\delta$-function supported contributions to the spectral densities are due to simple poles in the amplitudes. For example,
\begin{subequations}
\begin{align}
 \A^h_{++--}(s,t)\bigg|_{s\to (m_p^{++})^2}&\sim
 \frac{(m_p^{++})^{2+4h}}{(m_p^{++})^2-s}
 \sum_{\substack{J=0\\J\ \mathrm{even}}}^{J_p^{++}}
       (g_{p,J}^{++})^2d^J_{0,0}\!\left(1+\frac{2t}{(m_p^{++})^2}\right),\\
 \A^h_{+--+}(s,t)\bigg|_{s\to (m_p^{+-})^2}&\sim
 \frac{(m_p^{+-})^{2+4h}}{(m_p^{+-})^2-s}
 \sum_{J=2h}^{J_p^{+-}}(g_{p,J}^{+-})^2(-1)^{J-2h}
       d^J_{2h,-2h}\!\left(1+\frac{2t}{(m_p^{+-})^2}\right)\\
 \A^h_{+-+-}(s,t)\bigg|_{s\to (m_p^{+-})^2}&\sim
 \frac{(m_p^{+-})^{2+4h}}{(m_p^{+-})^2-s}
 \sum_{J=2h}^{J_p^{+-}}(g_{p,J}^{+-})^2
       d^J_{2h,2h}\!\left(1+\frac{2t}{(m_p^{+-})^2}\right).
 \label{eq:poleresidues}
\end{align}
\end{subequations}
The extra powers of $m_p^X$ in the numerators is a convention we adopt to be consistent with three-point gluing. The couplings $g_{p,J}^X$ therefore have mass dimension $[\text{mass}]^{-2h}$.

We also allow possible massless exchanges relevant to these helicity amplitudes. These include an exchange from a graviton, a dilaton/axion, and a contribution from an $R^3$ interaction in the case when $h=2$. In terms of the function $f(t,u)$, these contributions look like,
\begin{equation}
 f(t,u)=8\pi G\frac{s^{4-2h}}{stu}
       -\frac{\beta_\phi^2}{s}
       +\delta_{h,2}\beta_{R^3}^2\frac{tu}{s}+\cdots.
 \label{eq:lowenergyexpansion}
\end{equation}
After the helicity factor in \eqref{eq:helicityamps} is included, the latter two contributions are polynomial in the center-of-mass Mandelstam representation. For photon scattering ($h=1$), we may have $G=0$ or $G>0$. We denote the maximum spin of the massless exchanges as $J_0$, and set $J_0=0$ and $J_0=2$ when $G=0$ and $G>0$, respectively.

For the purposes of this manuscript, it will be useful to define amplitudes where massless and all $X$-channel isolated state exchanges are subtracted from the physical amplitudes below some chosen scale $m^{X}<\Lambda$, for each $X=++,+-$.  This subtraction should be done in a crossing symmetry compatible way. The resulting amplitudes, denoted $\A^h(s,t;m^{++},m^{+-})$, obey
\begin{equation}
 \A^h_{++--}(s,t;m^{++},m^{+-})=\A^h_{+--+}(t,s;m^{++},m^{+-})=\A^h_{+-+-}(u,t;m^{++},m^{+-}).
 \label{eq:subtractedcrossing}
\end{equation}

More precisely, denote the residues of an exchange in $++$- and $+-$-channel at mass $m_p^{++}$ and $m_p^{+-}$ respectively as
\begin{subequations}
    \begin{align}
    R^0_p(x)&=\sum_{\substack{J=0\\J\text{ even}}}^{J_p^{++}}(g_{p,J}^{++})^2d_{0,0}^J\!\left(1+\frac{2x}{(m_p^{++})^2}\right),\\
 \widetilde R_p^h(x)&=\sum_{J=2h}^{J_p^{+-}}(g_{p,J}^{+-})^2
        (-1)^{J-2h}d^J_{2h,-2h}\!\left(1+\frac{2x}{(m_p^{+-})^2}\right),\\
        R_p^h(x)&=\sum_{J=2h}^{J_p^{+-}}(g_{p,J}^{+-})^2
           d^J_{2h,2h}\!\left(1+\frac{2x}{(m_p^{+-})^2}\right). 
\end{align}
\label{eq:subtractionresidues}
\end{subequations}
The subtracted amplitude in \eqref{eq:subtractedcrossing} then takes the form
\begin{align}
 \A^h_{++--}(s,t;m^{++},m^{+-})
 &=\A^h_{++--}(s,t)-8\pi G\frac{s^3}{tu}\nonumber\\
 &\quad-\frac12\sum_{m_p^{+-}<m^{+-}}(m_p^{+-})^{2+4h}
  \left[\frac{R_p^h(u)+\widetilde R_p^h(s)}{(m_p^{+-})^2-t}
       +\frac{R_p^h(t)+\widetilde R_p^h(s)}{(m_p^{+-})^2-u}\right]\nonumber\\
       &\quad -\frac{1}{2}\sum_{m_p^{++}<m^{++}}(m_p^{++})^{2+4h}\frac{R_p^0(t)+R_p^0(u)}{(m_p^{++})^2-s}.
 \label{eq:fullsubtraction}
\end{align}
On the pole $t=(m_p^{+-})^2$, the two terms in the first numerator agree by the Wigner reflection identity and $s+t+u=0$; the same is true for the second numerator on $u=(m_p^{+-})^2$. The factor of one-half therefore gives exactly the required residue subtraction. Averaging the two off-pole expressions makes the $t\leftrightarrow u$ symmetry manifest. Similar comments can be made about the pole $s=(m_p^{++})^2$. The other two subtracted amplitudes are obtained by crossing. Note that dilaton exchanges or contributions from higher dimensional three-point operators are not subtracted since they do not contribute to low energy poles. 

Subtracting an exchange of a spin $J$ state introduces polynomial growth of order $s^J$. Thus the Regge behavior of the pole-subtracted amplitudes is controlled by the subtraction terms,
\begin{equation}
 \frac{\A^h_{++--}(s,t;m^{++},m^{+-})}{s^{\Jreg(m^{++},m^{+-})}}\longrightarrow0,
 \qquad
 \frac{\A^h_{+-+-}(s,t;m^{++},m^{+-})}{s^{\Jreg(m^{++},m^{+-})}}\longrightarrow0,
 \qquad |s|\to\infty,\quad t<0,
 \label{eq:subRegge}
\end{equation}
with $\Jreg(m^{++},m^{+-})$ defined as
\begin{equation}
\label{eq:mathcalJmdefn}
 \Jreg(m^{++},m^{+-})=1+\max\bigl(\alpha-1,J_0,
                  \{J_p^{X}:m_p^{X}<m^{X}, X=(++),(+-)\}\bigr)\,.
\end{equation}
For $\A_{+--+}$, the graviton contribution grows with $t$ instead of $s$ and hence the corresponding sufficient order is
\begin{equation}
 \Jreg'(m^{++},m^{+-})=1+\max\bigl(\alpha-1,\{J_p^{X}:m_p^{X}<m^{X}, X=(++),(+-)\}\bigr)\leq \mathcal{J}(m^{++},m^{+-}).
 \label{eq:subReggeprime}
\end{equation}

Once we subtract all massless exchanges that contribute as simple poles, the amplitudes admit low-energy Taylor series expansions in the Mandelstam invariants around $s,t=0$.  We therefore write,
\begin{subequations}
\begin{align}
 \A^h_{++--}(s,t;m^{++},m^{+-})&=\sum_{k\ge0}\sum_{q=0}^k
                 a^{(++)}_{k,q}(m^{++},m^{+-})s^{k-q}t^q,\\
 \A^h_{+--+}(s,t;m^{++},m^{+-})&=\sum_{k\ge0}\sum_{q=0}^k
                 \widetilde a^{(+-)}_{k,q}(m^{++},m^{+-})s^{k-q}t^q,\\
 \A^h_{+-+-}(s,t;m^{++},m^{+-})&=\sum_{k\ge0}\sum_{q=0}^k
                 a^{(+-)}_{k,q}(m^{++},m^{+-})s^{k-q}t^q.
 \label{eq:lowenergycoeffs}
\end{align}
\end{subequations}
The Taylor coefficients depend on the Wilson coefficients of the low-energy effective field theory and include terms proportional to $\beta_\phi^2$ and $\beta_{R^3}^2$. When we discuss properties of these Wilson coefficients that do not depend on the subtraction points $m^X$, or when the context is clear which subtraction points are being used, we will \textit{suppress} their dependence for notational convenience. For instance, in the MHV sector considered here, amplitudes with different external-leg orderings are related by crossing symmetry, implying the following relations among the corresponding Wilson coefficients: 
\begin{equation}
 a^{(+-)}_{k,k-q}=a^{(+-)}_{k,q},\quad a^{(++)}_{k,k-q}=\widetilde{a}^{(+-)}_{k,q}
 \label{eq:acrossing}
\end{equation}
\subsection{Dispersion relations and auxiliary coefficients}
\label{sec:dispersion}
In this Section, we collect the technical ingredients we employ in the proofs of the sequential spin and mass constraints of sections \ref{sec:+-SSC}, \ref{sec:crosschannel}, and \ref{sec:SMC}. An important ingredient we will develop in this Section is the existence of positive auxiliary coefficients, as well as the convergence properties of their generating functions.
\subsubsection{Dispersion relations}
\begin{figure}
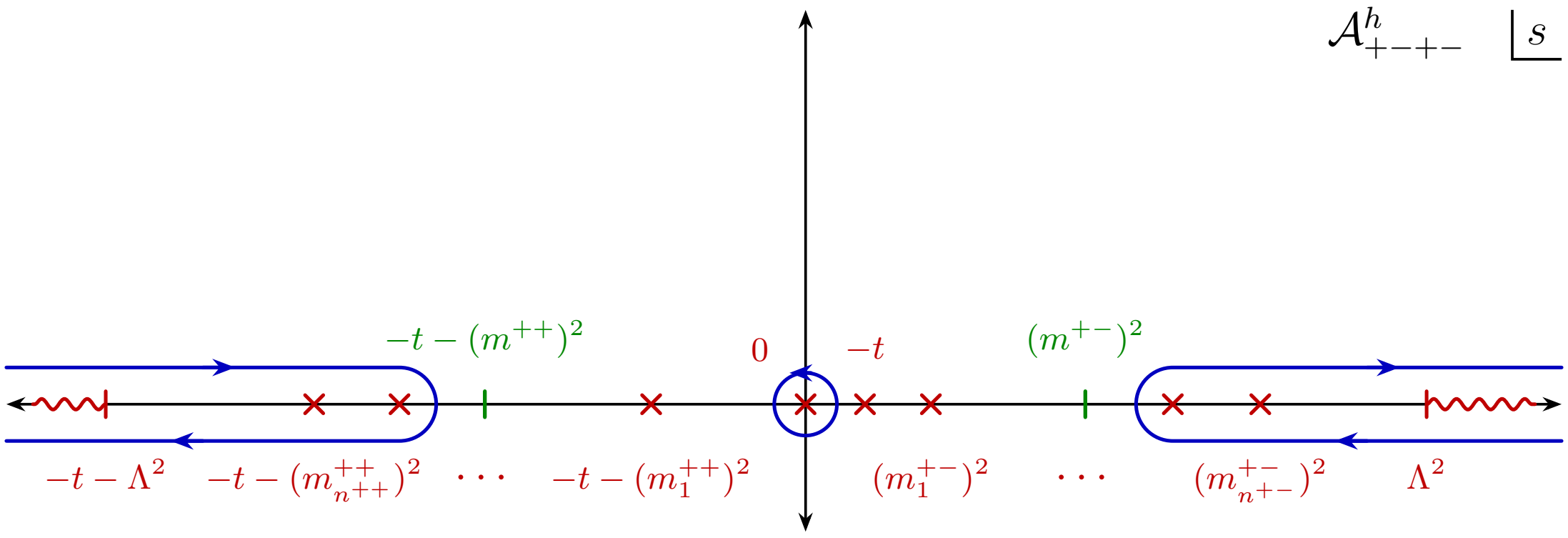

    \centering
   \include{figures/spectralplot}
    \caption{The complex $s$-plane at fixed $t<0$ for $\A^h_{+-+-}(s,t)$, with the contours and mass subtraction points used to derive \eqref{eq:+-disp}.}
    \label{fig:spectralplot}
\end{figure}
Consider the following fixed $t<0$ contour integrals enclosing $s=0$
\begin{subequations}
\begin{align}
\label{eq:++Adef}
    &A^{(++)}_\ell(t;m^{++},m^{+-})\equiv\oint_{s=0}\frac{\mathrm{d}s}{2\pi\mathrm{i}}\frac{\mathcal{A}^h_{++--}(s,t;m^{++},m^{+-})}{s^{\ell+1}}=\sum_{q'\geq0}a^{(++)}_{\ell+q',q'}t^{q'},\\
    \label{eq:~+-Adef}
    &\widetilde{A}^{(+-)}_\ell(t;m^{++},m^{+-})\equiv\oint_{s=0}\frac{\mathrm{d}s}{2\pi\mathrm{i}}\frac{\mathcal{A}^h_{+--+}(s,t;m^{++},m^{+-})}{s^{\ell+1}}=\sum_{q'\geq0}\widetilde{a}^{(+-)}_{\ell+q',q'}t^{q'},\\
    \label{eq:+-Adef}
    &A^{(+-)}_\ell(t;m^{++},m^{+-})\equiv\oint_{s=0}\frac{\mathrm{d}s}{2\pi\mathrm{i}}\frac{\mathcal{A}^h_{+-+-}(s,t;m^{++},m^{+-})}{s^{\ell+1}}=\sum_{q'\geq0}a^{(+-)}_{\ell+q',q'}t^{q'}.
\end{align}
\label{eq:Adefns}
\end{subequations}
Deforming these contours towards the circle at infinity, for $\ell\geq \mathcal{J}(m^{++},m^{+-})$ the contribution from infinity vanishes and these expressions can be written in terms of an integral over the $s$- and $u$-channel discontinuities. Figure \ref{fig:spectralplot} illustrates the contours used for \eqref{eq:+-Adef}. For simplicity, we define the weighted averages $\langle\,\cdot\,\rangle_{++}^m$ and $\langle\,\cdot\,\rangle_{+-}^m$ associated with $\rho_J^{++}(s)$ and $\rho_J^{+-}(s)$ respectively as
\begin{equation}
 \langle F(\mu,J)\rangle_X^m
 \equiv\frac1\pi\int_{m^2}^\infty\frac{\dd\mu}{\mu}
        \sum_{J\in\mathcal S_X}8\pi(2J+1)\rho_J^X(\mu)F(\mu,J),
 \quad X=++,+-,
 \label{eq:heavyaverage}
\end{equation}
In terms of these, we have
\begin{subequations}
    \begin{align}
\label{eq:++disp}
    &A_\ell^{(++)}(t;m^{++},m^{+-})=\left\langle\frac{1}{\mu^{\ell}}d_{0,0}^{J}\left(1+\frac{2t}{\mu}\right)\right\rangle_{++}^{m^{++}}+\left\langle\frac{1}{\mu^{\ell}}\frac{(-1)^{\ell}}{(1+t/\mu)^{\ell+1}}d_{2h,2h}^{J}\!\left(1+\frac{2t}{\mu}\right)\right\rangle_{+-}^{m^{+-}},\\
    \label{eq:~+-disp}
    &\widetilde{A}^{(+-)}_\ell(t;m^{++},m^{+-})=\left\langle\frac1{\mu^\ell}
 \left[1+\frac{(-1)^\ell}{(1+t/\mu)^{\ell+1}}\right]
 (-1)^{J-2h}d^J_{2h,-2h}\!\left(1+\frac{2t}{\mu}\right)
 \right\rangle_{+-}^{m^{+-}},\\
 \label{eq:+-disp}
 &A^{(+-)}_\ell(t;m^{++},m^{+-})=\left\langle\frac{1}{\mu^{\ell}}d_{2h,2h}^{J}\left(1+\frac{2t}{\mu}\right)\right\rangle_{+-}^{m^{+-}}+\left\langle\frac{1}{\mu^{\ell}}\frac{(-1)^{\ell}}{(1+t/\mu)^{\ell+1}}d_{0,0}^{J}\!\left(1+\frac{2t}{\mu}\right)\right\rangle_{++}^{m^{++}}.
\end{align}
\label{eq:dispersiverepresentation}
\end{subequations}

The Wilson coefficients $a_{k,q}$ in \eqref{eq:Adefns} therefore have a dispersive representation when $k-q\geq\mathcal{J}(m^{++},m^{+-})$, using \eqref{eq:dispersiverepresentation}. Their explicit expressions are
\begin{subequations}
\begin{align}
\label{eq:++Wilson}
    &a^{(++)}_{k,q}=\left\langle\frac{1}{\mu^k}v^{0,0}_{J,q}\right\rangle_{++}^{m^{++}}+\left\langle\frac{1}{\mu^k}\sum_{q'=0}^{q}\binom{k-q'}{q-q'}(-1)^{k-q'}v^{2h,2h}_{J,q'} \right\rangle_{+-}^{m^{+-}},\\
\label{eq:~+-Wilson}
    &\widetilde{a}_{k,q}^{(+-)}=\left\langle\frac{(-1)^{J-2h}}{\mu^k}\left[v^{2h,-2h}_{J,q}+\sum_{q'=0}^{q}\binom{k-q'}{q-q'}(-1)^{k-q'}v^{2h,-2h}_{J,q'}\right]\right\rangle_{+-}^{m^{+-}},\\
\label{eq:+-Wilson}
   & a^{(+-)}_{k,q}=\left\langle\frac{1}{\mu^k}v_{J,q}^{2h,2h}\right\rangle_{+-}^{m^{+-}}+\left\langle\frac{1}{\mu^k}\sum_{q'=0}^{q}\binom{k-q'}{q-q'}(-1)^{k-q'}v^{0,0}_{J,q'} \right\rangle_{++}^{m^{++}},
\end{align}
\label{eq:acoeffdispers}
\end{subequations}
where the $v$-coefficients are defined through
\begin{equation}
d^J_{\lambda',\lambda}(1+2x)=\sum_{q=0}^\infty \; v^{\lambda',\lambda}_{J,q}x^q\,. 
\end{equation}
Relevant properties of the $v$-coefficients are outlined in Appendix \ref{app:kinematics}.
\subsubsection{Auxiliary Wilson coefficients}
\label{sec:moments}
Since the Wilson coefficients are finite physical quantities, the sum on the right-hand side of \eqref{eq:acoeffdispers} must converge. Its terms, however, are not sign definite. To obtain quantities with manifestly positive dispersive representations, we introduce the following auxiliary Wilson coefficients:
\begin{align}
\label{eq:+bcoeff}
    &b_{k,q}^{(++)}(m^{++})\equiv\left\langle\frac{1}{\mu^k}v^{0,0}_{J,q}\right\rangle_{++}^{m^{++}}\geq0,\\
    \label{eq:+-bcoeff}
    &b^{(+-)}_{k,q}(m^{+-})\equiv\left\langle\frac{1}{\mu^k}v_{J,q}^{2h,2h}\right\rangle_{+-}^{m^{+-}}\geq0.
\end{align}
These dispersive sums are manifestly positive because $v^{0,0}_{J,q}\geq 0$ and $v^{2h,2h}_{J,q}\geq 0$. We also define
\begin{align}
\label{eq:~bcoeff}
    \widetilde{b}^{(+-)}_{k,q}(m^{+-})\equiv\left\langle\frac{1}{\mu^k}(-1)^{J-2h}v^{2h,-2h}_{J,q}\right\rangle_{+-}^{m^{+-}},
\end{align}
which are not guaranteed to be sign definite because of the phase $(-1)^{J-2h}$ inside the weighted average. Because of the inequality $v^{2h,-2h}_{J,q}\leq v^{2h,2h}_{J,q}$, discussed in Appendix \ref{app:angular}, their absolute value is bounded by $b^{(+-)}_{k,q}(m^{+-})$,
\begin{align}
    \left|\widetilde{b}^{(+-)}_{k,q}(m^{+-})\right|\leq b^{(+-)}_{k,q}(m^{+-}).
    \label{eq:|~b|<b+-}
\end{align}
These auxiliary Wilson coefficients are not necessarily finite. Finiteness can be inferred through their relationship to the physical Wilson coefficients $a_{k,q}$, which are necessarily finite. In fact, as we will prove in Appendix \ref{app:A}, \textit{the auxiliary $b$-coefficients are finite in the following range}
\begin{align}
    \label{eq: ++bconstraint}
    &b^X_{k,q}(m^{X}),\left|\widetilde{b}_{k,q}^{(+-)}(m^{+-})\right|<\infty\quad \text{when } k-q\geq \mathcal{L}(0)\equiv 2\lceil\mathcal{J}(0)/2\rceil,
\end{align}
for each $X=(++),(+-)$, and where $\mathcal{J}(0)$ is defined as,
\begin{align}
    \mathcal{J}(0)=1+\max\bigl(\alpha-1,J_0\bigr).
\end{align}

Although \eqref{eq:+bcoeff} and \eqref{eq:+-bcoeff} are manifestly positive, they do not share the crossing symmetry properties of the Wilson coefficients like $a^{(+-)}_{k,q}(m^{++},m^{+-})$. However,  the \textit{crossing anomaly} $\Delta b^{(+-)}_{k,q}\equiv b^{(+-)}_{k,k-q}(m^{+-})- b^{(+-)}_{k,q}(m^{+-})$ can be determined using the fact that $a^{(+-)}_{k,k-q}=a^{(+-)}_{k,q}$ and that   $a^{(+-)}_{k,q}(m^{++},m^{+-})$ is linearly related to the $b$-coefficients whenever they are finite and when $k-q\geq \mathcal{J}(m^{++},m^{+-})$
\begin{align}
    a^{(+-)}_{k,q}(m^{++},m^{+-})=b_{k,q}^{(+-)}(m^{+-})+\sum_{q'=0}^{q}\binom{k-q'}{q-q'}(-1)^{k-q'}b^{(++)}_{k,q'}(m^{++})\,.
\end{align}
This results in the crossing anomaly being written solely in terms of a $++$-channel weighted average
\begin{align}
    \Delta b^{(+-)}_{k,q}&=(-1)^k\binom{k}{q}\left\langle\frac{1}{\mu^k}f^{0}_{J,k,q}\right\rangle_{++}^{m^{++}}, \quad q,k-q\geq\max\left(\mathcal{L}(0),\mathcal{J}(m^{++},m^{+-})\right)
    \label{eq:b+-anomaly}
\end{align}
where $f^{0}_{J,k,q}$ is simply some linear combinations of $v$-coefficients. They can be conveniently rewritten as, 
\begin{equation}
 f^0_{J,k,q}
 =\pFq{3}{2}{-J,J+1,-q}{1,-k}{1}-\pFq{3}{2}{-J,J+1,q-k}{1,-k}{1},
 \label{eq:f0def}
\end{equation}
which is manifestly anti-symmetric in the reflection $q\to k-q$. Note that the dependence on $m^{++}$ in \eqref{eq:b+-anomaly} comes from using the crossing relations of $a^{(+-)}_{k,q}(m^{++},m^{+-})$. It is always possible to set $m^{++}=m_0^{++}<m_1^{++}$ below any $++$-channel massive state, increasing the range \eqref{eq:b+-anomaly} is valid to $q,k-q\geq \max\left(\mathcal{L}(0),\mathcal{J}(m^{+-})\right)$, where
\begin{align}
\mathcal{J}(m^{+-})\equiv1+\max\bigl(\alpha-1,J_0,
                  \{J_p^{+-}:m_p^{+-}<m^{+-}\}\bigr). 
\end{align}

The remaining auxiliary coefficients $b^{(++)}$ and $\widetilde{b}^{(+-)}$ satisfy a similar crossing relation due to $a^{(++)}_{k,k-q}=\widetilde{a}^{(+-)}_{k,q}$, where there the crossing anomaly term $\Delta b^{(++)}_{k,q}\equiv b^{(++)}_{k,k-q}(m^{++})-\widetilde{b}^{(+-)}_{k,q}(m^{+-})$ can be written as a $+-$-channel weighted average,
\begin{align}
     \Delta b^{(++)}_{k,q}=(-1)^k\binom{k-2h}{q-2h}\left\langle\frac{1}{\mu^k}f^{2h}_{J,k,q}\right\rangle_{+-}^{m^{+-}}, \quad q,k-q\geq\max\left(\mathcal{L}(0),\mathcal{J}(m^{++},m^{+-})\right)
\end{align}
where for $\lambda>0$ we have defined a set of $f^\lambda$-coefficients,
\begin{align}
    f^{\lambda}_{J,k,q}
    &\equiv(-1)^{J-\lambda}\binom{J+\lambda}{2\lambda}
      \pFq{3}{2}{\lambda-J,J+\lambda+1,\lambda-q}{2\lambda+1,\lambda-k}{1}-\pFq{3}{2}{\lambda-J,J+\lambda+1,q-k}{1,\lambda-k}{1}
\end{align}

The useful properties of these kernels are their definite signs. For
$k\ge2q$, with non-negative integer indices, one has
\begin{equation}
 \begin{aligned}
 (-1)^{k+q+1}f^0_{J,k,q}&\ge0,
       &&J\ \text{even},\\
 (-1)^{k+q+1}f^\lambda_{J,k,q}&\ge0,
       &&J\ge\lambda,\quad q\ge\lambda.
 \end{aligned}
 \label{eq:f0sign}
\end{equation}
Both statements are proved in Appendix~\ref{app:B}. This implies
\begin{subequations}
\begin{align}
\label{eq:+-anomalysign}
  &(-1)^{q+1}\Delta b^{(+-)}_{k,q}\ge 0,\quad \text{when }k\ge2q,\quad q,k-q\ge \max\left(\mathcal{L}(0),\mathcal{J}(m^{+-})\right),\\ 
  \label{eq:++anomalysign}
  &(-1)^{q+1}\Delta b^{(++)}_{k,q}\ge0,
 \quad \text{when }k\ge2q,\quad q,k-q\ge \max\left(\mathcal{L}(0),\mathcal{J}(m^{++},m^{+-})\right).
 \end{align}
 \label{eq:anomalysign}
\end{subequations}
Thus, a crossing reflection $b^{(+-)}_{k,q}(m^{+-})\to b^{(+-)}_{k,k-q}(m^{+-})$ and $\widetilde{b}^{(+-)}_{k,q}(m^{+-})\to b^{(++)}_{k,k-q}(m^{++})$ with odd $q$ increases the coefficient, while an even $q$ decreases it. 

Finally we note the additional property proved in Appendix \ref{app:B}, valid for even $J$ and $k\geq 2q$,
\begin{align}
\label{eq:f0<v00}
   - (-1)^k\binom{k}{q}f^0_{J,k,q}\leq v^{0,0}_{J,k-q}.
\end{align}
This implies for $k\geq 2q$,
\begin{align}
\label{eq:|Deltab+-|<=b++}
   -\Delta b^{(+-)}_{k,q}\leq b^{(++)}_{k,k-q}(m^{++}).
\end{align}
The inequalities \eqref{eq:anomalysign} and \eqref{eq:|Deltab+-|<=b++} will be used throughout the manuscript.
\subsubsection{Generating functions $B$}
For an integer $\ell\geq\mathcal{L}(0)$, we define the functions $B_\ell^X(t;m^X)$, which are generating functions of the $b^X$-coefficients,
\begin{align}
\label{eq:B++defn}
    B^{(++)}_\ell(t;m^{++})&\equiv \left\langle\frac{1}{\mu^{\ell}}d_{0,0}^{J}\left(1+\frac{2t}{\mu}\right)\right\rangle_{++}^{m^{++}}=\sum_{q'\geq 0}b^{(++)}_{\ell+q',q'}(m^{++})t^{q'},\\
    B^{(+-)}_\ell(t;m^{+-})&\equiv \left\langle\frac{1}{\mu^{\ell}}d_{2h,2h}^{J}\left(1+\frac{2t}{\mu}\right)\right\rangle_{+-}^{m^{+-}}=\sum_{q'\geq 0}b^{(+-)}_{\ell+q',q'}(m^{+-})t^{q'}
    \label{eq:B+-defn}
\end{align}
Since the Taylor coefficient $v^{2h,2h}_{J,\ell}$ of $d^{J}_{2h,2h}$ vanishes for $J<\ell$, only states with $J\geq\ell$ contribute to the sum in \eqref{eq:+bcoeff} and \eqref{eq:+-bcoeff}. This motivates introducing the threshold $\tau_{\ell}^{+-}$, which marks the lower endpoint of the spectral support: all contributing states satisfy $\mu\geq\tau_{\ell}^{+-}$. A similar statement applies to the $++$-channel. 

Although each $b^X$-coefficient in the sums are finite, it is not yet clear what range of $t$ the two infinite series converges for. In the remainder of this Section we shall prove the following convergence properties of $B^X_{\ell}(t;m^X)$ depending on the threshold variable $\tau^{+-}_{\ell}$
\begin{lemma}[Convergence of generating functions]
\label{lem:B-convergence}
When $\ell\geq \mathcal{L}(0)$, the generating functions $B_\ell^{X}(t;m^X)$ have the following properties:
\begin{align}
 \text{(C)}\quad&B_\ell^X(t;m^X)<\infty,
       &&\ell\ \text{even},\quad 0\le t<\tau_{\ell}^{+-},
       \label{eq:(E)}\\
\text{(D)} \quad&\text{when $\tau_\ell^{+-}<\Lambda^2$, }\nonumber\\
 &B_\ell^{(++)}(t;m^{++})=\infty
                    \ \text{or}\ B_\ell^{(+-)}(t;m^{+-})=\infty,
       &&\text{either parity},\quad t\geq\tau_{\ell}^{+-}.
       \label{eq:(S)}
\end{align}
\end{lemma}
\begin{proof}
Let us first prove \eqref{eq:(E)} and \eqref{eq:(S)} with $m^X=m_0^X<m_1^X$, so that no massive isolated states are subtracted. Once this is established, \eqref{eq:(E)} and \eqref{eq:(S)} also follow for any $m^X\geq m_1^X$ for $\ell\geq \mathcal{L}(0)$. Indeed, positivity of the Wigner $d$-matrices for $t\geq 0$ immediately implies that the convergence property \eqref{eq:(E)} is preserved. Moreover, for every \textit{finite} $m^X$ the omitted contributions in the weighted average between $\mu=(m_1^X)^2$ and $\mu=(m^X)^2$ remain finite in the range $0\leq t <\Lambda^2$ even when $m^X>\Lambda$, and so the divergence property \eqref{eq:(S)} is therefore also preserved. This is proven in Appendix \ref{app:Holomorphic}.

Take $\ell$ to be even and
$q'\geq\ell$. By \eqref{eq:anomalysign} we have
\begin{align}
    &b^{(+-)}_{\ell+q',q'}(m_0^{+-})\leq b^{(+-)}_{\ell+q',\ell}(m_0^{+-}),\quad b^{(++)}_{\ell+q',q'}(m_0^{++})\leq \widetilde{b}^{(+-)}_{\ell+q',\ell}(m_0^{+-}).
   \label{eq:b+b~leven}
\end{align}
Combining this with \eqref{eq:|~b|<b+-} yields
\begin{align}
    b^{X}_{\ell+q',q'}(m_0^X)\leq b^{(+-)}_{\ell+q',\ell}(m_0^{+-}).
    \label{eq:bX<=b+-}
\end{align}
Thus when $t\geq 0$,
\begin{align}
    B^{X}_\ell(t;m_0^X)&\leq \sum_{q'=0}^{\ell}b^{X}_{\ell+q',q'}(m_0^X)t^{q'}+\sum_{q'>\ell}b^{(+-)}_{\ell+q',\ell}(m_0^{+-})t^{q'}\\
    &=\sum_{q'=0}^{\ell}b^{X}_{\ell+q',q'}(m_0^X)t^{q'}+\sum_{q'\geq0}\left\langle\frac{1}{\mu^{2\ell+1+q'}}v_{J,\ell}^{2h,2h}\right\rangle_{+-}^{m_1^{+-}}t^{q'+\ell+1}
    \label{eq:boundonB+-}
\end{align}
Once again, since the coefficient $v^{2h,2h}_{J,\ell}$ vanishes when $J<\ell$, the weighted average in \eqref{eq:boundonB+-} has
support only at $\mu\ge\tau_{\ell}^{+-}$ and the lower bound $(m_1^{+-})^2$ of the $\mu$ integration in the weighted average may be replaced by $\tau_{\ell}^{+-}$. Thus
\begin{align}
    B^{X}_\ell(t;m_0^X)&\leq\sum_{q'=0}^{\ell}b^{X}_{\ell+q',q'}(m_0^X)t^{q'}+\sum_{q'\geq0}\left\langle\frac{1}{\mu^{2\ell+1+q'}}v_{J,\ell}^{2h,2h}\right\rangle_{+-}^{\sqrt{\tau_{\ell}^{+-}}}t^{q'+\ell+1}
    \label{eq:boundonB+-1}
\end{align}
By Tonelli's theorem \cite{Rudin}, we may move the $q'$ summation inside the weighted average,
\begin{align}
    B^{X}_\ell(t;m_0^X)&\leq\sum_{q'=0}^{\ell}b^{X}_{\ell+q',q'}(m_0^X)t^{q'}+\left\langle\frac{t^{\ell+1}}{\mu^{2\ell+1}}v_{J,\ell}^{2h,2h}\sum_{q'\geq0}\left(\frac{t}{\mu}\right)^{q'}\right\rangle_{+-}^{\sqrt{\tau_{\ell}^{+-}}}
    \label{eq:boundonB+-2}
\end{align}
yielding for $0\leq t< \tau_{\ell}^{+-}$,
\begin{align}
    B^{X}_\ell(t;m_0^X)&\leq\sum_{q'=0}^{\ell}b^{X}_{\ell+q',q'}(m_0^X)t^{q'}+\left\langle\frac{t^{\ell+1}}{\mu^{2\ell+1}}v_{J,\ell}^{2h,2h}\frac{1}{1-t/\mu}\right\rangle_{+-}^{\sqrt{\tau_{\ell}^{+-}}}.
    \label{eq:B+-ellevenbound}
\end{align}
Because $\mu\geq \tau_{\ell}^{+-}$ in this new weighted average, we have 
\begin{align}
    B^{X}_\ell(t;m_0^X)&\leq \sum_{q'=0}^{\ell}b^{X}_{\ell+q',q'}(m_0^X)t^{q'}+b^{(+-)}_{2\ell+1,\ell}\left(\sqrt{\tau_{\ell}^{+-}}\right)\frac{t^{\ell+1}}{1-t/\tau_{\ell}^{+-}}
\end{align}
Since the right-hand side is a finite sum over convergent terms, the generating functions
\eqref{eq:B++defn} and \eqref{eq:B+-defn} therefore converge for
$0\le t<\tau_{\ell}^{+-}$ when $\ell$ is even.

Finally to prove \eqref{eq:(S)}, we use \eqref{eq:|Deltab+-|<=b++}, noting that this implies for $q'\geq \ell$
\begin{align}
    b^{(+-)}_{\ell+q',\ell}(m_0^{+-})\leq b^{(+-)}_{\ell+q',q'}(m_0^{+-})+b^{(++)}_{\ell+q',q'}(m_0^{++}).
    \label{eq: bbb}
\end{align}
Multiplying both sides by $t^{q'}$ and summing $q'$ from $0$ to $\infty$, the right-hand side becomes $B_\ell^{(+-)}(t;m_0^{+-})+B_\ell^{(++)}(t;m_0^{++})$. This sum will be bounded below if in any part of the sum we replace the right-hand side of \eqref{eq: bbb} with the left-hand side. To this end, we divide the sum into $[0,\ell]$ and $[\ell+1,\infty]$, and replace the latter sum with the left-hand side of \eqref{eq: bbb}. The lower bound then takes the form, 
\begin{align}
    \sum_{q'=0}^{\ell}\left(b^{(+-)}_{\ell+q',q'}(m_0^{+-})+b^{(++)}_{\ell+q',q'}(m_0^{++})\right)t^{q'}+\left\langle\frac{t^{\ell+1}}{\mu^{2\ell+1}}v_{J,\ell}^{2h,2h}\sum_{q'\geq0}\left(\frac{t}{\mu}\right)^{q'}\right\rangle_{+-}^{\sqrt{\tau_{\ell}^{+-}}}\,.
\end{align}
Because $\tau_\ell^{+-}<\Lambda^2$, the spectral density $\rho^{+-}_J(\mu)$ is $\delta$-function supported at $\mu=\tau_{\ell}^{+-}$. In this case, the geometric series diverges for $t\geq\tau_{\ell}^{+-}$, and the weighted average is infinite. This proves \eqref{eq:(S)}.
\end{proof}
\section{Sequential spin constraints}
\label{sec:SSCs}
This Section is devoted to the constraints on spin at each isolated state. We break up the constraints into two subsections, one for each independent channel. The analytic properties derived in Section \ref{sec:dispersion} are essential in the proofs of these constraints.
\subsection{Spin constraints within the $+-$-channel}
\label{sec:+-SSC}
Here we prove a bound on the maximum spins $J_n^{+-}$ allowed at each isolated $+-$-channel state. As we will see, this Theorem is essentially identical to that of the sequential spin constraint for identical massless scalar scattering \cite{BermanGeiser}, applied to the $+-$-channel states.  
\begin{theorem}
\label{thm:+-SSC}
The maximum spin at the $n$th isolated $+-$ mass level obeys
\begin{align}
 &J_n^{+-}\leq \mathcal{L}(m_n^{+-})\equiv 2\lceil\mathcal{J}(m_n^{+-})/2\rceil.
 \label{eq:+-SSC}
\end{align}
\end{theorem}

For this Section, we fix the mass subtraction point and use the abbreviations
\begin{equation}
 m=m_n^{+-},\qquad \mathcal{L}=\mathcal{L}(m_n^{+-}),\qquad
 b_{k,q}^{(+-)}=b^{(+-)}_{k,q}(m_n^{+-}).
 \label{eq:proofshorthand}
\end{equation}
\begin{proof}
The proof has two ingredients. We first show how to extract the $n$th isolated state from the auxiliary coefficients via a $k\to\infty$ limit. Positivity and crossing then implies a non-trivial inequality between these states, yielding by contradiction Theorem \ref{thm:+-SSC}.

\noindent\emph{Isolating the first remaining mass}

At fixed $q$, we consider the $b$-coefficient \eqref{eq:+-bcoeff} rescaled by a factor $m^{2k}$. With all isolated states at mass $m_p^{+-}$ where $n\leq p\leq n^{+-}$ written explicitly, we have
\begin{align}
 m^{2k}b^{(+-)}_{k,q}
 &=\sum_{p=n}^{n^{+-}}(m_p^{+-})^{4h}
      \left(\frac{m}{m_p^{+-}}\right)^{2k}
      \sum_{J=2h}^{J_p^{+-}}(g_{p,J}^{+-})^2v^{2h,2h}_{J,q}+\left\langle\left(\frac{m^2}{\mu}\right)^k
                          v^{2h,2h}_{J,q}\right\rangle_{+-}^{\Lambda}.
 \label{eq:largemoment}
\end{align}
Every discrete term with $p>n$ is exponentially suppressed as
$k\to\infty$. To show that the last term in \eqref{eq:largemoment} vanishes, take $k_0=q+\mathcal{L}$, then positivity gives, 
\begin{equation}
 \left\langle\left(\frac{m^2}{\mu}\right)^k v_{J,q}^{2h,2h}
 \right\rangle_{+-}^{\Lambda}
 \le\left(\frac{m^2}{\Lambda^2}\right)^{k-k_0}
 \left\langle\left(\frac{m^2}{\mu}\right)^{k_0}v_{J,q}^{2h,2h}
 \right\rangle_{+-}^{\Lambda}.
 \label{eq:taildecay}
\end{equation}
Since $m<\Lambda$, the right-hand side of the above vanishes in the $k\to\infty$ limit. Thus we find,
\begin{equation}
 \lim_{k\to\infty}m^{2k}b^{(+-)}_{k,q}=m^{4h}c_q,
 \qquad
 c_q\equiv\sum_{J=2h}^{J_n^{+-}}(g_{n,J}^{+-})^2v^{2h,2h}_{J,q}.
 \label{eq:kinftyb}
\end{equation}
Because $v^{2h,2h}_{J,q}=0$ for $q>J$, $c_q=0$ for any $q> J_n^{+-}$. This fact will be important in what follows.

\noindent\emph{An inequality from positivity}

For a fixed $q$ with $b^{(+-)}_{q+\mathcal{L},q}>0$, we define the normalized positive and monotonically decreasing sequence,
\begin{equation}
 A_i=m^{2i}\frac{b^{(+-)}_{q+\mathcal{L}+i,q}}{b^{(+-)}_{q+\mathcal{L},q}}
     =\int_0^1 x^i\sigma_q(x)\dd x,
 \qquad x=\frac{m^2}{\mu},\qquad \int_0^1\sigma_q(x)\dd x=1,
 \label{eq:Aisu}
\end{equation}
This is a Hausdorff moment sequence: the measure is positive and supported on $[0,1]$. Jensen's inequality \cite{Rudin} applied here states that for such a sequence, and any $i_2\geq i_1\geq 0$,
\begin{equation}
 (A_{i_1})^{i_2}\le (A_{i_2})^{i_1}.
 \label{eq:Jensen}
\end{equation}
Choose $q=k-\mathcal{L}-i_1\geq 0$. The factors in the inequality \eqref{eq:Jensen} expressed in terms of $b$-coefficients can be rearranged, yielding 
\begin{equation}
 \left(b^{(+-)}_{k,k-\mathcal{L}-i_1}\right)^{i_2}
 \le \left(b^{(+-)}_{k+i_2-i_1,k-\mathcal{L}-i_1}\right)^{i_1}
      \left( b^{(+-)}_{k-i_1,k-\mathcal{L}-i_1}\right)^{i_2-i_1}.
 \label{eq:suproofinequ}
\end{equation}
This inequality relates $b^{(+-)}_{k,q}$ coefficients with the same $q$ index. That index grows with $k$, so we cannot yet use the fixed-$q$ and $k\to\infty$ limit \eqref{eq:kinftyb}. We now use the crossing symmetry property \eqref{eq:b+-anomaly} of the $b$-coefficients to enable this.

Set $i_1=1$ and let $i_2=r>1$ be even. Since $\mathcal{L}$ is even, the three $q$ indices in \eqref{eq:suproofinequ}, $\mathcal{L}+1,\mathcal{L}+r,\mathcal{L}$ have precisely the parities needed in \eqref{eq:anomalysign}. For $k\ge2\mathcal{L}+r+1$,
\begin{subequations}
    \begin{align}
    \label{eq:crossing1}
 b^{(+-)}_{k,\mathcal{L}+1}&\le b^{(+-)}_{k,k-\mathcal{L}-1},\\
 \label{eq:crossing2}
 b^{(+-)}_{k+r-1,k-\mathcal{L}-1}&\le b^{(+-)}_{k+r-1,\mathcal{L}+r},\\
 \label{eq:crossing3}
 b^{(+-)}_{k-1,k-\mathcal{L}-1}&\le b^{(+-)}_{k-1,\mathcal{L}}.
\end{align}
 \label{eq:threecrossings}
\end{subequations}
For example, the first inequality \eqref{eq:crossing1} is because of the crossing relation $b^{(+-)}_{k,k-(\mathcal{L}+1)}=b^{(+-)}_{k,\mathcal{L}+1}+\Delta b^{(+-)}_{k,\mathcal{L}+1}$, with a non-negative crossing anomaly $\Delta b^{(+-)}_{k,\mathcal{L}+1}\geq0$. In the other two inequalities \eqref{eq:crossing2} and \eqref{eq:crossing3}  the corresponding crossing anomalies are non-positive. Using these inequalities on the corresponding sides of
\eqref{eq:suproofinequ} gives
\begin{equation}
 \left(b^{(+-)}_{k,\mathcal{L}+1}\right)^{r}\le b^{(+-)}_{k+r-1,\mathcal{L}+r}\,\left(b^{(+-)}_{k-1,\mathcal{L}}\right)^{\,r-1}.
 \label{eq:suproofimprovedinequality}
\end{equation}

Now multiply by $m^{2kr}$ and take the $k\to\infty$ limit. The shifted moment orders cancel in the total mass power: $(k+r-1)+(r-1)(k-1)=kr$. Equation~\eqref{eq:kinftyb} therefore reduces the inequality to
\begin{equation}
 (c_{\mathcal{L}+1})^{r}\le c_{\mathcal{L}+r}\,(c_{\mathcal{L}})^{r-1}.
 \label{eq:residueSSC}
\end{equation}
Suppose that $J_n^{+-}>\mathcal{L}$, then $c_{\mathcal{L}+1}>0$, because the highest-spin coupling $g_{n,J_n^{+-}}^{+-}>0$ is assumed non-zero and $v^{2h,2h}_{J_n^{+-},\mathcal{L}+1}>0$. But an even $r$ can be chosen with $\mathcal{L}+r>J_n^{+-}$, for which $c_{\mathcal{L}+r}=0$. This contradicts \eqref{eq:residueSSC} and proves Theorem \ref{thm:+-SSC}.
\end{proof}
\subsection{Spin constraints between the two helicity channels}
\label{sec:crosschannel}
Theorem \ref{thm:+-SSC} constrains the maximum spins within the $+-$ spectrum. We now establish a relation between the two helicity spectra. If a $++$-channel mass level has maximum
spin $J\geq\mathcal L(0)$, then the $+-$-channel must contain a
mass level of maximum spin at least $J$ at an equal or lower mass.

\begin{theorem}
\label{thm:spinorder}
    If the maximum spin at the $n$th isolated $++$-channel mass level satisfies $J_n^{++}\geq\mathcal{L}(0)$, then
    \begin{equation}
        J_{n}^{++}\leq\max(\{J_p^{+-}:\forall p \text{ s.t. } m_p^{+-}\leq m_n^{++}\}).
        \label{eq:CCC}
    \end{equation}
\end{theorem}

Implicitly then, for maximum spins large enough ($J_n^{++}\geq\mathcal{L}(0)$), the $++$-channel isolated states obey the same sequential spin constraint as the $+-$-channel states \eqref{eq:+-SSC}, with $m_n^{+-}$ being the maximum $+-$-channel state mass less than or equal to $m_n^{++}$. In terms of the threshold variables $\tau^X_\ell$, \eqref{eq:CCC} can be restated for even $\ell$ as,
\begin{equation}
\tau_\ell^{+-}\leq\tau_\ell^{++},
\qquad
\ell\geq\mathcal L(0),\quad \ell\ \mathrm{even}.
\end{equation}

\begin{proof}
To compare the two helicity spectra, we study the coefficient $\widetilde A_\ell^{(+-)}(t)$ of $s^\ell$ in $\mathcal A^h_{+--+}(s,t;m^{++},m^{+-})$, taking $m^X=m_0^X<m_1^X$ so that no massive poles are subtracted. For even $\ell\geq\mathcal L(0)$, the fixed-$t$ dispersion relation \eqref{eq:~+-disp} expresses this coefficient in terms of the $+-$-channel spectral density. Although $t$ is held fixed when deriving this relation, the resulting identity remains a relation between functions of $t$. By crossing, the left-hand side has $t$-channel poles associated with $++$-channel mass levels whose maximum spins are at least $\ell$. Our strategy is to analytically continue the identity from $t<0$ toward positive $t$ and compare the first such pole with the region in which the $+-$ dispersive sum remains bounded.

\noindent\textbf{Analytic continuation to $t\geq 0$}

Choose an even $\ell\geq\mathcal{L}(0)$. For $t<0$, the contour
integral defined in \eqref{eq:~+-Adef} obeys
\begin{align}
    \widetilde{A}^{(+-)}_\ell(t;m_0^{++},m_0^{+-})
    &=
    \left\langle
    \frac{1}{\mu^\ell}
    \left[1+\frac{1}{(1+t/\mu)^{\ell+1}}\right]
    (-1)^{J-2h}
    d^J_{2h,-2h}\!\left(1+\frac{2t}{\mu}\right)
    \right\rangle_{+-}^{m_1^{+-}}.
    \label{eq:~+-Adisp5}
\end{align}
We would like to show that the equality holds also for a range of positive $t$. Denote the dispersive expression on the right-hand side by
$\widetilde{C}^{(+-)}_\ell(t)$.

The Wigner $d$-matrix bound \eqref{eq:WignergeneralCauchy} extends to complex $t$ as
\begin{equation}
    \left|
    d^J_{2h,-2h}\!\left(1+\frac{2t}{\mu}\right)
    \right|
    \leq
    d^J_{2h,2h}\!\left(1+\frac{2|t|}{\mu}\right).
    \label{eq:Wignerbound}
\end{equation}
This extension follows from the Jacobi-polynomial representation: up to an overall phase, the off-diagonal polynomial $d_{2h,-2h}^J$ has non-negative coefficients in its expansion in $t/\mu$. The diagonal polynomial $d_{2h,2h}^J$ likewise has non-negative coefficients and is therefore non-decreasing for real $t\geq 0$. As we prove in Appendix \ref{app:Holomorphic}, the analytic properties of  $\left|\widetilde{C}^{(+-)}_\ell(t)\right|$ are controlled by the convergence properties of $B_\ell^{(+-)}(t;m_0^{+-})$ stated in Lemma \ref{lem:B-convergence}. In fact, this implies that $\widetilde{C}^{(+-)}_\ell(t)$ is holomorphic in a complex neighborhood around the interval $0\leq t <\tau_\ell^{+-}$.

The contour expression $\widetilde{A}^{(+-)}_\ell(t;m_0^{++},m_0^{+-})$ has a separately determined domain of holomorphicity. By \eqref{eq:~+-Adef}, it extracts the $s^\ell$ coefficient in the low-energy expansion of $\mathcal{A}^h_{+--+}(s,t;m_0^{++},m_0^{+-})$. A $++$-channel pole at $t=(m_n^{++})^2$ has a polynomial residue $R_n^0(s)$ of degree $J_n^{++}$, so it does not contribute to this coefficient when $\ell>J_n^{++}$. Under the assumed $t$-channel singularity structure, $\widetilde{A}^{(+-)}_\ell$ is therefore holomorphic in a complex neighborhood around the interval $0\leq t<\tau_\ell^{++}$.

The two expressions agree for sufficiently small negative $t$ by \eqref{eq:~+-Adisp5}. The identity theorem extends their equality along their common complex neighborhood, giving
\begin{equation}
    \widetilde{A}^{(+-)}_\ell(t;m_0^{++},m_0^{+-})
    =
    \widetilde{C}^{(+-)}_\ell(t),
    \qquad
    0\leq t<
    \min\!\left(\tau_\ell^{+-},\tau_\ell^{++}\right).
\end{equation}

\medskip
\noindent\textbf{Ordering of the thresholds}

Suppose, for contradiction, that
$\tau_\ell^{++}<\tau_\ell^{+-}$. Write
\begin{equation}
    t_*:=\tau_\ell^{++}=(m_n^{++})^2
    <\tau_\ell^{+-},
\end{equation}
where $n$ labels the first $++$-channel mass level with
$J_n^{++}\geq\ell$. The dispersive expression $\widetilde{C}^{(+-)}_\ell$ is
holomorphic at $t_*$ because $t_*<\tau_\ell^{+-}$.
Consequently,
\begin{equation}
    \lim_{t\to t_*^-}
    (t_*-t)\widetilde{C}^{(+-)}_\ell(t)=0.
\end{equation}
The contour expression, however, has a non-zero pole
coefficient at this mass level:
\begin{align}
    &\lim_{t\to t_*^-}
    (t_*-t)
    \widetilde{A}^{(+-)}_\ell(t;m_0^{++},m_0^{+-}) =
    (m_n^{++})^{2+4h-2\ell}
    \sum_{\substack{J=\ell\\J\ \mathrm{even}}}^{J_n^{++}}
    (g_{n,J}^{++})^2v^{0,0}_{J,\ell}
    >0.
    \label{eq:survivingpole}
\end{align}
The strict inequality follows from
$v^{0,0}_{J,\ell}>0$ for $J\geq\ell$ and the non-zero
highest-spin coupling at this mass level.
This contradicts the equality of
$\widetilde{A}^{(+-)}_\ell$ and
$\widetilde{C}^{(+-)}_\ell$ for $0\leq t<t_*$.
We therefore conclude that
\begin{equation}
    \tau_\ell^{+-}\leq\tau_\ell^{++}.
\end{equation}
This ordering holds for every even
$\ell\geq\mathcal{L}(0)$.
Now consider any $++$-channel mass level with maximum spin
$J_n^{++}\geq\mathcal{L}(0)$.
Since $J_n^{++}$ is even, we may set $\ell=J_n^{++}$,
obtaining
\begin{equation}
    \tau_{J_n^{++}}^{+-}
    \leq
    \tau_{J_n^{++}}^{++}
    \leq
    (m_n^{++})^2
    <\Lambda^2.
\end{equation}
Thus there exists a $+-$-channel mass level with
$m_p^{+-}\leq m_n^{++}$ and
$J_p^{+-}\geq J_n^{++}$.
This proves Theorem \ref{thm:spinorder}.
\end{proof}

\subsection{Numerical evidence of spin constraints}
\label{sec:pure-spin-numerics}

Although Theorems~\ref{thm:+-SSC} and~\ref{thm:spinorder}
have been proved analytically, it is instructive to see how
their predictions emerge from the numerical bounds. We test their
consequences at the first isolated mass level by bounding the
couplings of states with specified spins. The couplings of
spins forbidden by the theorems must vanish. We therefore look
for upper bounds that decrease toward zero as more constraints
are imposed, and compare their behavior with the bounds for
spins permitted by the theorems.

We obtain these bounds by combining spectral positivity,
$\rho_J^X(s)\geq0$, with crossing symmetry. Crossing implies
\emph{null constraints}: weighted spectral averages that must
vanish. Using semidefinite programming, we maximize the
normalized couplings $(g_{1,J}^X)^2/a_{2,0}^{(+-)}$ subject to
positivity and a finite set of these constraints. We normalize the squared couplings by $a_{2,0}^{(+-)}$,
whose dispersive representation is a sum of non-negative
spectral contributions from both helicity channels. The truncation
is labeled by $k_{\max}$, the largest exponent in the inverse
powers $1/\mu^k$ retained in the null constraints. Increasing
$k_{\max}$ enlarges the constraint set. Since the analytic
proofs use arbitrarily high orders, a finite truncation can
give a positive upper bound even when the exact coupling
must vanish. The null constraints and their numerical
implementation are described in Appendices~\ref{sapp:Nullconstraints}
and~\ref{app:SSCnum}.

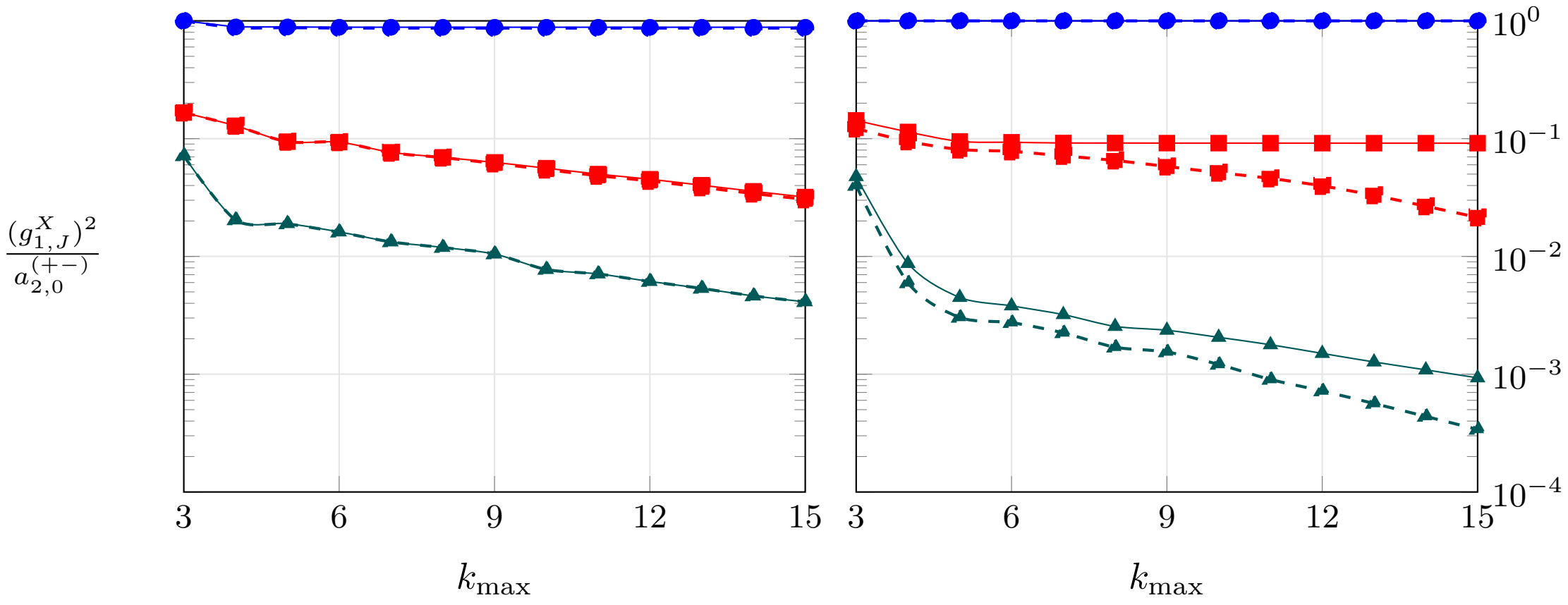
\begin{figure}[htbp]
    \centering
    \captionsetup{font=small}
    \begin{subfigure}[t]{0.49\linewidth}
        \centering
\begin{tikzpicture}
\begin{semilogyaxis}[
    clip=false,
    width=\linewidth,
    height=6cm,
    xlabel={$k_{\text{max}}$},
    ylabel={$\displaystyle\tfrac{(g_{1,J}^{X})^2}{ a^{(+-)}_{2,0}}$},
    ylabel style={rotate=-90},
    xmin=3,
    xmax=15,
    ymin=0.0001,
    ymax=1,
     grid=both,
    yminorgrids=false,
    minor grid style={gray!20},
     major grid style={gray!20},
    legend pos=south west,
    legend cell align=left,
    mark size=2pt,
    yticklabels={},
    tick label style={font=\footnotesize},
    label style={font=\small},
    xtick={3,6,9,12,15},
]

\addplot[
    blue,
    thick,
    mark=*,
    smooth,
    dashed,
] coordinates {
    (3,1)
    (4,0.876430576357)
    (5,0.875389156482)
    (6,0.868576948078)
    (7, 0.868539652302)
    (8, 0.867814837366)
    (9,0.867753540935)
    (10, 0.867667582019)
    (11,0.867658654263)
    (12,0.867648210890)
    (13, 0.867647300834)
    (14,0.867646739814)
    (15, 0.867646273485)
};

\addplot[
    red,
    thick,
    mark=square*,
    smooth,
    dashed,
] coordinates {
    (3,0.166666666667)
    (4,0.128634139321)
    (5,0.0941629560861)
    (6,0.0933934587269)
    (7, 0.0759426087511)
    (8, 0.0690491260640)
    (9,0.0616035918241)
    (10, 0.0546383465344)
    (11,0.0484125555384)
    (12,0.0437937524707)
    (13, 0.0386417005524)
    (14,0.0341867457144)
    (15, 0.0305309280522)
};

\addplot[
    teal!70!black,
    thick,
    mark=triangle*,
    smooth,
    dashed,
] coordinates {
    (3,  0.0714285714286)
    (4, 0.0204081632653)
    (5, 0.0188763436447)
    (6, 0.0160553829244)
    (7, 0.0132867594573)
    (8,0.0118909060896)
    (9,0.0104788450983)
    (10,0.00774998797938)
    (11,0.00709923594580)
    (12,0.00611936000480)
    (13,0.0053527745443)
    (14,0.00461617016647)
    (15,0.00411944171620)
};

\addplot[
    blue,
    mark=*,
] coordinates {
    (3,1)
    (4,0.888403296252)
    (5,0.887823925972)
    (6,0.883497191289)
    (7, 0.883429354473)
    (8, 0.883042925972)
    (9,0.883010181663)
    (10, 0.882975626582)
    (11,0.882970067681)
    (12,0.882965951854)
    (13, 0.882965698619)
    (14,0.882965510692)
    (15, 0.882965492794)
};
\addplot[
    red,
    mark=square*,
    smooth,
] coordinates {
    (3,0.166666666667)
    (4,0.128634139321)
    (5,0.0942432212713)
    (6,0.0934267106072)
    (7, 0.0765082024852)
    (8, 0.0693755633803)
    (9,0.0628893212066)
    (10, 0.0561233532954)
    (11,0.0499853518999)
    (12,0.0452209650396)
    (13, 0.0402331921270)
    (14,0.0357178415605)
    (15, 0.0319260144187)
};

\addplot[
    teal!70!black,
    mark=triangle*,
    smooth,
] coordinates {
    (3,  0.0714285714286)
    (4, 0.0204081632653)
    (5, 0.0190122942286)
    (6, 0.0161511430910)
    (7, 0.0132867594573)
    (8,0.0119312370483)
    (9,0.0104788450983)
    (10,0.00774998797938)
    (11,0.00710713199999)
    (12,0.00613208403235)
    (13,0.00535277454438)
    (14,0.00461617016647)
    (15,0.00411996427336)
};
\end{semilogyaxis}
\pgfextractx{\dimen0}{\pgfpointanchor{current axis}{south}}
\edef\couplingAxisCenter{\the\dimen0}
\pgfextractx{\dimen0}{\pgfpointanchor{current bounding box}{west}}
\edef\couplingPictureLeft{\the\dimen0}
\pgfextractx{\dimen0}{\pgfpointanchor{current bounding box}{east}}
\edef\couplingPictureRight{\the\dimen0}
\ifdim\dimexpr\couplingPictureRight-\couplingPictureLeft\relax>\linewidth
    \xdef\couplingCaptionOffset{\the\dimexpr
        \couplingAxisCenter-\couplingPictureLeft-\linewidth/2\relax}
\else
    \xdef\couplingCaptionOffset{\the\dimexpr
        \couplingAxisCenter-(\couplingPictureLeft+\couplingPictureRight)/2\relax}
\fi
\xdef\couplingCaptionRightMargin{\the\dimexpr-\couplingCaptionOffset\relax}
\end{tikzpicture}
        \captionsetup{margin={\couplingCaptionOffset,\couplingCaptionRightMargin},
            justification=centering,singlelinecheck=false}
        \caption{$+-$-channel bounds.}
        \label{fig:+-firstisolatedstate}
    \end{subfigure}\hfill
    \begin{subfigure}[t]{0.49\linewidth}
        \centering
\begin{tikzpicture}
\begin{semilogyaxis}[
    clip=false,
    width=\linewidth,
    height=6cm,
    xlabel={$k_{\text{max}}$},
    ylabel={},
    ylabel style={rotate=-90},
    xmin=3,
    xmax=15,
    ymin=0.0001,
    ymax=1,
     grid=both,
      yminorgrids=false,
     minor grid style={gray!20},
     major grid style={gray!20},
    legend pos=south west,
    legend cell align=left,
    mark size=2pt,
    tick label style={font=\footnotesize},
    label style={font=\small},
     yticklabel pos=upper,
    xtick={3,6,9,12,15},
]

\addplot[
    blue,
    mark=*,
] coordinates {
    (3,1)
    (4,1)
    (5,1)
    (6,1)
    (7,1)
    (8,1)
    (9,1)
    (10,1)
    (11,1)
    (12,1)
    (13,1)
    (14,1)
    (15,1)
};

\addplot[
    red,
    mark=square*,
    smooth,
] coordinates {
    (3,0.142857142857)
    (4,0.113973284025)
    (5,0.0946919248114)
    (6,0.0931575464547)
    (7, 0.0918508285724)
    (8, 0.0917902396273)
    (9,0.0916181247857)
    (10, 0.0915889112574)
    (11,0.0915449508676)
    (12,0.0915361332775)
    (13, 0.0915276079392)
    (14,0.0915256481045)
    (15, 0.0915246186665)
};

\addplot[
    teal!70!black,
    mark=triangle*,
    smooth,
] coordinates {
    (3,  0.0476190476190)
    (4, 0.00871054804740)
    (5, 0.00448727096703)
    (6, 0.00380454259219)
    (7, 0.00320720317014)
    (8,0.00254538813706)
    (9,0.00236208899001)
    (10,0.00205665092504)
    (11,0.00177953032079)
    (12,0.00150142865047)
    (13,0.00127024470641)
    (14,0.00108827100313)
    (15,0.000931461696403)
};

\addplot[
    blue,
    mark=*,
    dashed,
    thick,
] coordinates {
    (3,1)
    (4,1)
    (5,1)
    (6,1)
    (7,1)
    (8,1)
    (9,1)
    (10,1)
    (11,1)
    (12,1)
    (13,1)
    (14,1)
    (15,1)
};

\addplot[
    red,
    dashed,
    thick,
    mark=square*,
    smooth,
] coordinates {
    (3,0.121951219512)
    (4,0.0948766603416)
    (5,0.0808438851720)
    (6,0.0779670757955)
    (7, 0.0714035638455)
    (8, 0.0652596017375)
    (9,0.0580281565396)
    (10, 0.0514197720323)
    (11,0.0459809960459)
    (12,0.0396903884932)
    (13, 0.0330619803419)
    (14,0.0266703644413)
    (15, 0.0214428196626)
};

\addplot[
    teal!70!black,
    thick,
    mark=triangle*,
    smooth,
    dashed,
] coordinates {
    (3,  0.04)
    (4, 0.00595890551876)
    (5, 0.00303643651968)
    (6, 0.00274062056857)
    (7, 0.00224400118476)
    (8,0.00169453831902)
    (9,0.00154468774063)
    (10,0.00120986347883)
    (11,0.000902138172473)
    (12,0.000720532457274)
    (13,0.000563969393213)
    (14,0.000437932141344)
    (15,0.000339810320177)
};

\end{semilogyaxis}
\pgfextractx{\dimen0}{\pgfpointanchor{current axis}{south}}
\edef\couplingAxisCenter{\the\dimen0}
\pgfextractx{\dimen0}{\pgfpointanchor{current bounding box}{west}}
\edef\couplingPictureLeft{\the\dimen0}
\pgfextractx{\dimen0}{\pgfpointanchor{current bounding box}{east}}
\edef\couplingPictureRight{\the\dimen0}
\ifdim\dimexpr\couplingPictureRight-\couplingPictureLeft\relax>\linewidth
    \xdef\couplingCaptionOffset{\the\dimexpr
        \couplingAxisCenter-\couplingPictureLeft-\linewidth/2\relax}
\else
    \xdef\couplingCaptionOffset{\the\dimexpr
        \couplingAxisCenter-(\couplingPictureLeft+\couplingPictureRight)/2\relax}
\fi
\xdef\couplingCaptionRightMargin{\the\dimexpr-\couplingCaptionOffset\relax}
\end{tikzpicture}
        \captionsetup{margin={\couplingCaptionOffset,\couplingCaptionRightMargin},
            justification=centering,singlelinecheck=false}
        \caption{$++$-channel bounds.}
        \label{fig:++firstisolatedstate}
    \end{subfigure}
    \caption{Upper bounds on the normalized squared coupling
$(g_{1,J}^{X})^2/a_{2,0}^{(+-)}$ as a function of the
truncation order $k_{\max}$ of the null constraints, for photon
scattering ($h=1$) with $\alpha=2$ and $G=0$.
The first isolated mass level is at $m_1^2=1$, with
$\Lambda^2=1.2m_1^2$.
(a) The $+-$ trial spectrum at $m_1^2$ allows spins
$2,\ldots,J$. Blue, red, and teal curves correspond to
$J=2,3,4$, respectively. Solid curves also allow spin-0
and spin-two $++$ states at the same mass; dashed curves
exclude them.
(b) The $++$ trial spectrum at $m_1^2$ allows all even spins
from $0$ to $J$. Blue, red, and teal curves correspond to
$J=0,2,4$, respectively. Solid curves also allow a spin-two
$+-$ state at the same mass; dashed curves exclude it.
The analytic constraints require the $J=3,4$ couplings in
(a), the $J=4$ couplings in both cases of (b), and the
$J=2$ coupling for the dashed curves in (b) to vanish.}
    \label{fig:isolated-state-couplings}
\end{figure}

For the examples in Figure~\ref{fig:isolated-state-couplings},
we consider photon scattering ($h=1$) with $\alpha=2$ and no
gravity ($G=0$), fixing the first isolated mass level at
$m_1^2=1$ and the cutoff at $\Lambda^2=1.2m_1^2$.
Figure~\ref{fig:+-firstisolatedstate} tests the first-level
$+-$ spin constraint of Theorem~\ref{thm:+-SSC}.
Figure~\ref{fig:++firstisolatedstate} tests the relation
between the $++$ and $+-$ spectra established by
Theorem~\ref{thm:spinorder}.

In Figure~\ref{fig:+-firstisolatedstate}, the blue, red, and
teal curves bound the $+-$ couplings with $J=2,3,4$,
respectively. Solid curves allow spin-0 and spin-two $++$
states at the same mass, while dashed curves exclude them.
Theorem~\ref{thm:+-SSC} requires $J_1^{+-}=2$, so the
$J=3,4$ couplings must vanish in both cases. The numerical
bounds display the expected distinction: the blue curves
settle near non-zero values, while the red and teal curves
continue to decrease as $k_{\max}$ increases.

In Figure~\ref{fig:++firstisolatedstate}, the blue, red, and teal curves instead bound the $++$-channel couplings with $J=0,2,4$. Solid curves allow a spin-two $+-$-channel state at the same mass; dashed curves exclude it, leaving no $+-$-support at or below this mass. Theorem~\ref{thm:spinorder} requires such support for a non-zero spin-two $++$-channel coupling. Correspondingly, the solid red curve settles near a non-zero value, whereas the dashed red curve continues to decrease. The blue $J=0$ bounds remain non-zero in both cases. The teal $J=4$ bounds decrease in both cases, consistent with the absence of $+-$-support of spin at least $4$ at or below this mass. These trends provide numerical support for the ordering between the two helicity spectra.

Finally we comment that in \cite{EcknerEtAl2025} it was reported that in graviton scattering the $++$-channel isolated states did not obey the same sequential spin constraints derived in the case of scalar scattering \cite{BermanGeiser}. In particular, they found that a $J_1^{++}=4$, $J_2^{++}=4$, and $J_3^{++}=8$ pattern, was consistent numerically. This is agrees with the bound on $J_n^{++}$ in Theorem \ref{thm:spinorder}. Indeed, as long as $J_3^{+-}=8$ and $m_3^{+-}\leq m_3^{++}$, this pattern of maximum $++$ spins is consistent. 

\section{Sequential mass constraints}
\label{sec:SMC}

The spin constraints of Section~\ref{sec:SSCs} restrict the order in
which higher spins can appear. We now bound the separation between
their first-appearance masses. Recall that $\tau_\ell^{+-}$ is the
lowest squared mass of a $+-$-channel level whose maximum spin is
\emph{at least} $\ell$, with $\tau_\ell^{+-}=\Lambda^2$ if no such
level occurs below the cutoff. The spectrum, these thresholds, and
$\Lambda$ remain fixed throughout this Section.

\subsection{The sequential mass constraint in the $+-$-channel}

\begin{theorem}[Sequential mass constraint]
\label{thm:SMC}
Let $\mathcal L(0)\le\ell<\ell'<\ell''$ be integers, with
$\ell$ and $\ell''$ even, and define
\begin{equation}
 \vartheta=\frac{\ell''-\ell'}{\ell''-\ell}\in(0,1),
 \label{eq:theta}
\end{equation}
so that $\ell'=\vartheta\ell+(1-\vartheta)\ell''$.
For $M>0$, introduce
\begin{align}
 \eta(t;M^2)\equiv\operatorname{arccosh}\!\left(1+\frac{2t}{M^2}\right)
         =2\operatorname{arcsinh}\!\left(\frac{\sqrt t}{M}\right),
 \qquad t\ge0.
\end{align}
For every finite $M$, the thresholds obey
\begin{equation}
 \eta(\tau_{\ell'}^{+-};M^2)
 \ge
 \vartheta\eta(\tau_\ell^{+-};M^2)
 +(1-\vartheta)\eta(\tau_{\ell''}^{+-};M^2).
 \label{eq:rapiditySMC}
\end{equation}
Taking the rescaled large-$M$ limit gives
\begin{equation}
 \boxed{\;
 \sqrt{\tau_{\ell'}^{+-}}
 \ge
 \vartheta\sqrt{\tau_\ell^{+-}}
 +(1-\vartheta)\sqrt{\tau_{\ell''}^{+-}}.
 \;}
 \label{eq:sqrtSMC}
\end{equation}
\end{theorem}

The parameter $M$ is an auxiliary lower cutoff on positive weighted averages used in the following proof. We first establish the
inequality at each finite $M$ and only then take its large-$M$ limit to obtain \eqref{eq:sqrtSMC}.

\begin{proof}
Fix an arbitrary finite $M>0$ and set $m^{++}=m^{+-}=M$ in
\eqref{eq:B++defn}--\eqref{eq:B+-defn}. Thus
\begin{equation}
 B_r^X(t;M)
 =
 \left\langle
 \frac{1}{\mu^{r}}d^J_{\lambda_X,\lambda_X}
       \!\left(1+\frac{2t}{\mu}\right)
 \right\rangle_X^M,
 \qquad
 \lambda_{++}=0,\quad\lambda_{+-}=2h.
 \label{eq:olBdefn}
\end{equation}
For integer $r\ge\mathcal L(0)$,
Lemma~\ref{lem:B-convergence} gives \eqref{eq:(E)} and \eqref{eq:(S)}
for these functions at every finite $M$, with the same original
thresholds $\tau_r^{+-}$.

\medskip
\noindent\emph{Angular interpolation.}
At $s=\mu$, define
\begin{align}
 \eta(t;\mu)=\operatorname{arccosh}\!\left(1+\frac{2t}{\mu}\right).
\end{align}
The kinematic relation $\cos\theta=1+2t/\mu$ gives
$\theta=\mathrm{i}\eta(t;\mu)$ after continuation to $t\ge0$.
Thus $\eta$ parameterizes the imaginary scattering angle.
As shown in Appendix~\ref{app:angular}, a diagonal
Wigner $d$-matrix at this imaginary angle is a positive sum of exponentials. Its logarithm is non-decreasing and convex for
$\eta\ge0$.

The reference coordinate $\eta(t;M^2)$ is related to the angle $\eta(t;\mu)$ by
\begin{equation}
 \eta(t;\mu)=\phi_a(\eta(t;M^2)),\qquad
 \phi_a(x)=2\operatorname{arcsinh}\!\left(a\sinh\frac{x}{2}\right),
 \qquad a=\frac{M}{\sqrt\mu}\leq 1.
 \label{eq:rapiditymap}
\end{equation}
For $0<a\le1$, $\phi_a$ is increasing and convex on $x\ge0$;
in particular,
\begin{align}
\label{eq:convexityMtomu}
 \phi_a''(x)
 =\frac{a(1-a^2)\sinh(x/2)}
 {2\bigl(1+a^2\sinh^2(x/2)\bigr)^{3/2}}\ge0.
\end{align}
Composition therefore makes the logarithm of every retained
diagonal Wigner $d$-matrix convex in the same variable $\eta(t;M^2)$.

For $t_0,t_1\ge0$, define $t_\vartheta$ by
\begin{equation}
 \eta(t_\vartheta;M^2)
 =
 \vartheta\eta(t_1;M^2)+(1-\vartheta)\eta(t_0;M^2).
 \label{eq:smc-angular-interpolation}
\end{equation}
The choice \eqref{eq:theta} ensures
$\mu^{-\ell'}=(\mu^{-\ell})^\vartheta
(\mu^{-\ell''})^{1-\vartheta}$. Combining this identity with
angular log-convexity gives the point-wise inequality
\begin{align}
 &\frac{1}{\mu^{\ell'}}
 d^J_{\lambda_X,\lambda_X}
       \!\left(1+\frac{2t_\vartheta}{\mu}\right)
 \nonumber\\
 &\qquad\le
 \left[
 \frac{1}{\mu^\ell}
 d^J_{\lambda_X,\lambda_X}
       \!\left(1+\frac{2t_1}{\mu}\right)
 \right]^\vartheta
 \left[
 \frac{1}{\mu^{\ell''}}
 d^J_{\lambda_X,\lambda_X}
       \!\left(1+\frac{2t_0}{\mu}\right)
 \right]^{1-\vartheta}.
 \label{eq:pointwiseholder}
\end{align}
H\"older's inequality for the positive spectral measure then yields
\begin{equation}
 B_{\ell'}^X(t_\vartheta;M)
 \le
 \bigl[B_\ell^X(t_1;M)\bigr]^\vartheta
 \bigl[B_{\ell''}^X(t_0;M)\bigr]^{1-\vartheta}.
 \label{eq:Holdersineq}
\end{equation}
Note that this step also applies if $\ell,\ell',\ell''$ are real, as long as the corresponding generating functions are finite.

\medskip
\noindent\emph{Comparison of the convergence thresholds.}
Fix a finite $M$. If $\tau_{\ell'}^{+-}=\Lambda^2$,
\eqref{eq:rapiditySMC} is immediate because every threshold is
at most $\Lambda^2$. Otherwise suppose, for contradiction, that
\begin{equation}
 \eta(\tau_{\ell'}^{+-};M^2)
 <
 \vartheta\eta(\tau_\ell^{+-};M^2)
 +(1-\vartheta)\eta(\tau_{\ell''}^{+-};M^2).
 \label{eq:SMCcontradiction}
\end{equation}
Continuity allows us to choose
$0\le t_1< \tau_\ell^{+-}$ and
$0\le t_0<\tau_{\ell''}^{+-}$ such that their interpolation
\eqref{eq:smc-angular-interpolation} satisfies
\begin{align}
 \tau_{\ell'}^{+-}<t_\vartheta<\Lambda^2.
\end{align}
The upper inequality follows because $t_\vartheta$ lies between
$t_0$ and $t_1$. Since $\ell,\ell''$ are even, both factors on
the right-hand side of \eqref{eq:Holdersineq} are finite in
both channels by Lemma~\ref{lem:B-convergence}. The divergence
statement of the same Lemma makes the left-hand side infinite in at
least one channel. This contradiction proves
\eqref{eq:rapiditySMC} for every finite $M>0$.

\medskip
\noindent\emph{The large-$M$ limit.}
For fixed $t$,
\begin{equation}
 \frac M2\eta(t;M^2)
 =
 M\operatorname{arcsinh}\!\left(\frac{\sqrt t}{M}\right)
 =
 \sqrt t-\frac{t^{3/2}}{6M^2}+O(M^{-4}).
 \label{eq:smc-rescaled-limit}
\end{equation}
Multiply the already established threshold inequality
\eqref{eq:rapiditySMC} by $M/2$ and take $M\to\infty$, keeping
the spectrum, thresholds and moment orders fixed. This gives
\eqref{eq:sqrtSMC}. Note that this limit is taken after \eqref{eq:rapiditySMC} is established for any $M>0$, and no limit is performed on the generating functions $B_r^X(t;M)$.
\end{proof}

The square-root bound is the strongest constraint in this family.
Indeed, since $x\mapsto\operatorname{arcsinh}(x/M)$ is increasing
and concave for $x\ge0$, \eqref{eq:sqrtSMC} implies
\eqref{eq:rapiditySMC} for every finite $M$.
At the other endpoint, $M\to0^+$ gives,
\begin{align}
 \tau_{\ell'}^{+-}
 \ge (\tau_\ell^{+-})^\vartheta
       (\tau_{\ell''}^{+-})^{1-\vartheta}.
\end{align}
For even $\ell$, choosing
$(\ell,\ell',\ell'')=(\ell,\ell+1,\ell+2)$ gives
\begin{equation}
 \sqrt{\tau_{\ell+2}^{+-}}-\sqrt{\tau_{\ell+1}^{+-}}
 \le
 \sqrt{\tau_{\ell+1}^{+-}}-\sqrt{\tau_\ell^{+-}},
 \qquad \ell\ \text{even}.
 \label{eq:smc-adjacent-gaps}
\end{equation}
Choosing three successive even indices also gives
\begin{align}
 \sqrt{\tau_{\ell+4}^{+-}}-\sqrt{\tau_{\ell+2}^{+-}}
 \le
 \sqrt{\tau_{\ell+2}^{+-}}-\sqrt{\tau_\ell^{+-}},
 \qquad \ell\ \text{even}.
\end{align}
The even spin threshold masses therefore form a concave sequence, and each odd spin threshold lies above the chord between its neighboring even spin thresholds.

\begin{figure}[tp]
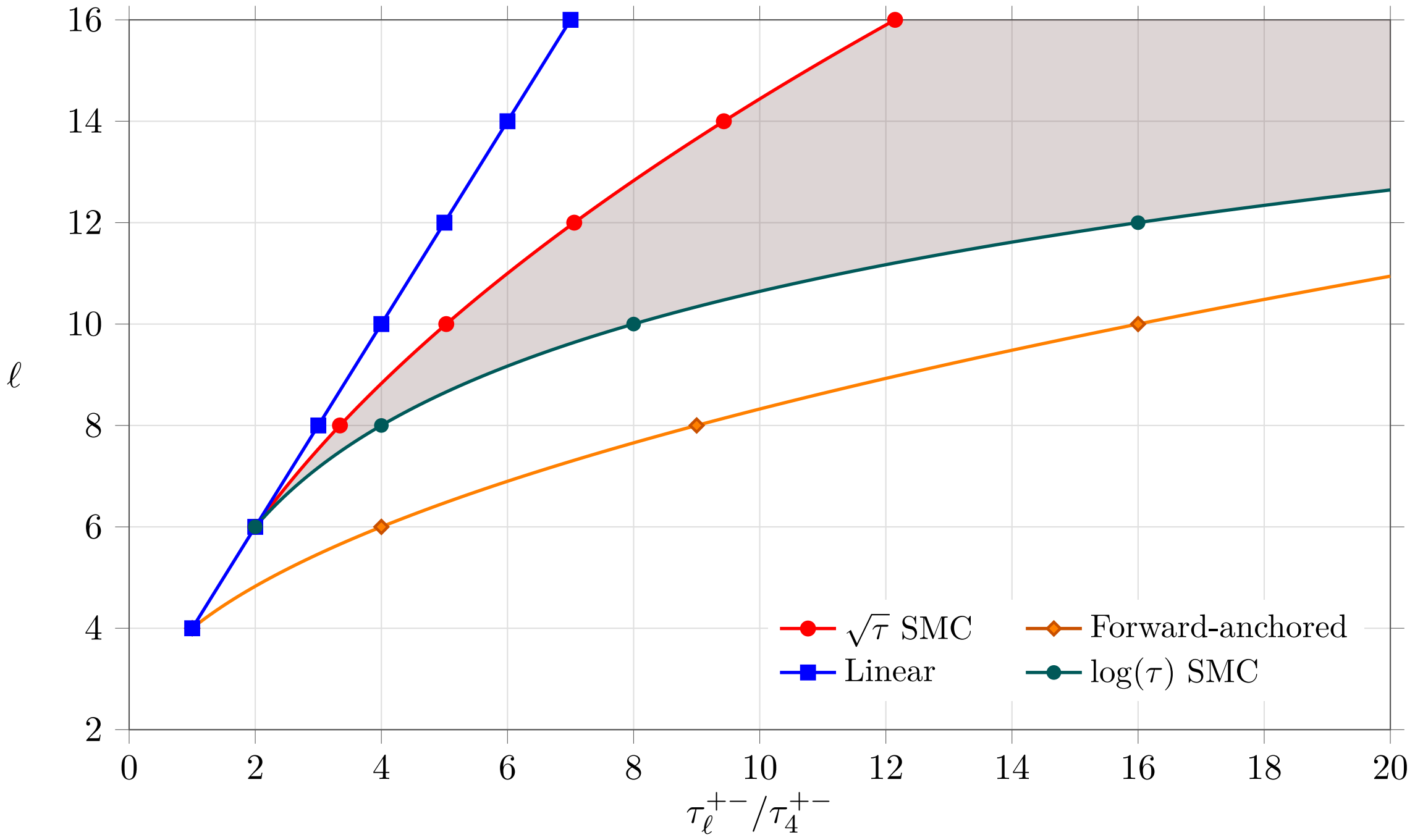

    \centering
    \include{figures/SMCNumerics}
    \caption{Illustrative bounds on $\tau_\ell^{+-}/\tau_4^{+-}$ at even
    integer indices, assuming $\mathcal{L}(0)=4$. With $\tau_6^{+-}=2\tau_4^{+-}$, the red curve
    gives the affine-mass equality pattern of \eqref{eq:sqrtSMC}, and the
    green curve gives the geometric threshold pattern obtained as
    $M\to0^+$ in \eqref{eq:rapiditySMC}. The shaded band shows the
    intermediate finite-$M$ extrapolation bounds; imposing the inequality
    for every $M$ selects the red bound. The blue reference curve has
    $\tau_\ell^{+-}/\tau_4^{+-}=(\ell-2)/2$ at even $\ell\ge4$.
    The orange curve saturates \eqref{eq:gravityanchored}, using only
    $\tau_4^{+-}$ as input, and has $\tau_6^{+-}=4\tau_4^{+-}$.
    Markers indicate even integer indices. The curves illustrate
    necessary inequalities before the cutoff is reached.}
    \label{fig:smcspectrum}
\end{figure}

The even spin thresholds that saturate these bounds form the following sequence,
\begin{equation}
 \sqrt{\tau_{\mathcal{L}(0)+2n}^{+-}}
 =
 \sqrt{\tau_{\mathcal{L}(0)}^{+-}}
 +n\left(
 \sqrt{\tau_{\mathcal{L}(0)+2}^{+-}}-\sqrt{\tau_{\mathcal{L}(0)}^{+-}}
 \right),
 \qquad n=0,1,2,\ldots,
 \label{eq:sqrttrajectory}
\end{equation}
over the range of $n$ before the cutoff is reached. Placing the odd spin thresholds on the same line saturates the permitted odd-intermediate inequalities as well. Figure~\ref{fig:smcspectrum} compares this pattern with the finite-$M$ bounds and the forward-endpoint bound derived next.

\subsection{Constraints on low-spin thresholds}
\label{sec:graviton-endpoint}
The above sequential mass constraints put bounds on any three spin thresholds. A further constraint can be obtained between any two spin thresholds by taking $t_1=0$ in the proof and letting $\ell$ approach $\alpha$. If we consider $B_\ell^{X}(t;M)$ functions of $\ell\in\mathbb{R}$, we can consider convergence of weighted averages for real powers of $\mu$. In Appendix~\ref{sec:forward-derived} we prove that for any $\epsilon>0$ and $M>0$,
\begin{equation}
 B_{\alpha+\epsilon}^X(0;M)
 =
 \left\langle\frac{1}{\mu^{\alpha+\epsilon}}\right\rangle_X^M
 <\infty,
 \qquad \epsilon>0,\quad M>0.
 \label{eq:smc-forward-moment}
\end{equation}
Given this finiteness, we can choose $\ell=\alpha+\epsilon$ in the proof of Theorem \ref{thm:SMC}, and the resulting inequalities will be between the spin thresholds $\tau_{\ell'}^{+-}$ and $\tau_{\ell''}^{+-}$. These inequalities will generically be weaker than those summarized by \eqref{eq:sqrtSMC}, however they do imply new constraints between low lying spin thresholds.

Let $\mathcal{L}(0)\le\ell'<\ell''$ be integers, with $\ell''$ even, and
choose $0<\epsilon<\ell'-\alpha$. The interpolation weight $\vartheta$ is now
\begin{align}
 \vartheta_\epsilon
 =\frac{\ell''-\ell'}{\ell''-\alpha-\epsilon}\in(0,1).
\end{align}
Thus $\ell'=\vartheta_\epsilon(\alpha+\epsilon)
+(1-\vartheta_\epsilon)\ell''$.
Apply \eqref{eq:Holdersineq} with this weight, lower order
$\alpha+\epsilon$, lower transfer $t_1=0$, and upper transfer
$t_0<\tau_{\ell''}^{+-}$. Using \eqref{eq:smc-forward-moment} at the forward endpoint and the same threshold-divergence argument as above yields, for every finite $M$,
\begin{equation}
 (\ell''-\alpha-\epsilon)\eta(\tau_{\ell'}^{+-};M^2)
 \ge
 (\ell'-\alpha-\epsilon)\eta(\tau_{\ell''}^{+-};M^2).
 \label{eq:smc-fractional-interpolation}
\end{equation}
When $\tau_{\ell'}^{+-}=\Lambda^2$, this inequality is automatic;
otherwise its proof uses divergence at a sub-cutoff threshold.
First take $\epsilon\to0$ in this threshold inequality.
Then multiply by $M/2$ and use \eqref{eq:smc-rescaled-limit}.
The result is
\begin{equation}
 \boxed{\;
 (\ell''-\alpha)\sqrt{\tau_{\ell'}^{+-}}
 \ge
 (\ell'-\alpha)\sqrt{\tau_{\ell''}^{+-}},
 \qquad
 \mathcal{L}(0)\le\ell'<\ell'',\quad \ell''\ \text{even}.
 \;}
 \label{eq:gravityanchored}
\end{equation}
As before, neither step takes a limit inside a weighted average, and no uniform bound on \eqref{eq:smc-forward-moment} as $\epsilon\to0$ is required.

We call \eqref{eq:gravityanchored} the forward-anchored mass constraint. Let us restrict now to $\alpha=2$ and $G>0$. The first non-trivial inequality from \eqref{eq:gravityanchored} bounds $\tau_6^{+-}$ with respect to $\tau_4^{+-}$. Combining this with the ordinary $(\ell,\ell',\ell'')=(4,5,6)$ inequality gives
\begin{subequations}
\label{eq:numtest}
\begin{align}
 \tau_6^{+-}&\le4\tau_4^{+-},
 \label{eq:smc-spin4-gap}\\
 \sqrt{\tau_5^{+-}}
 &\ge\frac12\left(
 \sqrt{\tau_4^{+-}}+\sqrt{\tau_6^{+-}}
 \right).
 \label{eq:smc-spin5-threshold}
\end{align}
\end{subequations}
For photons with $\alpha=2$ and $G=0$, $\mathcal L(0)=2$. The ordinary theorem already applies to $(2,3,4)$ and gives
\begin{equation}
 \sqrt{\tau_3^{+-}}
 \ge
 \frac12\left(
 \sqrt{\tau_2^{+-}}+\sqrt{\tau_4^{+-}}
 \right)
 \ge\frac12\sqrt{\tau_4^{+-}}.
 \label{eq:smc-photon-no-gravity}
\end{equation}
For photons with $\alpha=2$ and $G>0$, the baseline order is instead $\mathcal{L}(0)=4$, so a spin-two and -three threshold bound requires additional analysis.

\subsection{Numerical evidence of mass constraints}
\label{ssec:pure-mass-numerics}

We test the graviton bound \eqref{eq:smc-spin4-gap} in a spectrum
whose only massive exchange below $\Lambda$ is a $+-$-channel
spin-four state, taking $h=2$, $\alpha=2$, and $G>0$.
In this setup,
\begin{align}
 \tau_4^{+-}=(m_1^{+-})^2=\frac{\Lambda^2}{R},
 \qquad
 \tau_5^{+-}=\tau_6^{+-}=\Lambda^2.
\end{align}
For a non-zero spin-four coupling, \eqref{eq:smc-spin4-gap}
requires $R\le4$; thus $R>4$ is analytically excluded under
the assumptions used for the forward endpoint.
Here $\Lambda$ is the physical cutoff separating the isolated
state from the unrestricted heavy spectrum.

\begin{figure}[!ht]

\centering
\begin{tikzpicture}
\begin{semilogyaxis}[
  width=0.8\linewidth, height=0.55\linewidth,
  xmin=7.5, xmax=15.8, ymin=1e-6, ymax=5,
  xtick={8,10,12,14},
  xlabel={$k_{\max}$},
  ylabel={$\dfrac{(g_{1,4}^{+-})^2 (m_1^{+-})^8}{8\pi G\,\log (\Lambda/m_{\mathrm{IR}})}$},
  ylabel style={yshift=15pt,rotate=-90},
  grid=both,
    yminorgrids=false,
    minor grid style={gray!20},
     major grid style={gray!20},
  every axis plot/.append style={semithick, mark=*, mark size=1.4pt},
  clip=false,
   yticklabel pos=upper,
]
\addplot[blue,thick,smooth] coordinates {(8,2.25) (10,1.74) (12,1.70) (14,1.66)}
  node[black,right, pos=1] {\small $R=3$};
\addplot[blue,thick,smooth] coordinates {(8,2.0) (10,0.64) (12,0.30) (14,0.14)}
  node[black,right, pos=1] {\small $R=4$};
\addplot[blue,thick,smooth] coordinates {(8,1.75) (10,0.29) (12,0.091) (14,0.017)}
  node[black,right, pos=1] {\small $R=4.5$};
\addplot[blue,thick,smooth] coordinates {(8,1.42) (10,0.145) (12,0.034) (14, 0.002217)}
  node[black,right, pos=1] {\small $R=5$};
\addplot[blue,thick,smooth] coordinates {(8,1.02) (10,0.044) (12,0.0086) (14,1.4e-4)}
  node[black,right, pos=1] {\small $R=6$};
\addplot[blue,thick,smooth] coordinates {(8,0.42) (10,0.0075) (12,8.8e-4) (14,3.1e-6)}
  node[black,right, pos=1] {\small $R=8$};
\end{semilogyaxis}
\end{tikzpicture}
\caption{Numerical upper bounds on the normalized coupling of a single
$+-$-channel spin-four state at
$(m_1^{+-})^2=\tau_4^{+-}=\Lambda^2/R$, for
$R=3,4,4.5,5,6,8$, as the maximum null-constraint order $k_{\max}$
is increased. The setup has $h=2$, $\alpha=2$, $G>0$, and
$\Lambda^2=1$. The construction and spectral discretization are
described in Appendix~\ref{sapp:rung}.}
\label{fig:gapnumerics}
\label{graivty-numerical}
\end{figure}
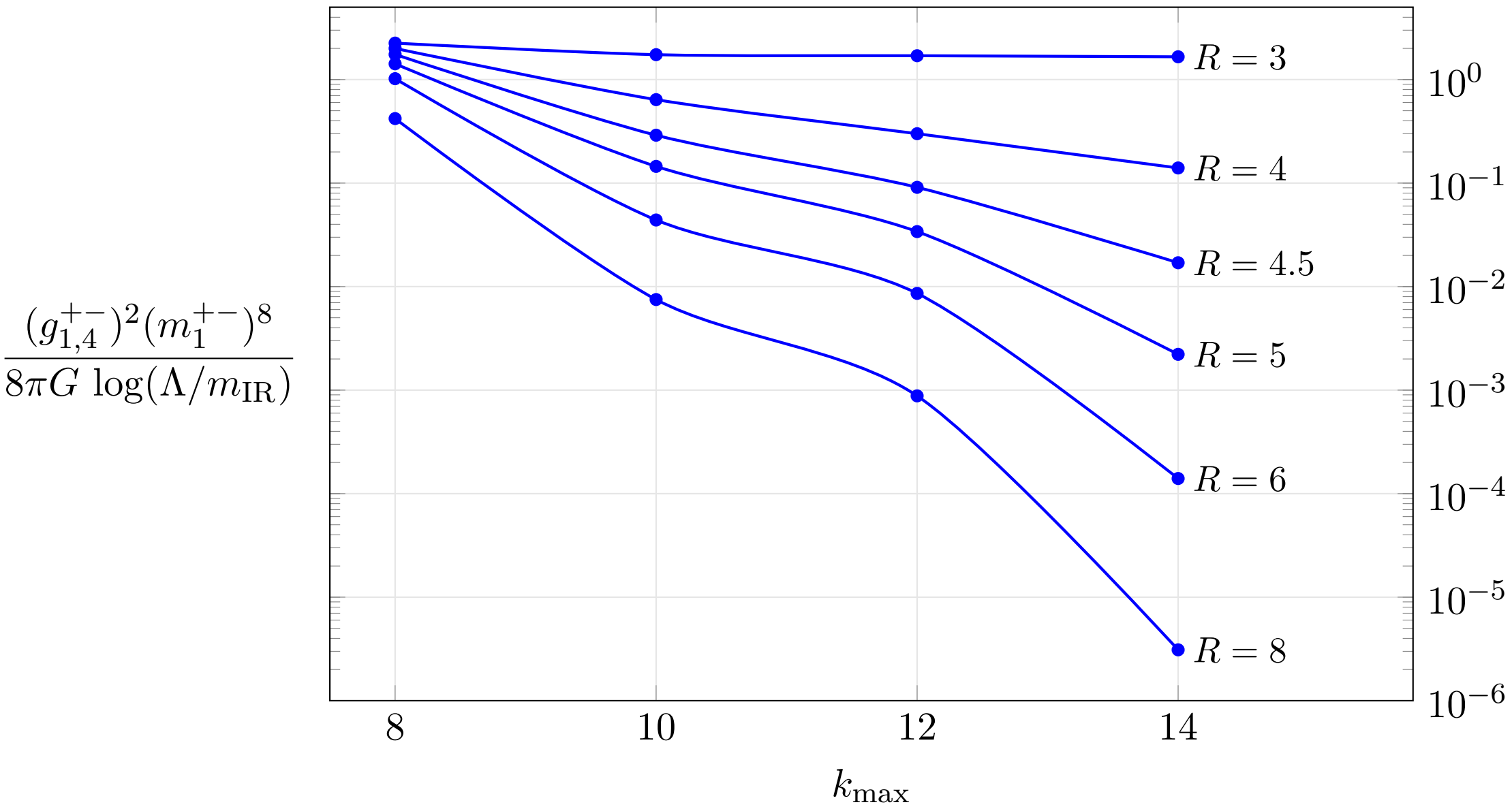

We use the semidefinite program described in
Appendix~\ref{sapp:rung} to bound the normalized spin-four
coupling for $R=3,4,4.5,5,6,8$.
Figure~\ref{fig:gapnumerics} shows the results at
$k_{\max}=8,10,12,14$. The $R=3$ bound changes relatively
little at the largest orders shown, whereas the bounds for
$R\ge4$ decrease rapidly, with stronger suppression at larger
$R$. The behavior for $R>4$ is consistent with the analytic
exclusion. The suppression at $R=4$ also suggests that
saturation may be excluded in this isolated-state setup,
although the finite-order data do not establish a strict
inequality.

\definecolor{cR3}{HTML}{0072B2}   
\definecolor{cR4}{HTML}{D55E00}   
\definecolor{cR45}{HTML}{009E73}  
\definecolor{cR5}{HTML}{E69F00}   
\definecolor{cR6}{HTML}{CC79A7}   
\definecolor{cR8}{HTML}{56B4E9}   

\FloatBarrier

\section{Mixed photon--graviton constraints}
\label{sec:mixedamplitudes}
The previous sections derived analytic constraints on the spectra participating in elastic four-photon $(h=1)$ and four-graviton $(h=2)$ scattering amplitudes. This Section is devoted to constraining the spectra that participate in mixed photon--graviton scattering amplitudes. In particular, we now consider scattering amplitudes with two external photons and two external gravitons. The analogous positivity and crossing relations that were essential in Sections \ref{sec:dispersion}, \ref{sec:SSCs}, and \ref{sec:SMC} are now weaker for mixed amplitudes. Nevertheless, we are able to derive a constraint on the spectra in a subsector of mixed amplitudes which is similar to the ordering of thresholds across scattering channels discussed in Section \ref{sec:crosschannel}.

This Section uses a slightly modified notation to better distinguish between quantities in mixed photon--graviton amplitudes and four-photon and -graviton amplitudes.
\subsection{Mixed amplitudes}
In this Section, we list the relevant new amplitudes, showing their partial-wave expansions, and the positivity conditions on their spectral densities. We then set up our analyticity and spectrum assumptions, and derive dispersion relations and define new generating functions that will be important tools in the proof.

For elastic scattering of photons $h=1$ and gravitons $h'=2$, there are two polarization configurations with non-negative $s$-channel discontinuities. Considering the process with particle ordering $1^h+2^{h'}\to 3^{h'}+4^h$, we denote these amplitudes as $\mathcal{A}^{h,h'}_{+-+-}(s,t)$ and $\mathcal{A}^{h,h'}_{++--}(s,t)$. They admit the partial-wave expansions
\begin{align}
    &\mathcal{A}^{h,h'}_{+-+-}(s,t)=\sum_{J=h'+h}^\infty8\pi(2J+1)a_J^{h,-h'}(s)d_{h'+h,h'+h}^J(z),\\
    &\mathcal{A}^{h,h'}_{++--}(s,t)=\sum_{J=h'-h}^\infty8\pi(2J+1)a_J^{h,h'}(s)d_{h'-h,h'-h}^J(z).
\end{align}
The imaginary parts of the partial-wave coefficients, $\rho_J^{h,-h'}(s)$ and $\rho_J^{h,h'}(s)$ respectively, are non-negative,
\begin{align}
\label{eq:mixrhos}
    \rho_J^{h,-h'}(s)\equiv \text{Im }a_J^{h,-h'}(s)\geq0,\quad \rho_J^{h,h'}(s)\equiv \text{Im }a_J^{h,h'}(s)\geq0.
\end{align}

In this mixed system there are also inelastic scattering processes like $1^{h}+2^{h}\to 3^{h'}+4^{h'}$, which convert two photons into two gravitons. We denote the amplitude which defines the $s$-channel discontinuity we use in this Section as $\mathcal{A}^{h,h}_{+-+-}(s,t)$, and write its partial-wave expansion together with the amplitude $\mathcal{A}^{h,h}_{+--+}(s,t)$ related by $(t,u)$ crossing 
\begin{align}
    &\mathcal{A}^{h,h}_{+-+-}(s,t)=\sum_{J=2h'}^\infty8\pi(2J+1)a_J^{h,-h}(s)d_{2h,2h'}^J(z),\\
    &\mathcal{A}^{h,h}_{+--+}(s,t)=\sum_{J=2h'}^\infty8\pi(2J+1)a_J^{h,-h}(s)(-1)^{J-2h}d_{2h,-2h'}^J(z).
\end{align}
The partial-wave coefficient $a_J^{h,-h}(s)$ discontinuity $\rho_J^{h,-h}(s)$ is constrained by unitarity to obey a Cauchy--Schwarz inequality involving the spectral densities of the four-photon and -graviton amplitudes, now denoted as $\rho_J^{h,+-}(s)$ and $\rho_J^{h',+-}(s)$ respectively,
\begin{align}
\label{eq:|c|^2<12}
    |\rho_J^{h,-h}(s)|^2\leq \rho_J^{h,+-}(s)\rho_J^{h',+-}(s).
\end{align}
Furthermore, CPT invariance and Bose symmetry imply that $\rho^{h,-h}_J(s)\in \mathbb{R}$ \cite{SpinBootstrap}. Again, these spectral functions are considered to be distribution-valued. For values of $s$ at which they have Dirac $\delta$-function support, the positivity constraints \eqref{eq:mixrhos} and \eqref{eq:|c|^2<12} should be understood as constraints on the $\delta$-function coefficients.

These four amplitudes are all related by crossing relations, summarized by
\begin{align}
\label{eq:mixedcrossing}
    \mathcal{A}^{h,h'}_{+-+-}(s,t)=\mathcal{A}^{h,h'}_{++--}(u,t)=\mathcal{A}^{h,h}_{+-+-}(t,s)=\mathcal{A}^{h,h}_{+--+}(t,u).
\end{align}
There are of course other polarization configurations in this mixed system that are related to the above four by crossing. 
\subsubsection{Analyticity and spectral assumptions}
\label{ssec:analyticity2}
Here we make similar assumptions as in Section \ref{ssec:analyticity1}. In the Regge limit we assume the scattering amplitudes are polynomially bounded in the same way, so that for a non-negative integer $\alpha$ and sufficiently small $t<0$,
\begin{align}
    \label{eq:mixRegge}
    \lim_{|s|\to\infty}\frac{\mathcal{A}^{x,y}_{\lambda_1\lambda_2\lambda_3\lambda_4}(s,t)}{s^\alpha}=0.
\end{align}

Working in a weak-coupling approximation in which the amplitudes are meromorphic below some cutoff $\Lambda^2$, we assume each spectral function $\rho^X_J(s)$ discussed above is Dirac $\delta$-function supported for $s<\Lambda^2$, with a discrete set of isolated states. For each scattering channel $X=(h,+-),(h',+-),(h,h'),(h,-h'),(h,-h)$, we characterize these isolated states by their mass $m_p^X$, maximum spin $J_p^X$, as well as the spin-$\ell$ thresholds $\tau_\ell^X$.

The Cauchy--Schwarz inequality \eqref{eq:|c|^2<12} constrains the mass and spin values when $J\geq 2h'$ of the isolated states in the inelastic channel $\rho^{h,-h}_J(s)$ to be present in both four-photon and -graviton $+-$-channels $\rho^{h,+-}_J(s)$ and $\rho_J^{h',+-}(s)$. In particular, if there is an isolated state in $\rho^{h,-h}_J(s)$ at $s=(m_p^{h,-h})^2$, \eqref{eq:|c|^2<12} implies that both $\rho^{h,+-}_J(s)$ and $\rho^{h',+-}_J(s)$ must have an isolated state with the same mass and spin. Consequently, positivity implies the following relationship between the three corresponding thresholds
\begin{align}
\label{eq:thresholdorderingmixed1}
    \tau_\ell^{h,-h}\geq \max\left(\tau_\ell^{h,+-},\tau_\ell^{h',+-}\right),\quad \ell\geq 2h'.
\end{align}
\begin{figure}
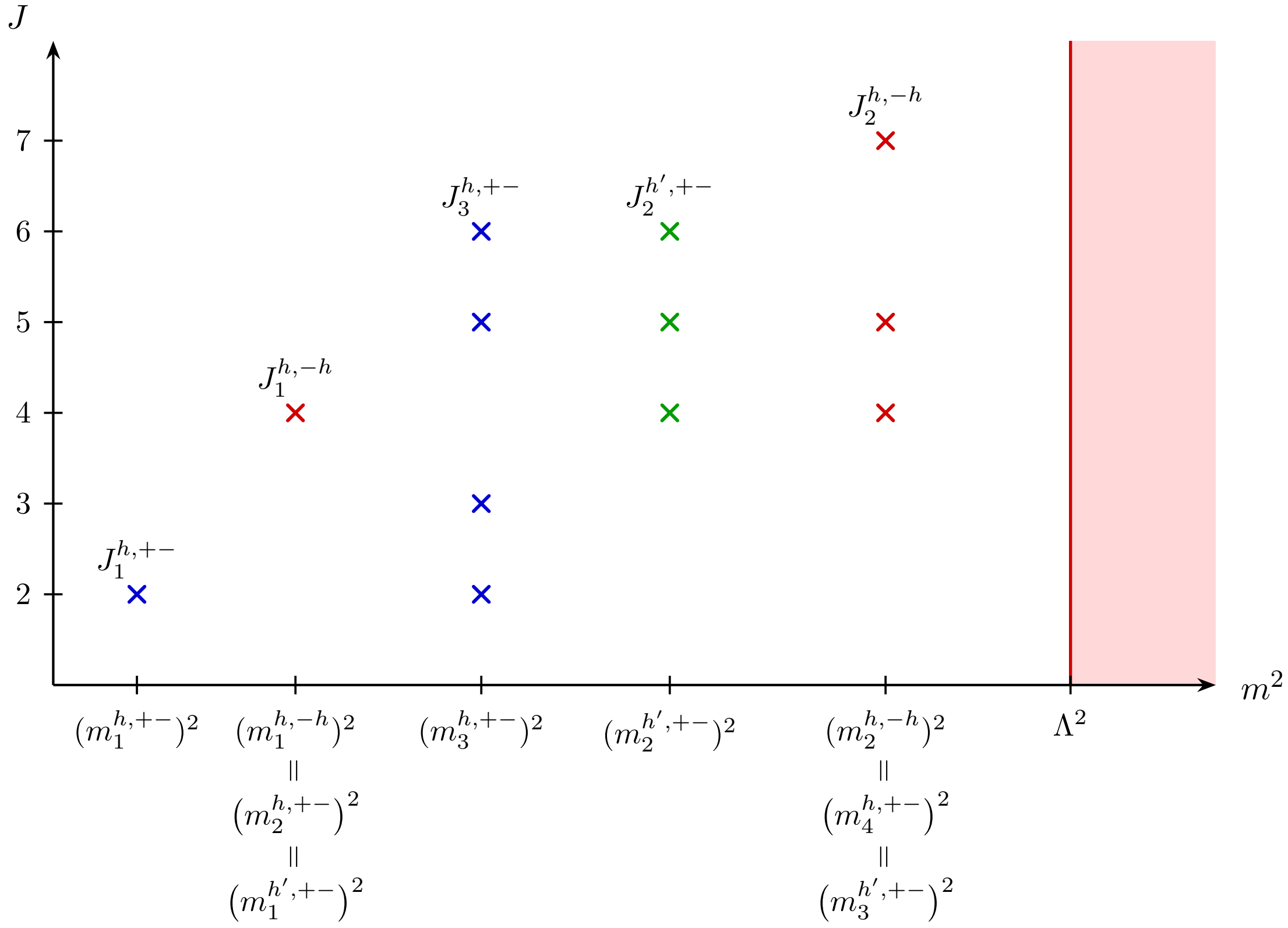

    \centering
    \setlength{\abovecaptionskip}{0pt}
    \include{figures/mixedChewFrautschi}
    \caption{A Chew--Frautschi plot of the weakly-coupled opposite helicity channel isolated states. Blue and green marks indicate states that appear only in the four-photon or -graviton amplitude $+-$-channel, respectively. Red marks indicate states that appear in the mixed $(h,-h)$-channel, as well as the four-photon and -graviton amplitude $+-$-channels. The thresholds obey \eqref{eq:thresholdorderingmixed1}.
    }
    \label{fig:mixedChewFrautschi}
\end{figure}
As before, there are also possible massless exchanges contributing to these amplitudes, such as from a graviton when $G>0$. In this Section we explicitly subtract this contribution from all amplitudes, denoting the resulting subtracted amplitudes generically as $\mathcal{A}^{x,y}_{\lambda_1\lambda_2\lambda_3\lambda_4}(s,t;0)$. For instance, the subtracted amplitude $\mathcal{A}^{h,h'}_{+-+-}(s,t;0)$ takes the explicit form
\begin{align}
    \mathcal{A}^{h,h'}_{+-+-}(s,t;0)\equiv \mathcal{A}^{h,h'}_{+-+-}(s,t)+8\pi G\frac{s^{h'-h}u^{4-h'+h}}{stu}.
\end{align}
The graviton exchange is subtracted from rest of the amplitudes in a way that respects the crossing relations \eqref{eq:mixedcrossing}. This modifies the Regge boundedness criterion \eqref{eq:mixRegge} such that each subtracted amplitude at least satisfies for fixed $t<0$,
\begin{align}
    \lim_{|s|\to\infty}\frac{\mathcal{A}^{x,y}_{\lambda_1\lambda_2\lambda_3\lambda_4}(s,t;0)}{s^{\mathcal{J}(0)}}=0,\quad \mathcal{J}(0)=1+\max(\alpha-1,J_0),
\end{align}
with $J_0=2$. For the purposes of this Section, we will not need to subtract any massive isolated states.

After subtracting all possible massless exchanges, the amplitudes admit low-energy Taylor series expansions in the Mandelstam invariants around $s,t=0$. We therefore write,
\begin{subequations}
    \begin{align}
        &\mathcal{A}^{h,h'}_{+-+-}(s,t;0)=\sum_{k\geq 0}\sum_{q=0}^ka^{h,-h'}_{k,q}s^{k-q}t^q,\\
        &\mathcal{A}^{h,h'}_{++--}(s,t;0)=\sum_{k\geq 0}\sum_{q=0}^ka^{h,h'}_{k,q}s^{k-q}t^q,\\
        &\mathcal{A}^{h,h}_{+-+-}(s,t;0)=\sum_{k\geq 0}\sum_{q=0}^ka^{h,-h}_{k,q}s^{k-q}t^q,\\
         &\mathcal{A}^{h,h}_{+--+}(s,t;0)=\sum_{k\geq 0}\sum_{q=0}^k\widetilde{a}^{h,-h}_{k,q}s^{k-q}t^q.
    \end{align}
\end{subequations}
Because of the crossing relations amongst the amplitudes as in \eqref{eq:mixedcrossing}, the Wilson coefficients also satisfy crossing relations. For instance, 
\begin{align}
\label{eq:mixedcrossing}
    a^{h,-h'}_{k,k-q}=a^{h,-h}_{k,q},\quad a^{h,h'}_{k,k-q}=\widetilde{a}^{h,-h}_{k,q}.
\end{align}
\subsubsection{Dispersion relations and generating functions}
We write down as before the following fixed $t<0$ contour integrals enclosing $s=0$
\begin{subequations}
    \begin{align}
    A^{h,-h'}_\ell(t;0)&\equiv\oint_{s=0}\frac{\dd s}{2\pi\mathrm{i}}\frac{\mathcal{A}_{+-+-}^{h,h'}(s,t;0)}{s^{\ell+1}},\\
    A^{h,h'}_\ell(t;0)&\equiv\oint_{s=0}\frac{\dd s}{2\pi\mathrm{i}}\frac{\mathcal{A}_{++--}^{h,h'}(s,t;0)}{s^{\ell+1}},\\
    \label{eq:Ah-h}
    A^{h,-h}_\ell(t;0)&\equiv \oint_{s=0}\frac{\dd s}{2\pi\mathrm{i}}\frac{\mathcal{A}_{+-+-}^{h,h}(s,t;0)}{s^{\ell+1}},\\
    \label{eq:~Ah-h}
    \widetilde{A}^{h,-h}_\ell(t;0)&\equiv \oint_{s=0}\frac{\dd s}{2\pi\mathrm{i}}\frac{\mathcal{A}_{+--+}^{h,h}(s,t;0)}{s^{\ell+1}}.
\end{align}
\end{subequations}
When $\ell\geq\mathcal{J}(0)$, these contours can be deformed to a large circle at infinity, resulting in the following dispersive representations,
\begin{subequations}
\begin{align}
    A^{h,-h'}_\ell(t;0)&=\left\langle\frac{1}{\mu^\ell}d_{h'+h,h'+h}^J\left(1+\frac{2t}{\mu}\right)\right\rangle_{h,-h'}^{m_1^{h,-h'}}\nonumber\\
    &\phantom{=}+\left\langle\frac{1}{\mu^\ell}\frac{(-1)^{\ell}}{(1+t/\mu)^{\ell+1}}d_{h'-h,h'-h}^J\left(1+\frac{2t}{\mu}\right)\right\rangle_{h,h'}^{m_1^{h,h'}},\\
    A^{h,h'}_\ell(t;0)&=\left\langle\frac{1}{\mu^\ell}d_{h'-h,h'-h}^J\left(1+\frac{2t}{\mu}\right)\right\rangle_{h,h'}^{m_1^{h,h'}}\nonumber\\
    &\phantom{=}+\left\langle\frac{1}{\mu^\ell}\frac{(-1)^{\ell}}{(1+t/\mu)^{\ell+1}}d_{h'+h,h'+h}^J\left(1+\frac{2t}{\mu}\right)\right\rangle_{h,-h'}^{m_1^{h,-h'}},\\
    \label{eq:Ch-h}
    A_\ell^{h,-h}(t;0)&=\left\langle\frac{1}{\mu^\ell}d_{2h,2h'}^J\left(1+\frac{2t}{\mu}\right)\right\rangle_{h,-h}^{m_1^{h,-h}}\nonumber\\
    &\phantom{=}+\left\langle\frac{1}{\mu^\ell}\frac{(-1)^{\ell}(-1)^{J+h-h'}}{(1+t/\mu)^{\ell+1}}d_{h'-h,h-h'}^J\left(1+\frac{2t}{\mu}\right)\right\rangle_{h,h'}^{m_1^{h,h'}}, \\
     \label{eq:~Ch-h}
    \widetilde{A}_\ell^{h,-h}(t;0)&=\left\langle\frac{(-1)^{J-2h}}{\mu^\ell}d_{2h,-2h'}^J\left(1+\frac{2t}{\mu}\right)\right\rangle_{h,-h}^{m_1^{h,-h}}\nonumber\\
    &\phantom{=}+\left\langle\frac{1}{\mu^\ell}\frac{(-1)^{\ell}(-1)^{J-h'-h}}{(1+t/\mu)^{\ell+1}}d_{h'+h,-h'-h}^J\left(1+\frac{2t}{\mu}\right)\right\rangle_{h,-h'}^{m_1^{h,-h'}},
\end{align}
\end{subequations}
where $\langle\,\cdot\,\rangle_{h,-h'}^m$ and $\langle\,\cdot\,\rangle_{h,h'}^m$ are weighted averages associated with the non-negative spectral densities $\rho_J^{h,-h'}(\mu)$ and $\rho_J^{h,h'}(\mu)$, respectively, defined similarly as in \eqref{eq:heavyaverage}, and $m_1^{h,-h'}$ and $m_1^{h,h'}$ are the first isolated state masses in their respective channels. The weighted average $\langle\,\cdot\,\rangle_{h,-h}^m$ is also defined similarly with respect to $\rho_J^{h,-h}(\mu)$, with $m_1^{h,-h}$ the first isolated state mass, but in this case it is not a positive definite average.

As in Section \ref{sec:dispersion}, these dispersion relations motivate defining the following manifestly non-negative auxiliary Wilson coefficients when they are finite,
\begin{subequations}
\label{eq:mixedb>0defn}
    \begin{align}
    b^{h,-h'}_{k,q}&\equiv \left\langle\frac{1}{\mu^k}v_{J,q}^{h'+h,h'+h}\right\rangle_{h,-h'}^{m_1^{h,-h'}}\geq 0,\\
    b^{h,h'}_{k,q}&\equiv \left\langle\frac{1}{\mu^k}v_{J,q}^{h'-h,h'-h}\right\rangle_{h,h'}^{m_1^{h,h'}}\geq 0.
\end{align}
\end{subequations}
Appendix \ref{app:A} demonstrates that these are finite as long as $k-q\geq\mathcal{L}(0)=2\lceil\mathcal{J}(0)/2\rceil$. In a similar fashion to the previous sections, it will be useful to define the functions,
\begin{subequations}
\begin{align}
    B_\ell^{h,-h'}\left(t;m^{h,-h'}\right)&\equiv\left\langle\frac{1}{\mu^{\ell}}d^J_{h'+h,h'+h}\left(1+\frac{2t}{\mu}\right)\right\rangle_{h,-h'}^{m^{h,-h'}},\\
    B_\ell^{h,h'}\left(t;m^{h,h'}\right)&\equiv\left\langle\frac{1}{\mu^{\ell}}d^J_{h'-h,h'-h}\left(1+\frac{2t}{\mu}\right)\right\rangle_{h,h'}^{m^{h,h'}},
\end{align}
\end{subequations}
which are generating functions for the coefficients \eqref{eq:mixedb>0defn} when $m^X=m_1^X$ for $X=(h,-h'),(h,h')$, respectively.

Because of the crossing relations \eqref{eq:mixedcrossing} between the physical Wilson coefficients, these $b$-coefficients are related to other auxiliary coefficients up to crossing anomalies,
\begin{subequations}
    \begin{align}
        &b_{k,k-q}^{h,-h'}=b_{k,q}^{h,-h}+(-1)^k{k-h'+h\choose q-h'+h}\left\langle \frac{1}{\mu^k}f_{J,k,q}^{h'-h}\right\rangle_{h,h'}^{m_1^{h,h'}},\\
        &b_{k,k-q}^{h,h'}=\widetilde{b}_{k,q}^{h,-h}+(-1)^k{k-h'-h\choose q-h'-h}\left\langle \frac{1}{\mu^k}f_{J,k,q}^{h'+h}\right\rangle_{h,-h'}^{m_1^{h,-h'}},
    \end{align}
    \label{eq:bhh'tobhh}
\end{subequations}
where we have defined additional auxiliary coefficients, which are dispersive sums in the $(h,-h)$-channel
\begin{subequations}
    \begin{align}
         b^{h,-h}_{k,q}&\equiv \left\langle\frac{1}{\mu^k}v_{J,q}^{2h,2h'}\right\rangle_{h,-h}^{m_1^{h,-h}},\\
    \widetilde{b}^{h,-h}_{k,q}&\equiv \left\langle\frac{(-1)^{J-2h}}{\mu^k}v_{J,q}^{2h,-2h'}\right\rangle_{h,-h}^{m_1^{h,-h}}.
    \end{align}
\end{subequations}
As before, the crossing anomaly terms are weighted averages of $f^\lambda$-coefficients in elastic scattering channels where $\rho_J^X(\mu)\geq 0$. The crossing anomalies therefore have the same sign properties implied by \eqref{eq:f0sign}.

Because of these crossing properties, the proof of Lemma \ref{lem:B-convergence} can be applied to the generating functions $B_\ell^{h,-h'}\left(t;m^{h,-h'}\right)$ and $B_\ell^{h,h'}\left(t;m^{h,h'}\right)$ to show that for even $\ell\geq \mathcal{L}(0)$,
\begin{align}
\label{eq:mixedB-convergence}
    &B_\ell^{h,-h'}\left(t;m^{h,-h'}\right),B_\ell^{h,h'}\left(t;m^{h,h'}\right)<\infty, &&\text{when }0\leq t <\tau_\ell^{h,-h}.
\end{align}
Note that the range of convergence here is controlled by $\tau_\ell^{h,-h}$, the thresholds in the inelastic channel $\rho_J^{h,-h}(\mu)$. This is due to the crossing relations between $b$-coefficients \eqref{eq:bhh'tobhh}, which relate $b^{h,\pm h'}$ coefficients to the inelastic channel $b^{h,-h}$ and $\widetilde{b}^{h,-h}$ coefficients up to a crossing anomaly.
\subsection{Mixed channel threshold constraints}
With these ingredients at hand, we are now able to prove a bound on the thresholds $\tau_{\ell'}^{h,\pm h'}$ in the mixed elastic channels, dependent on the four-photon and -graviton thresholds $\tau_{\ell}^{h,+-}$ and $\tau_{\ell''}^{h',+-}$, respectively. This bound is similar in spirit to the bound in Theorem \ref{thm:spinorder}, but now relates states between mixed photon/graviton and four-photon and -graviton sectors.
\begin{theorem}
\label{thm:mixedspinorder}
    Let $\ell,\ell''\geq\max(2h',\mathcal{L}(0))$ be even integers such that $\ell+\ell''=2\ell'$. Then,
    \begin{align}
    \label{eq:mixedspinorder}
        \sqrt{\tau_{\ell'}^{h,\pm h'}}\geq\frac{1}{2}\sqrt{\tau_{\ell}^{h,+-}}+\frac{1}{2}\sqrt{\tau_{\ell''}^{h',+-}}.
    \end{align}
\end{theorem}
This bound holds for any choice of $\ell,\ell''$. The particular choice of $\ell,\ell''$ that yields the strongest bound depends on the details of the spectra. Referring to the set of isolated states in Figure \ref{fig:mixedChewFrautschi}, we can determine the strongest bounds on $\tau_{\ell'}^{h,\pm h'}$ implied by \eqref{eq:mixedspinorder} in that case. Picking $\alpha=2$ and $G>0$, we have $2h'=\mathcal{L}(0)=4$. The bound \eqref{eq:mixedspinorder} implies that $\tau_{\ell'}^{h,\pm h'}=\Lambda^2$ for any $\ell'\geq 7$ in Figure \ref{fig:mixedChewFrautschi}. For $\tau_4^{h,\pm h'}$ there is a unique bound with $(\ell,\ell'')=(4,4)$, while $\tau_{5}^{h,\pm h'}$ and $\tau_{6}^{h,\pm h'}$ have the strongest bounds when $(\ell,\ell'')=(4,6),(4,8)$, respectively.

\begin{proof}
    The general strategy in this proof is to analytically continue the relations \eqref{eq:Ch-h} and \eqref{eq:~Ch-h}, which are initially valid for sufficiently small $t<0$, to an unphysical range of non-negative $t\geq 0$. We then arrive at \eqref{eq:mixedspinorder} by contradiction in a manner similar to the proof of Theorem \ref{thm:spinorder}.
    
    Let us call the right-hand sides of the dispersion relations \eqref{eq:Ch-h}, \eqref{eq:~Ch-h} $C_{\ell'}^{h,-h}(t)$ and $\widetilde{C}^{h,-h}_{\ell'}(t)$, respectively. They each include a weighted average in the inelastic $(h,-h)$-channel with spectral density $\rho_J^{h,-h}(\mu)$, as well as a weighted average in one of the mixed elastic $(h,\pm h')$-channels, respectively. Because $\rho_J^{h,-h}(\mu)$ satisfies the Cauchy--Schwarz inequality \eqref{eq:|c|^2<12}, $C_{\ell'}^{h,-h}(t)$ and $\widetilde{C}^{h,-h}_{\ell'}(t)$ are absolutely bounded from above by weighted averages in the $(h,+-),(h',+-)$-channels as well as the $(h,\pm h')$-channel. Because of the convergence properties from Lemma \ref{lem:B-convergence} and \eqref{eq:mixedB-convergence}, Appendix \ref{app:Holomorphic} determines the interval of non-negative $t$ that $C_{\ell'}^{h,-h}(t)$ and $\widetilde{C}^{h,-h}_{\ell'}(t)$ are holomorphic in.
    
    In particular, we define $T_{\ell,\ell''}$ for each choice of even $\ell,\ell''\geq\max(2h',\mathcal{L}(0))$ with $\ell+\ell''=2{\ell'}$,
    \begin{align}
        \sqrt{T_{\ell,\ell''}}\equiv\frac{1}{2}\sqrt{\tau_{\ell}^{h,+-}}+\frac{1}{2}\sqrt{\tau_{\ell''}^{h',+-}}.
    \end{align}
    Both $C_{\ell'}^{h,-h}(t)$ and $\widetilde{C}^{h,-h}_{\ell'}(t)$ are holomorphic in a complex neighborhood of the interval $0 \leq t < T_{\ell,\ell''}$.

    The left-hand sides of these expressions have a separately determined non-negative range of holomorphicity. The contour expressions $A_{\ell'}^{h,-h}(t;0)$ and $\widetilde{A}_{\ell'}^{h,-h}(t;0)$ extract the $s^{\ell'}$ coefficient in the low-energy expansion of $\mathcal{A}^{h,h}_{+-+-}(s,t;0)$ and $\mathcal{A}^{h,h}_{+--+}(s,t;0)$, respectively. These amplitudes have simple poles in $t$ consisting of isolated states in the $(h,\mp h')$-channel at $t=\left(m_n^{h,\mp h'}\right)^2$ for $1\leq n\leq n^{h,\mp h'}$. At $t=\left(m_n^{h, \mp h'}\right)^2$, the pole has a residue that is a degree $J_n^{h,\mp h'}$ polynomial in $s$, and hence does not contribute to the $s^{\ell'}$ coefficient when ${\ell'} > J_n^{h,\mp h'}$. Based on this, $A_{\ell'}^{h,-h}(t;0)$ and $\widetilde{A}_{\ell'}^{h,-h}(t;0)$ are therefore holomorphic in a complex neighborhood of the interval $0\leq t < \tau_{\ell'}^{h,\mp h'}$, respectively. The identity theorem therefore allows us to extend the relations \eqref{eq:Ch-h} and \eqref{eq:~Ch-h} to the maximum interval where both sides are holomorphic, $0\leq t<\min\left(T_{\ell,\ell''},\tau_{\ell'}^{h,\mp h'}\right)$, respectively.

    Suppose now for the sake of contradiction that
    \begin{align}
        \sqrt{\tau_{\ell'}^{h,\pm h'}}<\frac{1}{2}\sqrt{\tau_{\ell}^{h,+-}}+\frac{1}{2}\sqrt{\tau_{\ell''}^{h',+-}}=\sqrt{T_{\ell,\ell''}}.
    \end{align}
    This means that $\tau_{\ell'}^{h,\pm h'}<T_{\ell,\ell''}$. Write 
    \begin{align}
        t_*^\pm:=\tau_{\ell'}^{h,\pm h'}=(m_n^{h,\pm h'})^2<T_{\ell,\ell''}
    \end{align}
    where $n$ labels the first mass level with $J_n^{h,\pm h'}\geq {\ell'}$, respectively. Because $C^{h,-h}_{\ell'}(t)$ and $\widetilde{C}^{h,-h}_{\ell'}(t)$ are holomorphic at $t_*^{\mp}$, respectively, we have
    \begin{align}
        \lim_{t\to (t_*^{-})^-}(t_*^{-}-t)C_{\ell'}^{h,-h}(t)=0,\quad  \lim_{t\to (t_*^{+})^-}(t_*^{+}-t)\widetilde{C}_{\ell'}^{h,-h}(t)=0.
    \end{align}
    The contour expressions, however, have a non-zero pole coefficient at this mass level:
    \begin{align}
        &\lim_{t\to (t_*^-)^-}(t_*^--t)A_{\ell'}^{h,-h}(t;0)=\left(m_n^{h,-h'}\right)^{2+2h'+2h-2\ell'}\sum_{J=\ell'}^{J_n^{h,-h'}}\left(g_{n,J}^{h,-h'}\right)^2v_{J,\ell'}^{h'+h,h'+h}>0,\\
        &\lim_{t\to (t_*^+)^-}(t_*^+-t)\widetilde{A}^{h,-h}_{\ell'}(t;0)=\left(m_n^{h,h'}\right)^{2+2h'+2h-2\ell'}\sum_{J= \ell'}^{J_n^{h,h'}}\left(g_{n,J}^{h,h'}\right)^2v_{J,\ell'}^{h'-h,h'-h}>0.
    \end{align}
    As before, the strict inequalities follow from $v_{J,\ell'}^{x,x}>0$ for $J\geq \ell'$ and the assumed non-zero highest-spin coupling at this mass level. This contradicts the equality of \eqref{eq:Ch-h} and \eqref{eq:~Ch-h} in the extended non-negative interval $0\leq t < t_*^{\mp}$. We therefore conclude that
    \begin{align}
        \sqrt{\tau_{\ell'}^{h,\pm h'}}\geq\frac{1}{2}\sqrt{\tau_{\ell}^{h,+-}}+\frac{1}{2}\sqrt{\tau_{\ell''}^{h',+-}}.
    \end{align}
\end{proof}
\section{Helicity spectra in string amplitudes}
\label{sec:Stringamplitudes}

String amplitudes give explicit examples in which the two helicity channels
couple to different spins at the same mass. We compare four identical photons
on the disk with photon and graviton scattering on the sphere. Throughout this
Section the external momenta lie in four dimensions, and $p=1,2,\ldots$
labels the positive-mass poles that couple to the chosen external states.
At a fixed $s$-channel pole, the largest exchanged spin is the degree in $t$
of the full diagonal helicity residue. Indeed, each Wigner $d$-matrix
$d^J_{\lambda,\lambda}$ in the partial-wave expansion is a polynomial of
degree $J$ in $\cos\theta=1+2t/s$. The helicity prefactor therefore
contributes to the spin count.

\subsection{Four photons on the disk}

Take all four photons to carry the same Chan--Paton generator. After identifying each
ordering with its reverse, the three remaining orderings carry the same trace. Writing
$(\hat s,\hat t,\hat u)=\alpha'(s,t,u)$ on the disk, the type-I amplitude
is the photon helicity prefactor times the ordering sum~\cite{deRooEeninkFourPoint}
\begin{equation}
 \mathcal{B}(s,t,u)=B(\hat s,\hat t)+B(\hat t,\hat u)+B(\hat u,\hat s),
 \qquad
 B(a,b)=\frac{\Gamma(-a)\Gamma(-b)}{\Gamma(1-a-b)} .
 \label{eq:string-open-sum}
\end{equation}
The relevant polarization configurations are then explicitly,
\begin{align}
    \mathcal{A}_{++--}^{1,\rm I}&=-(2\alpha'g_{\gamma})^2([12]\langle 34\rangle)^2\mathcal{B}(s,t,u), & \mathcal{A}_{+-+-}^{1,\rm I}&=-(2\alpha'g_{\gamma})^2([13]\langle 24\rangle)^2\mathcal{B}(s,t,u),
\end{align}
where $g_\gamma$ is a gauge coupling. The massless poles cancel in the symmetric sum $\mathcal{B}$. To see which massive levels survive, set $P_n(v)=\prod_{k=1}^{n-1}(v+k)$, with $P_1=1$.
At $\hat s=n\ge1$ the two orderings $B(\hat{s},\hat{t})$ and $B(\hat{u},\hat{s})$ have residues proportional to
$P_n(\hat t)$ and $P_n(-n-\hat t)=(-1)^{n-1}P_n(\hat t)$. Hence
\begin{equation}
 \mathop{\rm Res}_{\hat s=n}\mathcal{B}
   =\frac{1+(-1)^{n-1}}{n!}\,P_n(\hat t).
 \label{eq:string-open-residue}
\end{equation}
Only the odd oscillator levels $\hat{s}=n=2p-1$ couple to the photon pair. The helicity
prefactors $([12]\langle34\rangle)^2$ and $([13]\langle24\rangle)^2$
give $s^2$ and $u^2$ in the $++$- and $+-$-channels, respectively.
At the first massive pole the $++$-channel residue is thus pure spin zero and the
$+-$-channel residue is pure spin-two.

The bosonic four-photon amplitude has an additional polarization factor
common to all three orderings. It is convenient to define
\begin{equation}
 H_c\equiv 1-\frac{ab}{1+c},
 \label{eq:string-chiral-factor}
\end{equation}
where $a,b,c$ are cyclically ordered Mandelstam invariants with $a + b + c=0$, for instance when $c=\hat{s}$, $a=\hat{t}$ and $b=\hat{u}$. This is the bosonic chiral factor in the four-graviton amplitude under
Kawai--Lewellen--Tye (KLT) factorization~\cite{KLTTree,BernStringHelicity}. The relevant bosonic four-photon amplitudes are explicitly
\begin{align}
    \mathcal{A}_{++--}^{1,\rm B}&=-(2\alpha'g_{\gamma})^2([12]\langle 34\rangle)^2\mathcal{B}(s,t,u)H_{\hat{s}}, & \mathcal{A}_{+-+-}^{1,\rm B}&=-(2\alpha'g_{\gamma})^2([13]\langle 24\rangle)^2\mathcal{B}(s,t,u)H_{\hat{u}}.
\end{align}

At fixed $\hat s=n$, $H_{\hat s}$ raises the degree of the residue by
two, whereas $H_{\hat u}$ tends to $1+n$ at large $|\hat t|$.
Its apparent denominator on the pole cancels against $P_n(\hat t)$
for $n\ge2$ and $H_{\hat u}=2$ for $n=1$. Thus the two disk spectra are
\begin{equation}
 m_p^2=\frac{2p-1}{\alpha'},\qquad
 (J_p^{++},J_p^{+-})=
 \begin{cases}
 (2p-2,\,2p) & \text{open superstring},\\
 (2p,\,2p) & \text{open bosonic string}.
 \end{cases}
 \label{eq:string-open-spins}
\end{equation}
The superstring result also applies to an abelian photon on a type-II D-brane. The four-photon disk probes the non-gravitational spin bound at this order. Both the open and closed bosonic strings contain a tachyon. For these theories we compare only the positive-mass pole data with the inequalities derived for tachyon-free spectra.

\subsection{Photon and graviton amplitudes on the sphere}

On the sphere we use $(\hat s,\hat t,\hat u)=\alpha'(s,t,u)/4$. All the
amplitudes below have massive poles at $m_p^2=4p/\alpha'$. Their common
scalar factor and its residues are
\begin{align}
 \mathcal V(s,t,u)&=\prod_{v=s,t,u}
               \frac{\Gamma(-\hat{v})}{\Gamma(1+\hat{v})},&
 \mathop{\rm Res}_{\hat s=p}\mathcal V
   &=\frac{P_p(\hat t)^2}{(p!)^2}.
 \label{eq:string-sphere-residue}
\end{align}
For four gravitons let $b=0,1,2$ in the type-II, heterotic and bosonic
strings, respectively. KLT factorization yields one factor of $H_c$ for
each bosonic chiral sector~\cite{KLTTree,BernStringHelicity}. The result is
\begin{align}
 \mathcal A^{2,b}_{++--}&=-8\pi G\left(\frac{\alpha'}{4}\right)^3([12]\langle34\rangle)^4 \mathcal{V}\,H_{\hat s}^{\,b},
 &\mathcal A^{2,b}_{+-+-}&=-8\pi G\left(\frac{\alpha'}{4}\right)^3([13]\langle24\rangle)^4 \mathcal{V}\,H_{\hat u}^{\,b}.
 \label{eq:Hetgraviton}
\end{align}
The type-I four-graviton sphere contribution is also given by $b=0$.
The common residue has degree $2p-2$. Opposite-helicity gravitons add
four powers through $u^4$, while equal-helicity gravitons gain two
powers for each bosonic chiral sector. Thus the first massive
$+-$-channel state is pure spin-four in all three theories. At
that same mass the largest $++$-channel spin is zero, two and four,
respectively.

For the heterotic photon we compactify the $\mathfrak{so}(32)$ theory on
$T^6$ with vanishing Wilson lines and choose one Cartan gauge boson with
zero internal momentum and winding~\cite{GrossInteractingHeterotic}.
The four-photon amplitudes are
\begin{equation}
 \begin{gathered}
 \mathcal A^{1,\mathrm{het}}_{++--}=8\pi G\frac{\alpha'}{4}([12]\langle34\rangle)^2 \mathcal{V}S_1,
 \qquad
 \mathcal A^{1,\mathrm{het}}_{+-+-}=8\pi G\frac{\alpha'}{4}([13]\langle24\rangle)^2 \mathcal{V}S_1,\\
 S_d=\frac{\hat t\hat u}{(1+\hat s)^d} +\frac{\hat u\hat s}{(1+\hat t)^d}+\frac{\hat s\hat t}{(1+\hat u)^d}.
 \end{gathered}
 \label{eq:Hetphoton}
\end{equation}
For the mixed amplitudes use the particle ordering
$(1_\gamma,2_g,3_g,4_\gamma)$ of Section~\ref{sec:mixedamplitudes}.
The heterotic helicity amplitudes are
\begin{align}
 \mathcal A^{1,2,\mathrm{het}}_{++--}
 &= 8\pi G\left(\frac{\alpha'}{4}\right)^3[12]^4\langle34\rangle^2\langle13\rangle^2 \mathcal{V},&
 \mathcal A^{1,2,\mathrm{het}}_{+-+-}
 &= 8\pi G\left(\frac{\alpha'}{4}\right)^3[13]^4\langle24\rangle^2\langle12\rangle^2 \mathcal{V}.
 \label{eq:Hetphotongraviton}
\end{align}
Their polarization factors are proportional to $s^3u$ and $su^3$,
respectively. They raise the degree of the common residue by one and three.

For a closed-string photon in type-II or the oriented bosonic string, we
choose the toroidal vector $\gamma^\pm=e_L^\pm\otimes e_R^I$, with a fixed
internal direction $I$ and zero internal momentum and winding. This choice
is a definite linear combination of the metric and two-form vectors.
The graviton has polarization $e_L^\pm\otimes e_R^\pm$. KLT gives the diagonal amplitudes
\begin{align}
 &\mathcal A^{1,d}_{++--}= 8\pi G\frac{\alpha'}{4}([12]\langle 34\rangle)^2\mathcal{V} H_{\hat{s}}^{\,d} S_d,
&& \mathcal A^{1,d}_{+-+-}= 8\pi G\frac{\alpha'}{4}([13]\langle 24\rangle)^2\mathcal{V} H_{\hat{u}}^{\,d} S_d,
 \label{eq:string-torus-amplitudes1}\\
  &\mathcal A^{1,2,d}_{++--}=8\pi G\left(\frac{\alpha'}{4}\right)^3 [12]^4\langle34\rangle^2\langle13\rangle^2\mathcal{V} H_{\hat{s}}^{\,d} ,
&&\mathcal A^{1,2,d}_{+-+-}=8\pi G\left(\frac{\alpha'}{4}\right)^3 [13]^4\langle24\rangle^2\langle12\rangle^2 \mathcal{V} H_{\hat{u}}^{\,d}, \label{eq:string-torus-amplitudes2}
\end{align}
Here $d=0$ for type-II and $d=1$ for the bosonic string. The factor $S_d$ comes from four identical internal polarizations in the right-moving sector~\cite{ChiangStringEFT}. For two photons and two gravitons, the two internal polarizations contract with each other. The two right-moving vectors have opposite helicities. A Chan--Paton photon scattering from a bulk graviton is a separate disk amplitude with two boundary and two bulk insertions~\cite{StiebergerOpenClosed}.

\begin{table}[htbp]
 \centering
 \begin{tabular}{l@{\quad}cc@{\quad}cc@{\quad}cc}
 \toprule
 &\multicolumn{2}{c}{$\gamma\gamma$}&\multicolumn{2}{c}{$gg$}
 &\multicolumn{2}{c}{$\gamma g$}\\
 \cmidrule(lr){2-3}\cmidrule(lr){4-5}\cmidrule(lr){6-7}
 & $++$ & $+-$ & $++$ & $+-$ & $(1,2)$ & $(1,-2)$ \\
 \midrule
 Type-II & $2p$   & $2p+2$ & $2p-2$ & $2p+2$ & $2p-1$ & $2p+1$ \\
 Heterotic & $2p$ & $2p+2$ & $2p$   & $2p+2$ & $2p-1$ & $2p+1$ \\
 Bosonic & $2p+2$ & $2p+2$ & $2p+2$ & $2p+2$ & $2p+1$ & $2p+1$ \\
 \bottomrule
 \end{tabular}
 \caption{Maximum exchanged spin at the closed-string mass
 $m_p^2=4p/\alpha'$ for $p\ge1$. The heterotic photon is a Cartan gauge
 boson. The other two photon rows use the toroidal vector
 $e_L^\pm\otimes e_R^I$.}
 \label{tab:string-sphere-spins}
\end{table}
Table~\ref{tab:string-sphere-spins} collects the spins obtained from these
residues. In the heterotic theory the photon and graviton pairs have
identical maximum spins in each helicity channel, although their
amplitudes have different kinematic factors. In type-II this coincidence
holds only for opposite helicities.

\FloatBarrier
\subsection{Sequential spin and mass constraints}

In every pure channel above, the maximum opposite-helicity spin increases
by two at each successive visible level. The type-I, type-II and heterotic
examples therefore saturate the sequential spin bound of
Theorem~\ref{thm:+-SSC} for $\alpha=2$. The positive-mass bosonic towers
exhibit the same pattern. The ordering between $++$- and $+-$-channel states in
Theorem~\ref{thm:spinorder} is different for each theory. For any even
$J\ge4$, a $+-$-channel graviton pair first reaches $J$ two mass
levels before a $++$-channel pair in type-II, one level before it in
the heterotic string, and at the same level in the bosonic string.
For disk photons the corresponding difference is one visible level for
the superstring and zero for the bosonic string.

For the pure $+-$-channels, the squared thresholds follow
directly from the level spacing,
\begin{equation}
 \tau_{2k}^{+-}=
 \begin{cases}
 (2k-1)/\alpha' & \text{disk photons},\quad k\ge1,\\
 4(k-1)/\alpha' & \text{sphere photons or gravitons},\quad k\ge2.
 \end{cases}
 \qquad \tau_{2k+1}^{+-}=\tau_{2k+2}^{+-}.
 \label{eq:string-pure-thresholds}
\end{equation}
At the first level that reaches each even spin in these ranges, the maximum
spin is exactly that even spin. Thus successive even spins first occur at
strictly increasing masses. Their thresholds are evenly spaced in squared mass and
strictly concave in mass. Each odd-spin threshold coincides with the
next even-spin threshold. This gives a strict inequality in
Theorem~\ref{thm:SMC} for uncapped thresholds with distinct even outer
spins. On the sphere the spin-six threshold is $2$ times the
spin-four threshold, within the forward-anchored bound of 4.

Finally, consider the mixed bound of Theorem~\ref{thm:mixedspinorder}.
For $j\ge4$, Table~\ref{tab:string-sphere-spins} gives
\begin{align}
 \sqrt{\tau_j^{1,-2}} &= m_{\lceil(j-1)/2\rceil}
             &&\text{in all three theories},\nonumber\\
 \sqrt{\tau_j^{1,2}} &=
 \begin{cases}
  m_{\lceil(j+1)/2\rceil} &\text{type-II and heterotic},\\
  m_{\lceil(j-1)/2\rceil} &\text{bosonic}.
 \end{cases}
 \label{eq:string-mixed-thresholds}
\end{align}
For example, both pure $+-$-channels first reach spin-four
at $m_1$. The mixed thresholds for incoming helicities $(1,2)$ and
$(1,-2)$ are $\sqrt{3}\,m_1$ and $\sqrt{2}\,m_1$ in the type-II and
heterotic theories. In the bosonic example both are $\sqrt{2}\,m_1$.

The comparison extends to all spins. For fixed $j$, the strongest mixed
bound is the largest arithmetic mean of the pure thresholds with even
spins $\ell,\ell''\ge4$ and $\ell+\ell''=2j$. By \eqref{eq:string-pure-thresholds} and
concavity of the square root, the maximum is attained when $\ell$ and $\ell''$
are as close as possible. In units of $m_1$, this gives
\begin{equation}
 \max_{\ell,\ell''}\frac{\sqrt{\tau_{\ell}^{1,+-}}+\sqrt{\tau_{\ell''}^{2,+-}}}{2m_1}
 =
 \begin{cases}
  \sqrt{k-1} & j=2k,\\[2pt]
  (\sqrt{k-1}+\sqrt{k})/2 & j=2k+1 .
 \end{cases}
 \label{eq:string-optimal-mixed}
\end{equation}
For either parity the earlier of the two mixed thresholds is $\sqrt{k}\,m_1$, so the uncapped mixed inequality is strict.

\section{Experimental comparison}
\label{sec:experimental}

Two-photon production of hadrons and two-photon decays of resonances
provide information about the spectral densities entering elastic photon
scattering. We consider the non-gravitational specialization
$h=1$, $G=0$, and $\alpha=2$, for which $\mathcal L(0)=2$.
We first compare the observed spin and helicity assignments with the sequential spin and mass constraints. We then discuss a complementary dispersive constraint on integrated spectral strengths.

The two comparisons have different requirements. The theorems concern isolated poles below a cutoff, with finitely many spins at each mass, whereas physical hadronic resonances have finite widths and coexist with multiparticle cuts. Their application to resonance masses is therefore conditional on the isolated-resonance approximation of Section~\ref{ssec:analyticity1}. Weak electromagnetic coupling alone does not suppress strong-interaction cuts. Spectral moments can retain these cuts explicitly, but still require the analytic, crossing, and Regge assumptions of the corresponding dispersion relation.

\subsection{Comparison with the spin and mass theorems}
\label{ssec:exp-scope}

For two colliding real photons in the center-of-mass frame, the experimental helicity label
used is $\lambda=|\lambda_1-\lambda_2|$. $\lambda=0$ corresponds to the
$++$-channel, while $\lambda=2$ corresponds to the $+-$-channel. We continue to use the $++$ and $+-$ convention in what follows. Photon-fusion
measurements generally select quasi-real photons, so residual virtuality
must be controlled when comparing them with the present amplitudes. Photons in the decay $R\to\gamma\gamma$ are on shell.

\paragraph{Ordering between helicity channels.}
Theorem~\ref{thm:spinorder} implies
\begin{equation}
 \tau_\ell^{+-}\leq\tau_\ell^{++},
 \qquad \ell=2,4,\ldots.
 \label{eq:exp-helicity-order}
\end{equation}
A $++$-channel spin-two state must therefore have $+-$-channel spin-two support at an equal or lower mass. This support may come from a different state. Conversely, a $+-$-channel spin-two may have vanishing $++$-channel coupling. The Theorem just constrains the location of spectral support, without fixing the relative strengths of the two helicities.

The amplitude analysis of $\gamma\gamma\to\pi\pi$ and $K\bar K$ by Dai and Pennington~\cite{DaiPennington2014} resolves both $+-$- and $++$-channel resonances from $f_2(1270)$. In the pole approximation,
the same resonance thus supplies the $+-$- and $++$-channel support. If it is identified as the first
spin-two support in both channels, the ordering
\eqref{eq:exp-helicity-order} is saturated.

\paragraph{Sequential spin ordering.}
Theorem~\ref{thm:+-SSC} requires the first isolated $+-$-channel level, if
present, to have maximum spin-two. A spin-four $+-$-channel exchange must be
preceded by spin-two $+-$ support at a strictly lower mass. The light
tensor region followed by higher-spin two-photon production provides a
qualitative comparison with this requirement.

Belle's analysis of $\gamma\gamma\to\pi^0\pi^0$ requires a spin-four
contribution in the $1.7$--$2.5\,{\rm GeV}$ region
~\cite{Belle2009Pi0Pi0}. Its nominal fit assigns the contribution
associated with $f_4(2050)$ to the $+-$-channel. With the $+-$-channel assignment, the observed
spin-four resonance lies above the lightest $+-$-channel spin-two,
as required by the sequential spin constraint.

\paragraph{Sequential mass constraints.}
Theorem~\ref{thm:SMC} gives
\begin{equation}
 \sqrt{\tau_3^{+-}}
 \geq
 \frac{\sqrt{\tau_2^{+-}}+\sqrt{\tau_4^{+-}}}{2}.
 \label{eq:exp-spin3-bound}
\end{equation}
If $f_2(1270)$ and $f_4(2050)$ are identified with the first
$+-$-channel spin-two and spin-four thresholds, respectively,
using $1270$ and $2050\,{\rm MeV}$ as illustrative resonance masses gives
\begin{equation}
 \sqrt{\tau_3^{+-}}\gtrsim1660\,{\rm MeV}.
 \label{eq:exp-spin3-estimate}
\end{equation}
This is a conditional application of the mass theorem, as illustrated in
Figure~\ref{fig:experiment}. It assumes non-zero $+-$-channel
couplings, the identification of the first relevant thresholds, and a
controlled relation between the resonance masses and the isolated-pole
description. A putative two-photon contribution from
$a_3(1875)$ has the right quantum number to be compatible with the bound.

The sequential mass constraints also imply
\begin{equation}
 \sqrt{\tau_4^{+-}}
 \geq
 \frac{\sqrt{\tau_2^{+-}}+\sqrt{\tau_6^{+-}}}{2}.
 \label{eq:exp-mass-order}
\end{equation}
 Thus the spin-six threshold is bounded from above by the $f_2(1270)$ and $f_4(2050)$ resonances. We expect therefore a $+-$-channel spin-six resonance below
 \begin{align}
     \sqrt{\tau_6^{+-}}\lesssim 2830 \text{ MeV}.
 \end{align}
 The two-photon decay rate for the spin-six resonance $f_6(2510)$ is not known, but is a good candidate that is consistent with this upper bound.


\subsection{Complementary dispersive constraints on spectral strengths}
\label{ssec:exp-tensors}

The lowest photon null constraint gives a quantitative comparison that is
independent of the spin and mass theorems. For $h=1$, $G=0$, and
$\alpha=2$, the coefficient $a^{(++)}_{3,1}$ of $s^2t$ in $\A^1_{++--}$
vanishes by crossing, while its dispersive representation
\eqref{eq:++Wilson} is valid. This order-$\mu^{-3}$ constraint
(Appendix~\ref{sapp:Nullconstraints}) was obtained
in~\cite{HenrikssonEtAl2022WGC} (see also~\cite{HenrikssonEtAl2022LbL})
to bound photon Wilson coefficients; here we apply it to the two-photon
spectrum. In terms of the non-negative moments
\begin{equation}
 \mathcal W_J^X
 =8(2J+1)\int_{\mu_{\rm th}^X}^{\infty}
       \frac{\dd\mu}{\mu^4}\,\rho_J^X(\mu),
 \qquad X=++,+-,
 \label{eq:exp-moments}
\end{equation}
with $\mu_{\rm th}^X$ the lowest squared mass with spectral support, it
reads
\begin{equation}
 \mathcal W_2^{+-}-6\mathcal W_2^{++}
 =\sum_{\substack{J\geq4\\J\ {\rm even}}}
       J(J+1)\mathcal W_J^{++}
   +\sum_{J\geq3}\bigl[J(J+1)-7\bigr]\mathcal W_J^{+-}
 \geq0.
 \label{eq:exp-tensor-balance}
\end{equation}
Spin-0 states drop out, and the $+-$-channel spin-two moment is the only
negative term in the null constraint, so
\begin{equation}
 r_{++}^{\rm mom}\equiv
 \frac{\mathcal W_2^{++}}{\mathcal W_2^{++}+\mathcal W_2^{+-}}
 \leq\frac17.
 \label{eq:exp-moment-bound}
\end{equation}
This bounds the full weighted spin-two spectrum, not each resonance
separately.

\paragraph{Spin-two measurements.}
For a narrow resonance $R$, matching \eqref{eq:spectralpoles} to its
two-photon widths gives
$\mathcal W_J^{X,(R)}\propto(2J+1)\Gamma_{\gamma\gamma,X}(R)/M_R^7$. A
spin-two meson therefore contributes
\begin{equation}
 \mathcal W_2^{+-,(R)}-6\mathcal W_2^{++,(R)}
 \propto
 \frac{\Gamma_{\gamma\gamma}(R)}{M_R^7}
 \bigl[1-7r_{++}(R)\bigr],
 \qquad
 r_{++}(R)=\frac{\Gamma_{\gamma\gamma,++}(R)}{\Gamma_{\gamma\gamma}(R)},
 \label{eq:exp-resonance-balance}
\end{equation}
to the left-hand side of \eqref{eq:exp-tensor-balance}, where
$\Gamma_{\gamma\gamma}=\Gamma_{\gamma\gamma,++}+\Gamma_{\gamma\gamma,+-}$.

\begin{table}[htbp]
 \centering
 \begingroup
 \small
 \renewcommand{\arraystretch}{1.18}
 \begin{tabular}{@{}p{0.16\linewidth}p{0.28\linewidth}p{0.49\linewidth}@{}}
 \toprule
 State & Analysis & Helicity information \\
 \midrule
 $f_2(1270)$ & Dai--Pennington~\cite{DaiPennington2014}
 & $r_{++}=(8.7\pm1.7)\%$ \\
 $a_2(1320)$ & ARGUS~\cite{ARGUS1997ThreePion}
 & $r_{++}=(6.7\pm2.2_{\rm stat})\%$ \\
 $a_2(1320)$ & L3~\cite{L31997ThreePion}
 & $r_{++}=(8\pm5_{\rm stat}\pm5_{\rm syst})\%$ \\
 $\chi_{c2}(1P)$ & BESIII~\cite{BESIII2017ChiC2}
 & $\Gamma_{\gamma\gamma,++}/\Gamma_{\gamma\gamma,+-}
    =(0.0\pm0.6_{\rm stat}\pm1.2_{\rm syst})\times10^{-2}$ \\
 $f'_2(1525)$ & L3~\cite{L32001KsKs}
 & $+-$-channel fraction consistent with unity within $7\%$ in a mixture fit \\
 \bottomrule
 \end{tabular}
 \endgroup
 \caption{Selected two-photon helicity analyses of spin-two mesons. The
 $f_2(1270)$ entry comes from pole residues of a dispersive amplitude
 analysis; the $f'_2(1525)$ entry is the precision of a helicity-mixture
 fit.}
 \label{tab:exp-tensors}
\end{table}

The central values in Table~\ref{tab:exp-tensors} all lie below
$1/7\simeq0.14$, so each spin-two contributes with the sign required by
\eqref{eq:exp-tensor-balance}; the $f_2(1270)$ and ARGUS $a_2(1320)$
fractions give $1-7r_{++}=0.39$ and $0.53$. The $M_R^{-7}$ weight makes the
lightest spin-two's dominate: per unit two-photon width, $\chi_{c2}(1P)$ is
suppressed relative to $f_2(1270)$ by
$(M_{f_2}/M_{\chi_{c2}})^7\sim10^{-3}$. Testing the equality
\eqref{eq:exp-tensor-balance} would also require the higher-spin terms
and the continuum, for which the optical theorem gives
$\mathcal W_J^X\propto\int\dd s\,\sigma_{J,X}(s)/s^3$; partial-wave
analyses such as the $(J^P,X)=(2^+,+-)$-dominated $\rho\rho$
production observed by L3~\cite{L32006FourPion} supply such input.

\paragraph{Relation to earlier sum rules.}
Sum rules for $\gamma\gamma\to\gamma\gamma$ have long been tested against
two-photon data. The standard one is the helicity-difference
relation~\cite{PascalutsaVanderhaeghen2010}
\begin{equation}
 \int_{s_{\rm th}}^{\infty}\frac{\dd s}{s}\,
 \bigl[\sigma_{+-}(s)-\sigma_{++}(s)\bigr]=0
 \label{eq:exp-PV}
\end{equation}
for the total $\gamma\gamma$ cross sections $\sigma_X$, a superconvergence relation for the forward amplitude that
weights a narrow resonance by $(2J+1)\Gamma_{\gamma\gamma,X}/M_R^3$.
It balances the $+-$-channel strength of the spin-two's against the
$++$-channel strength of the
pseudoscalars~\cite{PascalutsaVanderhaeghen2010,
PascalutsaPaukVanderhaeghen2012,DanilkinVanderhaeghen2017}, and its
saturation needs multi-meson contributions up to
$2.5\,{\rm GeV}$~\cite{DaiPennington2017}.
Equation~\eqref{eq:exp-tensor-balance} differs in three ways: it needs
only \eqref{eq:Regge} with $\alpha=2$, whereas \eqref{eq:exp-PV} requires
the forward helicity-difference amplitude to grow more slowly than $s$;
spin-0 states decouple; and its weight $s^{-3}$ suppresses the
multi-meson region, at the price of higher spins entering with weights
growing as $J^2$. The bound \eqref{eq:exp-moment-bound} is in the spirit
of~\cite{GrassbergerKogerler1976}, where $+-$-channel dominance of spin-two meson two-photon decays was derived from superconvergence-type
crossing sum rules.

\FloatBarrier

\section{Afternote}
\label{sec:regge-helicity-asymptotic}

After exchanging drafts with Berman and Riva, we learned of their
argument that positivity and crossing constrain the asymptotic growth
of the leading Regge trajectory in planar scalar
scattering~\cite{BermanRivaTrajectory}. We thank them for
sharing their manuscript prior to publication. Here we adapt their argument to four-photon and four-graviton scattering. The new ingredient in the proof is the crossing relations among the positive $b^{(+-)}_{k,q}(m^{+-})$ coefficients which are only valid up to crossing anomalies.

We now assume $\Lambda^2=\infty$, i.e. the scattering amplitudes are completely meromorphic, with spectral densities consisting solely of isolated states. Furthermore we assume that each $+-$-channel spin-$\ell$ threshold $\tau_\ell^{+-}$ is finite. For this Section we use the shorthand $b_{k,q}^{(+-)}=b_{k,q}^{(+-)}(m_0^{+-})$, so that
\begin{align}
    b_{k,q}^{(+-)}=\left\langle\frac{1}{\mu^k}v^{2h,2h}_{J,q}\right\rangle_{+-}^{m_1^{+-}}.
\end{align}
Using the properties of these coefficients we can establish the following asymptotic bound on the $+-$-channel spin thresholds $\tau_\ell^{+-}$ as $\ell\to\infty$,
\begin{theorem}
\label{thm:regge-helicity-growth}
With \(\nu=\sqrt2\log(1+\sqrt2)\), the spin threshold $\tau_\ell^{+-}$ satisfies
\begin{equation}
  \limsup_{\ell\to\infty}\frac{\tau_\ell^{+-}}{\ell^\nu}
  \le e^{\,2\nu+1+3h^2}
  \left(\frac{b^{(+-)}_{2\mathcal{L}(0)+2,\mathcal{L}(0)+2}}
             {b^{(+-)}_{2\mathcal{L}(0)+4,\mathcal{L}(0)+3}}\right)^{1/2}.
  \label{eq:regge-helicity-bound}
\end{equation}
\end{theorem}
This asymptotic bound demonstrates in particular that the trajectory that saturates the sequential mass constraints \eqref{eq:sqrttrajectory}, which goes like $\tau_\ell^{+-}\sim \ell^2$, is ultimately inconsistent with positivity and crossing symmetry at asymptotically large $\ell$. In fact, this asymptotic trajectory has also been ruled out marginally in the past \cite{ruleoutsqrt1,ruleoutsqrt2,ruleoutsqrt3}. It will be important to understand the connection between the sequential mass constraints \eqref{eq:sqrtSMC}, which appear to be optimal at finite $\ell$ according to the methods presented in Section \ref{sec:SMC}, and the stronger asymptotic bound \eqref{eq:regge-helicity-bound}.
\begin{proof}
    The idea of the proof in~\cite{BermanRivaTrajectory} is to derive an upper bound on a $b$-coefficient,  $b^{(+-)}_{2\ell+4,\ell+3}$, which depends on $\tau_\ell^{+-}$, and a lower bound that depends on some function of $\ell$. Schematically, for sufficiently large $\ell$ the two-sided bound we will prove looks like,
    \begin{align}
        \left(\frac{A}{\ell^{2\nu}}\right)^\ell\lesssim b_{2\ell+4,\ell+3}^{(+-)}\lesssim\left(\frac{B}{(\tau_\ell^{+-})^2}\right)^\ell.
        \label{eq:schematic bounds}
    \end{align}
    The parameters $A,B$ depend on certain $b$-coefficients, and are non-zero under the stated assumptions. This implies an upper bound on $\tau_\ell^{+-}$, and taking the $\ell\to\infty$ limsup gives the more precise \eqref{eq:regge-helicity-bound}. The upper and lower bounds in \eqref{eq:schematic bounds} require positivity, crossing symmetry, along with specific numerical properties of $v$-coefficients.
    
    \medskip
\noindent\emph{Upper bound.}

    Pick an even $\ell\geq \mathcal{L}(0)$, with $k=2\ell+4$. The crossing anomaly sign \eqref{eq:+-anomalysign} implies
    \begin{align}
    b^{(+-)}_{2\ell+4,\ell+1}\leq b^{(+-)}_{2\ell+4,\ell+3},
    \qquad
    b^{(+-)}_{2\ell+4,\ell+4}\leq b^{(+-)}_{2\ell+4,\ell}.
    \label{eq:regge-helicity-crossing}
    \end{align}
    Using this we have the following upper bound on $b^{(+-)}_{2\ell+4,\ell+3}$,
    \begin{align}
        b^{(+-)}_{2\ell+4,\ell+3}\leq\left\langle\frac{1}{\mu^{2\ell+4}}\left(v_{J,\ell+3}^{2h,2h}+(\ell+4)(v_{J,\ell}^{2h,2h}-v_{J,\ell+4}^{2h,2h})\right)\right\rangle_{+-}^{m_1^{+-}}.
        \label{eq:bupperboundafternote}
    \end{align}
    Importantly, the particular linear combination of $v$-coefficients is non-positive whenever $J\geq 2h + \sqrt{2}(\ell+4)$. Indeed, in this range we establish in Appendix \ref{app:afternote} that
    \begin{align}
        v_{J,\ell+3}^{2h,2h}\geq v_{J,\ell}^{2h,2h},\quad v_{J,\ell+4}^{2h,2h}-v_{J,\ell+3}^{2h,2h}\geq v_{J,\ell+3}^{2h,2h}/(\ell+4),
    \end{align}
    which together implies the non-positivity. Furthermore, we have $v_{J,q}^{2h,2h}\leq v_{J,q}^{0,0}\leq (1+\sqrt{2})^{2J}$. On the remaining non-zero values of $J$, i.e. $\ell\leq J<2h+\sqrt{2}(\ell+4)$, we can use these inequalities to bound from above this linear combination with
    \begin{align}
        v_{J,\ell+3}^{2h,2h}+(\ell+4)(v_{J,\ell}^{2h,2h}-v_{J,\ell+4}^{2h,2h})\leq (\ell +5)(1+\sqrt{2})^{2J}\leq (\ell+5)(1+\sqrt{2})^{4h+2\sqrt{2}(\ell+4)}.
    \end{align}
    Using now the fact that this linear combination is non-zero only when $J\geq \ell$, the lower bound of $\dd \mu$ integration in the weighted average in \eqref{eq:bupperboundafternote} can be replaced with $\tau_\ell^{+-}$. Because $\mu\geq \tau_{\ell}^{+-}$, we can use $\mu^{-2\ell-4}\leq (\tau_\ell^{+-})^{-2(\ell-\mathcal{L}(0)+1)}\mu^{-2\mathcal{L}(0)-2}$ to get,
    \begin{align}
        b^{(+-)}_{2\ell+4,\ell+3}\leq (\tau_\ell^{+-})^{-2(\ell-\mathcal{L}(0)+1)}(\ell+5)(1+\sqrt{2})^{4h+2\sqrt{2}(\ell+4)}b^{(+-)}_{2\mathcal{L}(0)+2,0}.
        \label{eq:bupperboundafternote1}
    \end{align}   

    \medskip
\noindent\emph{Lower bound.}

    Next we derive a lower bound on $b^{(+-)}_{2\ell+4,\ell+3}$, which will serve as an upper bound on $\tau_\ell^{+-}$ due to \eqref{eq:bupperboundafternote1}.

    The lower bound relies on a non-linear inequality among the $v$-coefficients. As we show in Appendix \ref{app:afternote}, for any even $\ell\geq\mathcal{L}(0)+2$, there is a $0\leq\vartheta_\ell\leq 1$ such that 
    \begin{align}
        \left(v_{J,\ell+1}^{2h,2h}\right)^{\ell-\mathcal{L}(0)+1}\leq \left(v_{J,\mathcal{L}(0)+2}^{2h,2h}\right)^2\left[e^{4\nu+\frac{4\nu+4+12h^2}{\ell+1}}\left((1-\vartheta_\ell)v_{J,\ell+1}^{2h,2h}+\vartheta_\ell v_{J,\ell+3}^{2h,2h}\right)\right]^{\ell-\mathcal{L}(0)-1},
        \label{eq:nonlinearvinequality}
    \end{align}
    where $\nu=\sqrt{2}\log(1+\sqrt{2})$. Applying H\"{o}lder's inequality, \eqref{eq:nonlinearvinequality} can be used to find a similar inequality involving $b$-coefficients,
    \begin{align}
         \frac{\left(b_{2\ell,\ell+1}^{(+-)}\right)^{\ell-\mathcal{L}(0)+1}}{\left(b_{2\mathcal{L}(0)+2,\mathcal{L}(0)+2}^{(+-)}\right)^2}\leq \left[e^{4\nu+\frac{4\nu+4+12h^2}{\ell+1}}\left((1-\vartheta_\ell)b_{2\ell+4,\ell+1}^{(+-)}+\vartheta_\ell b_{2\ell+4,\ell+3}^{(+-)}\right)\right]^{\ell-\mathcal{L}(0)-1}.
    \end{align}
    Because of the crossing relations \eqref{eq:regge-helicity-crossing}, and the fact that $0\leq\vartheta_\ell\leq 1$, the right-hand side is bounded from above by its value when $\vartheta_\ell=1$,
    \begin{align}
        \left(b_{2\ell,\ell+1}^{(+-)}\right)^{\ell-\mathcal{L}(0)+1}\leq \left(b_{2\mathcal{L}(0)+2,\mathcal{L}(0)+2}^{(+-)}\right)^2\left[e^{4\nu+\frac{4\nu+4+12h^2}{\ell+1}}b_{2\ell+4,\ell+3}^{(+-)}\right]^{\ell-\mathcal{L}(0)-1}.
    \end{align}
    Defining $R_\ell=(b_{2\ell+4,\ell+3}^{(+-)}/b_{2\mathcal{L}(0)+2,\mathcal{L}(0)+2}^{(+-)})^{1/(\ell-\mathcal{L}(0)+1)}$, this last inequality can be recast as
    \begin{align}
        C_\ell R_{\ell-2}\leq R_\ell,
    \end{align}
    where $C_\ell$ is a number coming from the exponential factor on the right-hand side. Explicitly, 
    \begin{align}
        C_\ell=\exp\left[-\frac{4\nu}{\ell-\mathcal{L}(0)+1}-\frac{4\nu+4+12h^2}{(\ell+1)(\ell-\mathcal{L}(0)+1)}\right].
    \end{align}
    Since this inequality is valid for any $\ell\geq \mathcal{L}(0)+2$, we can apply it recursively to get
    \begin{align}
        \widetilde{C}_\ell R_{\mathcal{L}(0)}\leq R_\ell,
        \label{eq:Ratiolowerbound}
    \end{align}
    where $\widetilde{C}_\ell$ is a product of the $C_i$'s from $i=\mathcal{L}(0)+2$ to $i=\ell$ with $i$ even. Because of the inequalities,
    \begin{align}
        &\frac{2}{i-\mathcal{L}(0)+1}\leq \log\left(\frac{i-\mathcal{L}(0)+1}{i-\mathcal{L}(0)-1}\right),\\
        &\frac{1}{(i+1)(i-\mathcal{L}(0)+1)}\leq\frac{1}{2}\left(\frac{1}{i-\mathcal{L}(0)-1}-\frac{1}{i-\mathcal{L}(0)+1}\right),
    \end{align}
    $\widetilde{C}_\ell$ is bounded below by 
    \begin{align}
        \frac{\exp\left[-(2\nu+2+6h^2)\left(1-\frac{1}{\ell-\mathcal{L}(0)+1}\right)\right]}{(\ell-\mathcal{L}(0)+1)^{2\nu}}\leq \widetilde{C}_\ell
        \label{eq:~Clowerbound}
    \end{align} 
    Rewriting $R_\ell$ in terms of $b_{2\ell+4,\ell+3}^{(+-)}$ in \eqref{eq:Ratiolowerbound}, this gives the lower bound,
    \begin{align}
       b_{2\mathcal{L}(0)+2,\mathcal{L}(0)+2}^{(+-)} \left(\widetilde{C}_\ell\frac{b_{2\mathcal{L}(0)+4,\mathcal{L}(0)+3}^{(+-)}}{b_{2\mathcal{L}(0)+2,\mathcal{L}(0)+2}^{(+-)}}\right)^{\ell-\mathcal{L}(0)+1}\leq b_{2\ell+4,\ell+3}^{(+-)}
       \label{eq:blowerboundafternote}
    \end{align}
    Using this together with the upper bound \eqref{eq:bupperboundafternote1}, $\tau_\ell^{+-}$ is bounded from above by,
    \begin{align}
        (\tau_\ell^{+-})^2\widetilde{C}_\ell\leq\frac{1}{R_{\mathcal{L}(0)}}\left[(\ell+5)(1+\sqrt{2})^{4h+2\sqrt{2}(\ell+4)}\frac{b_{2\mathcal{L}(0)+2,0}^{(+-)}}{b_{2\mathcal{L}(0)+2,\mathcal{L}(0)+2}^{(+-)}}\right]^{1/(\ell-\mathcal{L}(0)+1)}
    \end{align}
    Using \eqref{eq:~Clowerbound} and taking the $\ell\to\infty$ limsup for the subsequence of even $\ell$, we arrive at \eqref{eq:regge-helicity-bound}. For odd $\ell$, we note that $\tau_{\ell}^{+-}\leq \tau_{\ell+1}^{+-}$ and is hence bounded similarly.
\end{proof}

\section{Conclusions and outlook}
\label{sec:conclusions}
In this work, we derive bounds on the massive higher spin spectra below cutoff for the scattering of massless spin-1 and 2 particles. 
If an equal-helicity photon or graviton pair exchanges a state of even spin
$J\geq\mathcal L(0)$, the opposite-helicity pair must couple to a state of
exactly that spin at an equal or lower mass. In the latter channel, every
even spin from $\mathcal L(0)$ to $J$ must appear in order, and the mass
gaps between successive even-spin thresholds cannot grow. The intervening
odd spins may be skipped.

For gravity with two subtractions, the opposite-helicity spin-six
threshold is at most twice the spin-four threshold. In each elastic
photon--graviton helicity channel, the spin-four threshold is at least the
arithmetic mean of the opposite-helicity photon-pair and graviton-pair
thresholds. Both statements use the finite-cutoff definition of a threshold.
For example, the opposite-helicity graviton spectrum of the type-II string
saturates the spin bound at each level and gives a ratio of $\sqrt{2}$ for
the spin-six and spin-four thresholds.

\paragraph{Outlook.}
How close can an isolated spin-four resonance come to saturating the
gravitational gap bound while retaining a non-zero coupling? When this
resonance is the only massive exchange below $\Lambda$, our numerical
upper bound on its normalized residue decreases at $\Lambda=2m_4$ as
more crossing constraints are imposed. A way to sharpen this test is
to fix the residue at a positive value and maximize $\Lambda/m_4$,
then follow the optimal gap as the prescribed residue tends to zero.
The resulting curve would test whether saturation is possible at
finite residue, whether the ratio approaches two only as the pole
decouples, or whether a smaller universal constant applies in this
isolated-state setup.

The mixed channels pose a different sharpness question. In the heterotic
example, the photon-pair and graviton-pair spin-four thresholds coincide,
yet the two mixed thresholds differ. One could fix the two pure-channel
thresholds independently below the cutoff and bound the residue of a mixed
spin-four pole as its mass approaches their arithmetic mean. Imposing
positivity on the full spectral matrix would retain the information about
which intermediate states couple to both photon and graviton pairs. The
joint optimization would test whether both mixed helicities can attain the
bound in a single spectrum when the two pure thresholds differ.

Spin-three is the first case left open by the gravitational mass
interpolation. Without gravity and for $\alpha=2$, the opposite-helicity
photon spin-three threshold is bounded below by the mean of the spin-two and
spin-four thresholds. With gravity, the forward moments of order
$2+\epsilon$ suffice to bound spin six in terms of spin-four, but the proof
still requires the intermediate spin to be at least four. For mixed
spin-three exchange there is a further difficulty. The present inequality
averages two even pure-channel orders, both at least four. For photons
coupled to gravity, one could first look for a combination of helicity
amplitudes that controls the graviton pole and retains a positive spectral
weight sensitive to spin-three.

Finally, the ordering of the even spins makes it possible to optimize the
couplings of several resonances while varying their masses. In
opposite-helicity graviton scattering one could fix $m_6/m_4$ and maximize
the normalized spin-six residue, allowing all other exchanges consistent
with the spin and mass bounds. If a spin-eight state is also present,
varying its first mass $m_8$ would give a direct test of whether the
extremal spectra favor $m_8^2-m_6^2=m_6^2-m_4^2$. Equal spacing in squared
mass is the prediction of a linear leading Regge trajectory. Its emergence
in this optimization would give a way to compare the role of helicity with
that of the stronger high-energy assumptions used
in~\cite{LinearTrajectories}.

\section*{Acknowledgements}
We thank Justin Berman and Francesco Riva for sharing an early version of~\cite{BermanRivaTrajectory}. We also thank Nicholas Geiser for comments on an earlier draft of this work. The research of Y-t H is supported by Taiwan NSTC Grant
No. 112-2628-M-002-003-MY3 and L.W.L. is supported by the Taiwan NSTC Grant No. 113-2811-M-002-167-MY3 and the Yushan Young Fellowship. We acknowledge use of large-language-models such as ChatGPT-6 (OpenAI) and Opus 5.5 (Anthropic) to assist with research and editing. The authors take full responsibility for the content of this paper.
\appendix

\section{Spinor conventions and angular polynomials}
\label{app:kinematics}

\subsection{Center-of-mass momenta and spinors}
\label{ssec:COM}
The explicit all-incoming momenta used in
\eqref{eq:COM} are
\begin{align}
 p_1&=(E,0,0,E),&p_2&=(E,0,0,-E),\nonumber\\
 p_3&=(-E,E\sin\theta,0,E\cos\theta),&
 p_4&=(-E,-E\sin\theta,0,-E\cos\theta).
\end{align}
Writing $p_{i\alpha\dot\alpha}=\lambda_{i\alpha}
\widetilde\lambda_{i\dot\alpha}$, a convenient choice is
\begin{align}
 \lambda_1&=s^{1/4}\begin{pmatrix}1\\0\end{pmatrix},&
 \lambda_2&=s^{1/4}\begin{pmatrix}0\\1\end{pmatrix},\nonumber\\
 \lambda_3&=\mathrm{i} s^{1/4}\begin{pmatrix}-\sin(\theta/2)\\\cos(\theta/2)\end{pmatrix},&
 \lambda_4&=\mathrm{i} s^{1/4}\begin{pmatrix}\cos(\theta/2)\\\sin(\theta/2)\end{pmatrix}.
\end{align}
The square spinors follow from
$(\lambda_{i\alpha})^*=\operatorname{sign}(p_i^0)
\widetilde\lambda_{i\dot\alpha}$. Our contractions are
\begin{equation}
 \langle ij\rangle=\lambda_i^\alpha\lambda_{j\alpha},
 \qquad
 [ij]=\widetilde\lambda_{i\dot\alpha}
                  \widetilde\lambda_j^{\dot\alpha}.
\end{equation}
Undotted and dotted indices take the values $1,2$ and
$\dot1,\dot2$, respectively. They are raised and lowered with
antisymmetric tensors satisfying
\begin{equation}
 \varepsilon^{12}=\varepsilon^{\dot1\dot2}=1,
 \qquad
 \varepsilon_{12}=\varepsilon_{\dot1\dot2}=-1.
\end{equation}
These choices give $[12]\langle34\rangle=-s$, as used in the
main text.
\begin{figure}
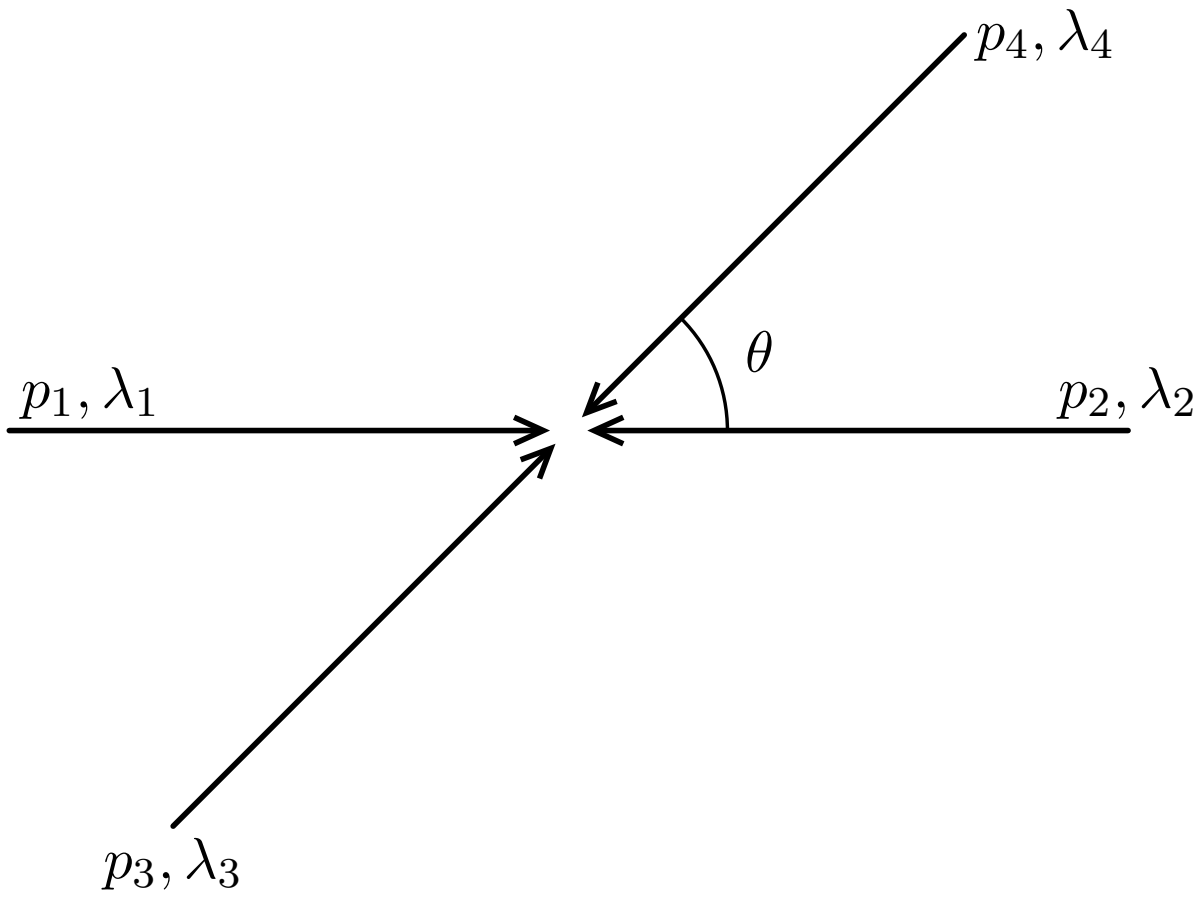

    \centering
    \include{figures/kinematics}
    \caption{Center-of-mass all-incoming momenta assumed throughout.}
    \label{fig:placeholder}
\end{figure}
\subsection{Wigner \texorpdfstring{$d$}{d}-matrix polynomials}
\label{sapp:Wignerd}
Throughout the manuscript $d^J_{\lambda',\lambda}(z)$ are Wigner $d$-matrix elements whose rotation angle has cosine $z=\cos\theta$. For the amplitudes we consider, $\lambda'-\lambda$ is always even, which implies that $d^J_{\lambda',\lambda}(z)$ is a degree-$J$ polynomial in $z$. Suppose $|\lambda|\geq |\lambda'|$, then
\begin{align}
    \label{eq:wignerdexplicit}
    d_{\lambda',\lambda}^J(z)=&\,\sqrt{\frac{(J+\lambda)!(J-\lambda)!}{(J-\lambda')!(J+\lambda')!}}{J +|\lambda-\lambda'|-|\lambda|\choose |\lambda-\lambda'|}\left(\frac{1-z}{2}\right)^{\frac{|\lambda-\lambda'|}{2}}\left(\frac{1+z}{2}\right)^{\frac{|\lambda+\lambda'|}{2}}\times\nonumber\\
    &\times \pFq{2}{1}{|\lambda|-J,J+|\lambda+\lambda'|+|\lambda-\lambda'|-|\lambda|+1}{|\lambda-\lambda'|+1}{\frac{1-z}{2}}\\
    \equiv&\,\sum_{q=0}^{J}v_{J,q}^{\lambda',\lambda}\left(\frac{z-1}{2}\right)^q.
\end{align}
The non-zero coefficients $v^{\lambda',\lambda}_{J,q}$ have the same phase $(-1)^{|\lambda-\lambda'|/2}$ for each $q=0,\dots,J$, and are used extensively in this manuscript. From this it follows that for complex $z=1+\frac{2t}{\mu}$, we can apply the triangle inequality to get
\begin{align}
    \label{eq:triangleinequalityWigner}
    \left|d_{\lambda',\lambda}^J\left(1+\frac{2t}{\mu}\right)\right|\leq\left|d_{\lambda',\lambda}^J\left(1+\frac{2|t|}{\mu}\right)\right|.
\end{align}
\subsection{Properties at imaginary angles}
\label{app:angular}

The Wigner $d$-matrices have a matrix element representation:
\begin{equation}
\label{eq:Wignerddefn}
 d^J_{\lambda'\lambda}(z)=\langle J,\lambda'|e^{-\mathrm{i}\arccos{z} J_y}|J,\lambda\rangle
\end{equation}
For even $\lambda'-\lambda$, any odd power of $J_y$ has zero transition, and so the complex exponential can be replaced with a cosine. Inserting a complete basis of $J_y$ eigenstates $\sum_{m_y}|J,m_y\rangle\langle J,m_y|$, we get that the Wigner $d$-matrix is a matrix element of the following operator
\begin{align}
\label{eq:positive definite operator}
    \sum_{j=-J}^JT_{|j|}(z)|J,j\rangle\langle J,j|,
\end{align}
where $T_{|j|}(z)$ is the degree-$|j|$ Chebyshev polynomial. Continuing to imaginary angle $z=1+2x$ with $x\geq 0$, the $x^q$-coefficient of each Chebyshev polynomial is non-negative. Thus, the operator defined by the $x^q$-coefficient of \eqref{eq:positive definite operator} is positive semidefinite. This operator precisely has as its matrix elements the coefficients $v^{\lambda',\lambda}_{J,q}$. Thus we have proven that for $\lambda'-\lambda$ even, the $v$-coefficients satisfy a Cauchy--Schwarz inequality,
\begin{align}
    \left|v_{J,q}^{\lambda',\lambda}\right|^2\leq v_{J,q}^{\lambda',\lambda'}v_{J,q}^{\lambda,\lambda}.
\end{align}
Moreover, this positive semidefinite-ness at imaginary angles implies a point-wise Cauchy--Schwarz inequality on the Wigner $d$-matrix elements. In particular, parameterize $z=\cosh(\eta)$ with $\eta\in\mathbb{R}$, and pick two values $\eta_1,\eta_2$,
\begin{align}
    \label{eq:WignergeneralCauchy}
    \left|d_{\lambda',\lambda}^J\left(\cosh\left(\frac{\eta_1+\eta_2}{2}\right)\right)\right|^2\leq d^J_{\lambda',\lambda'}\left(\cosh(\eta_1)\right)d^J_{\lambda,\lambda}\left(\cosh(\eta_2)\right).
\end{align}

Also note that when $\lambda'=\lambda$, the same argument demonstrates that the Wigner $d$-matrix has a positive expansion in Chebyshev polynomials,
\begin{align}
\label{eq:Wignerfactorization}
    d_{\lambda,\lambda}^J(z)=\sum_{j=0}^J c^J_{j,\lambda}\cos(j\arccos (z))=\sum_{j=0}^J c^J_{j,\lambda}T_j(z),\quad c_{j,\lambda}^J\geq 0.
\end{align}
Taking $z=\cosh(\eta)$, \eqref{eq:Wignerfactorization} becomes a positive expansion  over real exponentials $e^{j\eta}$ which is monotonically increasing for $\eta\geq 0$. Moreover, its logarithm is convex, because any such sum of exponentials $F(\eta)=\sum_jc_je^{j\eta}$ satisfies
\begin{equation}
 \frac{\dd^2}{\dd\eta^2}\log F(\eta)
 =\sum_j P_j(\eta)j^2
       -\left[\sum_j P_j(\eta)j\right]^2\ge0,
 \qquad
 \text{with }P_j(\eta)=\frac{c_j e^{j\eta}}{F(\eta)}\geq 0.
 \label{eq:logconvexvariance}
\end{equation}
\subsection{Additional properties of $v$-coefficients}
\label{app:afternote}
In this Appendix we prove certain properties of $v$-coefficients that are necessary in the proof of Theorem \ref{thm:regge-helicity-growth}. Expanding \eqref{eq:wignerdexplicit}, we get the following expression for $v_{J,q}^{2h,2h}$,
\begin{align}
\label{eq:v2h2hexplicit}
    v_{J,q}^{2h,2h}=\sum_{i=0}^{\min(2h,q)}{2h\choose i}{J-2h\choose q-i}{J+2h+q-i\choose q-i}.
\end{align}
First we would like to prove that whenever $J\geq 2h+\sqrt{2}(\ell+4)$, these coefficients satisfy
\begin{align}
\label{eq:weirdinequalitiesapp}
    v_{J,\ell+3}^{2h,2h}\geq v_{J,\ell}^{2h,2h},\quad v_{J,\ell+4}^{2h,2h}-v_{J,\ell+3}^{2h,2h}\geq \frac{v_{J,\ell+3}^{2h,2h}}{\ell+4}.
\end{align}
To see this, note that in \eqref{eq:v2h2hexplicit} the last two binomial factors increase with $r=q-i\to r+1$ by a factor
\begin{align}
    \frac{(J-2h-r)(J+2h+r+1)}{(r+1)^2}&\geq\frac{(J-2h-r)(J-2h+r+1)}{(r+1)^2}
\end{align}
Suppose $J\geq 2h+\sqrt{2}(\ell+4)$ and $0\leq r\leq \ell+3$, this factor is bounded below by
\begin{subequations}
    \begin{align}
    \frac{(J-2h-r)(J+2h+r+1)}{(r+1)^2}&\geq\frac{(J-2h-r)(J-2h+r+1)}{(r+1)^2} \\&\geq \frac{(J-2h)^2-(\ell+3)(\ell+4)}{(\ell+4)^2}\\
    &\geq \frac{2(\ell+4)^2-(\ell+3)(\ell+4)}{(\ell+4)^2}\\
    &= 1+\frac{1}{\ell+4}
\end{align}
\end{subequations}
Going from $v_{J,q}^{2h,2h}$ to $v_{J,q+1}^{2h,2h}$, every existing term in the sum \eqref{eq:v2h2hexplicit} increases at least by the factor $(1+\frac{1}{\ell+4})$, and also any new term is non-negative. Thus we get the following inequality whenever $0\leq q\leq \ell+3$,
\begin{align}
    v_{J,q+1}^{2h,2h}\geq \left(1+\frac{1}{\ell+4}\right)v_{J,q}^{2h,2h}.
\end{align}
This inequality implies both of the inequalities in \eqref{eq:weirdinequalitiesapp}.

Finally we prove the inequality \eqref{eq:nonlinearvinequality} relating non-linear combinations of $v$-coefficients
\begin{align}
    \left(v_{J,\ell+1}^{2h,2h}\right)^{\ell-\mathcal{L}(0)+1}\leq \left(v_{J,\mathcal{L}(0)+2}^{2h,2h}\right)^2\left[e^{4\nu+\frac{4\nu+4+12h^2}{\ell+1}}\left((1-\vartheta_\ell)v_{J,\ell+1}^{2h,2h}+\vartheta_\ell v_{J,\ell+3}^{2h,2h}\right)\right]^{\ell-\mathcal{L}(0)-1}.
\end{align}
First note that $v_{J,q}^{2h,2h}\leq v_{J,q}^{0,0}$. Indeed, their ratio has the following expansion of binomials,
\begin{align}
    \frac{v_{J,q}^{2h,2h}}{v_{J,q}^{0,0}}=\sum_{i=0}^qp_i(J,q)\frac{{J+2h\choose i}{J-2h\choose i}}{{J\choose i}^2},\quad 0\leq p_i(J,q)=\frac{{q\choose i}{J\choose i}}{{J+q\choose q}}\leq 1
\end{align}
which is always less than or equal to 1, because $\sum_{i}p_i(J,q)=1$, and the other fraction of binomials is always less than or equal to 1. Furthermore $v_{J,q}^{2h,2h}/v_{J,q}^{0,0}$ is a decreasing sequence in $q$, because probability weights at $q+1$, i.e. $p_i(J,q+1)=\frac{(q+1)^2}{(q+1-i)(J+q+1)}p_i(J,q)$ for $i<q+1$ favors larger $i$ relative to $p_i(J,q)$, while the fraction of binomials is decreasing in $i$.

Because this ratio is decreasing in $q$, we get for even $\ell\geq\mathcal{L}(0)+2$,
\begin{align}
    \frac{v_{J,\ell+1}^{2h,2h}}{v_{J,\ell+1}^{0,0}}\leq\frac{v_{J,\mathcal{L}(0)+2}^{2h,2h}}{v_{J,\mathcal{L}(0)+2}^{0,0}}.
\end{align}
This in particular implies
\begin{align}
    \left(\frac{v_{J,\ell+1}^{2h,2h}}{v_{J,\mathcal{L}(0)+2}^{2h,2h}}\right)^{1/(\ell-\mathcal{L}(0)-1)}\leq \left(\frac{v_{J,\ell+1}^{0,0}}{v_{J,\mathcal{L}(0)+2}^{0,0}}\right)^{1/(\ell-\mathcal{L}(0)-1)}\leq (v_{J,\ell+1}^{0,0})^{1/(\ell+1)},
    \label{eq:ratioupperboundv2h2h}
\end{align}
where the last inequality comes from the fact that the intermediate expression is a geometric mean of $\ell-\mathcal{L}(0)-1$ ratios of $v^{0,0}$-coefficients, and because the ratio $v_{J,q+1}^{0,0}/v_{J,q}^{0,0}$ is decreasing in $q$, it is bounded above by the geometric mean including ratios up to $q=0$. Expressing $v_{J,\ell+1}^{0,0}$ as a product series of rational factors, we write the upper bound in \eqref{eq:ratioupperboundv2h2h} as
\begin{align}
    (v_{J,\ell+1}^{0,0})^{1/(\ell+1)}=\left(\prod_{i=0}^{\ell}\frac{2(\ell+2)^2-i(i+1)}{(i+1)^2}\right)^{1/(\ell+1)}\left(\prod_{i=0}^{\ell}\frac{J(J+1)-i(i+1)}{2(\ell+2)^2-i(i+1)}\right)^{1/(\ell+1)}
\end{align}
The first product series is independent of $J$, but bounded above by $v_{j,\ell+1}^{0,0}\leq (1+\sqrt{2})^{2j}$ with $j$ the smallest integer satisfying $j(j+1)\geq2(\ell+2)^2$. In particular we can suppose $j+1/2\geq \sqrt{2}(\ell+2)$, in which case $j\leq \sqrt{2}(\ell+2)+1/2$, and so
\begin{subequations}
\begin{align}
    \left(\prod_{i=0}^{\ell}\frac{2(\ell+2)^2-i(i+1)}{(i+1)^2}\right)^{1/(\ell+1)}\leq (v_{j,\ell+1}^{0,0})^{1/(\ell+1)}&\leq (1+\sqrt{2})^{2\sqrt{2}+\frac{2\sqrt{2}+1}{\ell+1}}\\
    &=\exp\left[2\nu+\frac{2\nu+\log(1+\sqrt{2})}{\ell+1}\right]
    \label{eq:boundJindfactor}
\end{align}
\end{subequations}
The second product series is itself a geometric mean, bounded above by the corresponding arithmetic mean,
\begin{subequations}
    \begin{align}
    \left(\prod_{i=0}^{\ell}\frac{J(J+1)-i(i+1)}{2(\ell+2)^2-i(i+1)}\right)^{1/(\ell+1)}&\leq\frac{1}{\ell+1}\sum_{i=0}^\ell \frac{J(J+1)-i(i+1)}{2(\ell+2)^2-i(i+1)}\\
    &=1-c_\ell+c_\ell\left(\frac{J(J+1)}{(\ell+2)^2}-1\right)
\end{align}
\label{eq:GM to AM}
\end{subequations}
where $c_\ell$ is between 0 and 1 and equal to
\begin{align}
    c_\ell=\frac{1}{\ell+1}\sum_{i=0}^\ell\frac{1}{2-i(i+1)/(\ell+2)^2}.
\end{align}
Combining \eqref{eq:boundJindfactor} with \eqref{eq:GM to AM}, \eqref{eq:ratioupperboundv2h2h} becomes
\begin{align}
    \left(\frac{v_{J,\ell+1}^{2h,2h}}{v_{J,\mathcal{L}(0)+2}^{2h,2h}}\right)^{1/(\ell-\mathcal{L}(0)-1)}\leq e^{2\nu+\frac{2\nu+\log(1+\sqrt{2})}{\ell+1}}\left(1-c_\ell+c_\ell\left(\frac{J(J+1)}{(\ell+2)^2}-1\right)\right)
\end{align}
Next we square both sides, and because $0<c_\ell<1$, we can bound the right-hand side further by
\begin{align}
    \left(\frac{v_{J,\ell+1}^{2h,2h}}{v_{J,\mathcal{L}(0)+2}^{2h,2h}}\right)^{2/(\ell-\mathcal{L}(0)-1)}\leq e^{4\nu+\frac{4\nu+2\log(1+\sqrt{2})}{\ell+1}}\left(1-c_\ell+c_\ell\left(\frac{J(J+1)}{(\ell+2)^2}-1\right)^2\right)
\end{align}
Now, the squared factor $\left(\frac{J(J+1)}{(\ell+2)^2}-1\right)^2$ can be written explicitly in terms of a ratio of $v^{0,0}$-coefficients,
\begin{align}
    \left(\frac{J(J+1)}{(\ell+2)^2}-1\right)^2=\frac{1}{(\ell+2)^2}+\left(\frac{\ell+3}{\ell+2}\right)^2\frac{v_{J,\ell+3}^{0,0}}{v_{J,\ell+1}^{0,0}}
\end{align}
Which turns the inequality into
\begin{align}
    &\left(\frac{v_{J,\ell+1}^{2h,2h}}{v_{J,\mathcal{L}(0)+2}^{2h,2h}}\right)^{2/(\ell-\mathcal{L}(0)-1)}&&\leq e^{4\nu+\frac{4\nu+2}{\ell+1}}\left(1+\frac{2c_\ell}{(\ell+2)}+\frac{2c_\ell}{(\ell+2)^2}\right)\left(1-\vartheta_\ell+\vartheta_\ell\frac{v_{J,\ell+3}^{0,0}}{v_{J,\ell+1}^{0,0}}\right)\\
   & &&\leq e^{4\nu+\frac{4\nu+4}{\ell+1}}\left(1-\vartheta_\ell+\vartheta_\ell\frac{v_{J,\ell+3}^{0,0}}{v_{J,\ell+1}^{0,0}}\right),\\
   & &&0\leq \vartheta_\ell=\frac{c_\ell\left(\frac{\ell+3}{\ell+2}\right)^2}{1+\frac{2c_\ell}{(\ell+2)}+\frac{2c_\ell}{(\ell+2)^2}}\leq 1.
\end{align}
Finally we must turn the ratio of $v^{0,0}$-coefficients into a ratio of $v^{2h,2h}$-coefficients. This can be done via the upper bound 
\begin{align}
    \frac{v_{J,\ell+3}^{0,0}}{v_{J,\ell+1}^{0,0}}\leq \frac{(J-2h)!(J+2h)!}{(J!)^2}\frac{v_{J,\ell+3}^{2h,2h}}{v_{J,\ell+1}^{2h,2h}}.
\end{align}
Because $J\geq \ell+3$ here, the ratio of factorials is bounded above by a function of $h$ and $\ell$, and hence we can replace the inequality with
\begin{align}
    \frac{v_{J,\ell+3}^{0,0}}{v_{J,\ell+1}^{0,0}}\leq e^{\frac{12h^2}{\ell+1}}\frac{v_{J,\ell+3}^{2h,2h}}{v_{J,\ell+1}^{2h,2h}}.
\end{align}
Finally since $e^{\frac{12h^2}{\ell+1}}\geq 1$, we arrive at
\begin{align}
    \left(\frac{v_{J,\ell+1}^{2h,2h}}{v_{J,\mathcal{L}(0)+2}^{2h,2h}}\right)^{2/(\ell-\mathcal{L}(0)-1)}\leq e^{4\nu+\frac{4\nu+4+12h^2}{\ell+1}}\left(1-\vartheta_\ell+\vartheta_\ell\frac{v_{J,\ell+3}^{2h,2h}}{v_{J,\ell+1}^{2h,2h}}\right).
\end{align}
This inequality is equivalent to \eqref{eq:nonlinearvinequality} after multiplying both sides by $v_{J,\ell+1}^{2h,2h}$, raising to the power of $\ell-\mathcal{L}(0)-1$, and then multiplying both sides by $\left(v_{J,\mathcal{L}(0)+2}^{2h,2h}\right)^2$.
\section{Auxiliary quantities}
\subsection{Convergence of auxiliary coefficients}
\label{app:A}

The convergence argument is adapted from unpublished notes by
Justin Berman.

A crucial step in these proofs is in switching to the auxiliary coefficients, generically denoted as $b^x_{k,q}$. Because they are defined formally as weighted averages, they are not naturally defined from the physical scattering amplitudes and are therefore not guaranteed to converge like the various Wilson coefficients, generically denoted as $a_{k,q}$, when $k-q\geq \mathcal{J}$. In this Appendix we will prove that all $b^x_{k,q}$ converge instead when $k-q\geq \mathcal{L}=2\lceil \mathcal{J}/2\rceil$.

Consider a set of dimensionless coefficients $m^{2k}b^x_{k,q}$ which are formally defined by
\begin{align}
   m^{2k} b^{x}_{k,q}=\left\langle\frac{m^{2k}}{\mu^k}v^{x,x}_{J,q}\right\rangle^{m^x}\geq 0
\end{align}
where $\langle\,\cdot\,\rangle^{m^x}$ is a continuous average over a positive measure $\rho_J(\mu)$ for $\mu\geq\Lambda^2$, together with an average over a discrete set of masses with $m^x\leq m_p<\Lambda$ with positive weights $(g_{p,J})^2\geq 0$
\begin{align}
    \left\langle F(\mu,J)\right\rangle^{m^x}\equiv\sum_{m_p\geq m^x}\sum_{J}(m_p)^{4h}(g_{p,J})^2F(m_p^2,J)+\int_{\Lambda^2}^{\infty}\frac{\mathrm{d}\mu}{\mu}\sum_{J}\rho_J(\mu)F(\mu,J)
\end{align}

First we note that if $m^{2k}b^x_{k,q}$ is convergent, then all $m^{2k'}b^x_{k',q}$ with $k'>k$ are also convergent. This is because $m^{2k}b^x_{k,q}$ can be recast as a Hausdorff moment sequence after changing the integration variable to $z=\Lambda^2\mu^{-1}$,
\begin{align}
    m^{2k}b^x_{k,q}=\sum_{m_p\geq m^x}\sum_{J}(m_p)^{4h}(g_{p,J})^2\frac{m^{2k}}{m_p^{2k}}v^{x,x}_{J,q}+\frac{m^{2k}}{\Lambda^{2k}}\int_{0}^{1}\mathrm{d}z\,z^{k-1}\sum_{J}\rho_J(\Lambda^2z^{-1})v^{x,x}_{J,q}
\end{align}
and so $m^{2k}b^x_{k,q}$ is monotonically decreasing in $k$, i.e. $m^{2k}b^x_{k,q}>m^{2k'}b^x_{k',q}$ when $k'>k$.

Consider the dimensionless coefficients $m^{2k}a_{k,q}$, assumed to have a convergent dispersive representation when $k-q\geq\mathcal{J}$ taking the form 
\begin{align}
     m^{2k} a_{k,q}=\left\langle\frac{m^{2k}}{\mu^k}v^{x,x}_{J,q}\right\rangle^{m^x}+\left\langle\frac{m^{2k}}{\mu^k}\sum_{q'=0}^q U_{q,q'}^kv^{y,y}_{J,q'}\right\rangle^{m^y},\quad U_{q,q'}^k={k-q'\choose q-q'}(-1)^{k-q'},
\end{align}
where $v^{x,x}_{J,q}$ and $v^{y,y}_{J,q}$ are two positive sets of $v$-coefficients that define distinct $b$-coefficients. If $b^x_{k,q}$ and all $b^y_{k,q'}$ coefficients are convergent for $0\leq q'\leq q$, then the $a_{k,q}$ coefficients are similarly related via
\begin{align}
    \label{eq:atob}
    a_{k,q}= b^x_{k,q}+\sum_{q'=0}^q U_{q,q'}^kb^y_{k,q'}.
\end{align}
To prove that certain $b$-coefficients are convergent we will work inductively. For instance, the first convergent $a$-coefficient is $a_{\mathcal{J},0}$, which if $\mathcal{J}$ is even is a positive sum of $b$-coefficients 
\begin{align}
\label{eq:evenbasecase}
    a_{\mathcal{J},0}=b^x_{\mathcal{J},0}+(-1)^{\mathcal{J}}b^y_{\mathcal{J},0}
\end{align}
When $\mathcal{J}$ is even, \eqref{eq:evenbasecase} is a positive sum of non-negative quantities. Thus if $a_{\mathcal{J},0}$ is convergent, then both $b^x_{\mathcal{J},0}$ and $b^y_{\mathcal{J},0}$ are convergent. As previously noted this also means that all $b^x_{k,0}$ are $b^y_{k,0}$ with $k\geq\mathcal{J}$ are convergent. When $\mathcal{J}$ is odd, we cannot use \eqref{eq:evenbasecase} to deduce that $b^x_{\mathcal{J},0}$ and $b^y_{\mathcal{J},0}$ are convergent. Instead we use the next convergent $a$-coefficient $a_{\mathcal{J}+1,0}$
\begin{align}
    \label{eq:oddbasecase}
    a_{\mathcal{J}+1,0}=b^x_{\mathcal{J}+1,0}-(-1)^{\mathcal{J}}b^y_{\mathcal{J}+1,0}.
\end{align}
Combining \eqref{eq:evenbasecase} and \eqref{eq:oddbasecase}, we get
\begin{align}
    \label{eq:genbasecase}
    a_{2\lceil\mathcal{J}/2\rceil,0}=b^x_{2\lceil\mathcal{J}/2\rceil,0} + b^y_{2\lceil\mathcal{J}/2\rceil,0}
\end{align}
and hence $b^x_{k,0}$ and $b^y_{k,0}$ are convergent for all $k\geq 2\lceil\mathcal{J}/2\rceil=\mathcal{L}$. 

This process is guaranteed to continue forever because $U^k_{q,q'}$ is lower triangular, using $a_{\mathcal{L}+q,q}$ to prove the convergence of $b^x_{\mathcal{L}+q,q}$ and $b^y_{\mathcal{L}+q,q}$ and hence $b^x_{k,q}$ and $b^y_{k,q}$ for all $k-q\geq \mathcal{L}$. Let us proceed by induction. Assume that all $b^x_{k,q'}$ and $b^y_{k,q'}$ are convergent for all $k-q'\geq\mathcal{L}$ and $0\leq q'\leq q-1$. With the base case already established, the induction step will be to show that $b^x_{k,q}<\infty$ and $b^y_{k,q}<\infty$ for all $k-q\geq \mathcal{L}$.  Explicitly, \eqref{eq:atob} for $a_{\mathcal{L}+q,q}$ is equal to
\begin{align}
    a_{\mathcal{L}+q,q}=b^x_{\mathcal{L}+q,q} + b^y_{\mathcal{L}+q,q} +\sum_{q'=0}^{q-1}{\mathcal{L}+q-q'\choose q-q'}(-1)^{q-q'}b^y_{\mathcal{L}+q,q'}
\end{align}
Because $a_{\mathcal{L}+q,q}$ is convergent, and all $b^y_{\mathcal{L}+q,q'}$ for $0\leq q'\leq q-1$ are convergent, $b^x_{\mathcal{L}+q,q}$ and $b^y_{\mathcal{L}+q,q}$ must be convergent. This furthermore implies that $b^x_{k,q}$ and $b^y_{k,q}$ are convergent for all $k-q\geq \mathcal{L}$. 

The $b$-coefficients may also be thought of as a function of the mass subtraction point $m$, writing now $b^x_{k,q}(m)$. Because the $b$-coefficients considered in this Appendix are manifestly non-negative, being a sum of positive quantities, $b^x_{k,q}(m)$ cannot increase as $m$ increases. Thus, the convergence range $k-q\geq\mathcal{L}$ does not depend on $m$, even though the range at which the Wilson coefficients $a_{k,q}(m^x,m^y)$ are related to the $b$-coefficients is $k-q\geq \mathcal{J}$, which does depend on the mass subtraction points. We can therefore establish convergence of the $b$-coefficients with mass subtraction points that minimizes $\mathcal{J}$, thereby maximizing the convergence range.

There are also sign indefinite auxiliary coefficients, whose absolute convergence are implied by the convergence of the above non-negative coefficients. For instance there are coefficients denoted as $\widetilde{b}^{x}_{k,q}$, which have an alternating phase relative to $b^{x}_{k,q}$
\begin{align}
    \widetilde{b}^{x}_{k,q}=\left\langle\frac{1}{\mu^k}(-1)^{J-x}v_{J,q}^{x,x}\right\rangle^{m^x},\quad \left|\widetilde{b}^{x}_{k,q}\right|\leq b^{x}_{k,q}.
\end{align}
In Section \ref{sec:mixedamplitudes} there are auxiliary coefficients which are weighted averages with respect to a spectral density $\rho_J^{xy}(\mu)$ which is sign indefinite, but satisfies a Cauchy--Schwarz inequality $\left|\rho_J^{xy}(\mu)\right|\leq \sqrt{\rho_J^{x}(\mu)\rho_J^{y}(\mu)}$. These are generically represented by
\begin{align}
\label{eq:mixed b coeff app}
    \widetilde{b}^{xy}_{k,q}=\left\langle\frac{1}{\mu^k}v_{J,q}^{x,y}\right\rangle^{m^{xy}}.
\end{align}
The $v_{J,q}^{x,y}$ coefficients satisfy $\left|v_{J,q}^{x,y}\right|\leq \sqrt{v_{J,q}^{x,x}v_{J,q}^{y,y}}$, and so $\left|\widetilde{b}^{xy}_{k,q}\right|\leq\sqrt{b^x_{k,q}b^{y}_{k,q}}$. Finally, adding an alternating phase in the weighted average \eqref{eq:mixed b coeff app} does not affect absolute convergence. 

\subsection{Holomorphicity of generating functions}
\label{app:Holomorphic}
In Sections \ref{sec:crosschannel} and \ref{sec:mixedamplitudes}, it is necessary to establish that various dispersive sums are holomorphic in a sufficient interval of non-negative $t$. Here we shall prove holomorphicity in a generic setting that can be applied in both cases.

Consider the function $D^{xy}_{\ell'}(t)$, which has the following dispersive representation
\begin{align}
    D^{xy}_{\ell'}(t)\equiv\left\langle\frac{1}{\mu^{\ell'}}d_{x,y}^J\left(1+\frac{2t}{\mu}\right)\right\rangle_{xy}^{m_1^{xy}}
\end{align}
where $\langle\,\cdot\,\rangle_{xy}^m$ denotes a weighted average with respect to the spectral density $\rho_J^{xy}(\mu)\in\mathbb{R}$. Here we assume $x-y$ is even. When $|y|= x$, we assume $\rho_J^{xy}(\mu)\geq 0$, and when $|y|\neq x$, it instead satisfies a Cauchy--Schwarz inequality,
\begin{align}
\label{eq:genericspectralCauchy}
    \left|\rho_J^{xy}(\mu)\right|^2\leq \rho^{xx}_J(\mu)\rho_J^{yy}(\mu),
\end{align}
with $\rho_J^{xx}(\mu)\geq 0$ and $\rho_J^{yy}(\mu)\geq 0$, and we further take $\rho_J^{-x,-x}(\mu)=\rho_J^{xx}(\mu)$.

Next, consider the generating functions $B_{\ell}^{xx}(t;m^{xx})$ and $B_{\ell}^{yy}(t;m^{yy})$, which are weighted averages with respect to the non-negative spectral densities $\rho_J^{xx}(\mu)$ and $\rho_J^{yy}(\mu)$,
\begin{subequations}
\begin{align}
\label{eq:Bxxapp}
    &B_{\ell}^{xx}(t;m^{xx})\equiv\left\langle\frac{1}{\mu^{\ell}}d_{x,x}^J\left(1+\frac{2t}{\mu}\right)\right\rangle_{xx}^{m^{xx}},\\
\label{eq:Byyapp}
    &B_{\ell}^{yy}(t;m^{yy})\equiv\left\langle\frac{1}{\mu^{\ell}}d_{y,y}^J\left(1+\frac{2t}{\mu}\right)\right\rangle_{yy}^{m^{yy}}.
\end{align}
\end{subequations}
Crucially, we assume that when $\ell$ is even, these generating functions are convergent in a non-negative interval of $t$, dependent on thresholds $\tau_\ell^{xx}$ and $\tau_\ell^{yy}$ defined in their respective channels,
\begin{subequations}
\begin{align}
    &B_\ell^{xx}(t;m^{xx})<\infty,\quad \text{even $\ell$ and }0\leq t<\tau_\ell^{xx},\\
    &B_\ell^{yy}(t;m^{yy})<\infty,\quad \text{even $\ell$ and }0\leq t<\tau_\ell^{yy}
\end{align}
\end{subequations}
for any $m^{xx},m^{yy}>0$. With this, we can prove that $D_{\ell'}^{xy}(t)$ is holomorphic in a complex neighborhood around the non-negative interval,
\begin{align}
\label{eq:Tpqdefn}
    0\leq t < T_{\ell,\ell''}=\frac{1}{4}\left(\sqrt{\tau_{\ell}^{xx}}+\sqrt{\tau_{\ell''}^{yy}}\right)^2,\quad \text{with $\ell,\ell''$ even and $\ell+\ell''=2\ell'$.}
\end{align}
Here we keep $\ell,\ell''$ unspecified, but the largest interval of holomorphicity guaranteed by this argument is obtained by maximizing over $\ell,\ell''$. To prove this, we first split the $\dd\mu$ integration in the weighted average of $D_{\ell'}^{xy}(t)$ into two parts: an integration over $\mu\in[(m_1^{xy})^2,M^2)$ and an integration over $\mu\in[M^2,\infty)$. We write 
\begin{align}
    D_{\ell'}^{xy}(t)=D_{\ell'}^{xy}(t;M) + R_{\ell'}^{xy}(t;m_1^{xy},M),\quad D_{\ell'}^{xy}(t;M)\equiv\left\langle\frac{1}{\mu^{\ell'}}d_{x,y}^J\left(1+\frac{2t}{\mu}\right)\right\rangle_{xy}^{M}
\end{align}
where $R_{\ell'}^{xy}(t;m_1^{xy},M)$ is the remaining integration over $\mu\in[(m_1^{xy})^2,M^2)$. We will prove that both terms are separately holomorphic in the complex disk $|t|<T_{\ell,\ell''}(M)$, where
\begin{align}
    \eta\left(T_{\ell,\ell''}(M);M^2\right)=\frac{1}{2}\eta\left(t_{\ell};M^2\right)+\frac{1}{2}\eta\left(t_{\ell''};M^2\right)
\end{align}
for any $0\leq t_{\ell}<\tau_\ell^{xx}$ and $0\leq t_{\ell''}<\tau_{\ell''}^{yy}$. Here we use $\eta(t;M^2)=\arccosh(1+2t/M^2)$, the rapidity function introduced in Section \ref{sec:SMC}. First consider $D_{\ell'}^{xy}(t;M)$ and call the integrand of the weighted average $K_{\ell'}^{xy}(\mu,J,t)$,
\begin{align}
    K_{\ell'}^{xy}(\mu,J,t)=8(2J+1)\frac{1}{\mu^{\ell'+1}}d_{x,y}^J\left(1+\frac{2t}{\mu}\right)\rho_J^{xy}(\mu)
\end{align}
For all $\mu\geq M^2$, by the monotonically increasing and convexity properties \eqref{eq:convexityMtomu} of $\eta(t;\mu)$, we have
\begin{align}
     \eta\left(T_{\ell,\ell''}(M);\mu\right)\leq\frac{1}{2}\eta\left(t_{\ell};\mu\right)+\frac{1}{2}\eta\left(t_{\ell''};\mu\right).
\end{align}
Using this, \eqref{eq:triangleinequalityWigner},  \eqref{eq:WignergeneralCauchy}, \eqref{eq:genericspectralCauchy}, and $\mu^{-\ell'}=\mu^{-\ell/2}\mu^{-\ell''/2}$, we obtain an upper bound on the absolute value of $K_{\ell'}^{xy}(\mu,J,t)$ when $|t|<T_{\ell,\ell''}(M)$ and $\mu\geq M^2$,
\begin{align}
    \left|K_{\ell'}^{xy}(\mu,J,t)\right|\leq \sqrt{K_{\ell}^{xx}(\mu,J,t_\ell)K_{\ell''}^{yy}(\mu,J,t_{\ell''})},
\end{align}
where $K_{\ell}^{xx}(\mu,J,t)$ and $K_{\ell''}^{yy}(\mu,J,t)$ are the corresponding integrands for \eqref{eq:Bxxapp} and \eqref{eq:Byyapp}. Using the Cauchy--Schwarz inequality once more, this bound implies
\begin{align}
    \left|D_{\ell'}^{xy}(t;M)\right|\leq \sqrt{B_{\ell}^{xx}(t_{\ell};M)B_{\ell''}^{yy}(t_{\ell''};M)}.
\end{align}
Because $t_{\ell}<\tau_{\ell}^{xx}$ and $t_{\ell''}<\tau_{\ell''}^{yy}$, each factor on the right-hand side is finite by assumption and therefore the integrand $K_{\ell'}^{xy}(\mu,J,t)$ is uniformly bounded above by an integrable function. 

If the integral of $D_{\ell'}^{xy}(t;M)$ over any closed contour $\Gamma$  within the disk $|t|<T_{\ell,\ell''}(M)$ vanishes, then $D_{\ell'}^{xy}(t;M)$ is analytic in that disk. The uniform and integrable bound of the integrand allows us to move the contour integral inside the weighted average,
\begin{align}
    \oint_{\Gamma}\frac{\dd t}{2\pi\mathrm{i}} D_{\ell'}^{xy}(t;M)=\left\langle \oint_{\Gamma}\frac{\dd t}{2\pi\mathrm{i}}\frac{1}{\mu^{\ell'}}d_{x,y}^J\left(1+\frac{2t}{\mu}\right)\right\rangle_{xy}^{M}=0.
\end{align}
This vanishes because the integrand itself is holomorphic in $t$. Since this is valid for any $t_\ell<\tau_{\ell}^{xx}$ and $t_{\ell''}<\tau_{\ell''}^{yy}$, we have proven that $D_{\ell'}^{xy}(t;M)$ is holomorphic in the complex disk $|t|<T^*_{\ell,\ell''}(M)$, where
\begin{align}
    \eta\left(T^*_{\ell,\ell''}(M);M^2\right)=\frac{1}{2}\eta\left(\tau_{\ell}^{xx};M^2\right)+\frac{1}{2}\eta\left(\tau_{\ell''}^{yy};M^2\right).
\end{align}

Next we prove that the remainder function $R_{\ell'}^{xy}(t;m_1^{xy},M)$ is holomorphic in the disk $|t|<\Lambda^2$. This function is defined through the same integrand $K_{\ell'}^{xy}(\mu,J,t)$, but with a $\dd\mu$ integration over $\mu\in[(m_1^{xy})^2,M^2)$. Choose an even $Q>\ell'$ such that both $\tau_Q^{xx}=\tau_{Q}^{yy}=\Lambda^2$. For any $0<R<\Lambda^2$, consider the disk $|t|<R$. When $\mu<M^2$, we have $\mu^{-\ell'}<M^{2(Q-\ell')}\mu^{-Q}$, and we now get the upper bound on the integrand
\begin{align}
    \left|K_{\ell'}^{xy}(\mu,J,t)\right|\leq M^{2(Q-\ell')}\sqrt{K_Q^{xx}(\mu,J,R)K_Q^{yy}(\mu,J,R)}.
\end{align}
Integrating $K_{\ell'}^{xy}(\mu,J,t)$ over $\mu\in[(m_1^{xy})^2,M^2)$, we can use the Cauchy--Schwarz inequality to get
\begin{align}
    \left|R_{\ell'}^{xy}(t;m_1^{xy},M)\right|\leq M^{2(Q-\ell')}\sqrt{\left(\int_{(m_1^{xy})^2}^{M^2}\dd\mu\sum_JK^{xx}_Q(\mu,J,R)\right)\left(\int_{(m_1^{xy})^2}^{M^2}\dd\mu\sum_JK^{yy}_Q(\mu,J,R)\right)}.
\end{align}
$K_Q^{xx}(\mu,J,R)$ and $K_Q^{yy}(\mu,J,R)$ are both positive, so this right-hand side is bounded above by the same expression with the $\dd\mu$ integration extended over $\mu\in[(m_1^{xy})^2,\infty)$. Hence,
\begin{align}
    \left|R_{\ell'}^{xy}(t;m_1^{xy},M)\right|\leq M^{2(Q-\ell')}\sqrt{B_Q^{xx}(R,m_1^{xy})B_Q^{yy}(R,m_1^{xy})}.
\end{align}
And so the integrand is bounded uniformly above by an integrable function in this disk. The same contour argument shows that $R_{\ell'}^{xy}(t;m_1^{xy},M)$ is holomorphic in the complex disk $|t|<\Lambda^2$.

The original function $D_{\ell'}^{xy}(t)$ is holomorphic in the intersection of the two complex disks $|t|<T_{\ell,\ell''}^*(M)$ and $|t|<\Lambda^2$. Now, $\tau_{\ell}^{xx},\tau_{\ell''}^{yy}\leq\Lambda^2$. Because $\eta(t;M^2)$ is an increasing function of $t$, $T_{\ell,\ell''}^*(M)$ is in between $\tau_{\ell}^{xx},\tau_{\ell''}^{yy}$, and hence $T_{\ell,\ell''}^*(M)\leq \Lambda^2$. This means that $D_{\ell'}^{xy}(t)$ is holomorphic in the complex disk $|t|<T_{\ell,\ell''}^*(M)$.

Note that $D_{\ell'}^{xy}(t)$ does not depend on $M$. Since we have proven holomorphicity for any $0<M<\infty$, we may take the $M\to\infty$ limit of $T_{\ell,\ell''}^*(M)$. The resulting complex disk of holomorphicity is $|t|<T_{\ell,\ell''}$ with $T_{\ell,\ell''}$ defined in \eqref{eq:Tpqdefn}.

Other dispersive sums encountered in the main text share a similar domain of holomorphicity. These dispersive sums look like
\begin{subequations}
    \begin{align}
    \label{eq:~Capp}
    \widetilde{D}^{xy}_{\ell'}(t)&=\left\langle\frac{(-1)^{J-y}}{\mu^{\ell'}}d_{x,y}^J\left(1+\frac{2t}{\mu}\right)\right\rangle_{xy}^{m_1^{xy}},\\
    \label{eq:UCapp}
    \mathcal{U}D^{xy}_{\ell'}(t)&=\left\langle\frac{1}{\mu^{\ell'}}\frac{(-1)^{\ell'}}{(1+t/\mu)^{\ell'+1}}d_{x,y}^J\left(1+\frac{2t}{\mu}\right)\right\rangle_{xy}^{m_1^{xy}},\\
    \label{eq:U~Capp}
    \mathcal{U}\widetilde{D}^{xy}_{\ell'}(t)&=\left\langle\frac{(-1)^{J-y}}{\mu^{\ell'}}\frac{(-1)^{\ell'}}{(1+t/\mu)^{\ell'+1}}d_{x,y}^J\left(1+\frac{2t}{\mu}\right)\right\rangle_{xy}^{m_1^{xy}}.
\end{align}
\end{subequations}
Because it only differs by an alternating phase, \eqref{eq:~Capp} has the same domain of holomorphicity as $D_{\ell'}^{xy}(t)$. The dispersive sums \eqref{eq:UCapp} and \eqref{eq:U~Capp} have a modified domain of holomorphicity due to the denominator which introduces poles or branch cuts in $t$ if $t\leq-(m_1^{xy})^2$. They nevertheless remain holomorphic if we restrict to the domain of $t$ with $|t|<T_{\ell,\ell''}$ and $\text{Re }t>-(m_1^{xy})^2/2$. All such functions encountered are therefore holomorphic in a complex neighborhood around the interval \eqref{eq:Tpqdefn}.
\subsection{Fractional forward moments}
\label{sec:forward-derived}
In this Appendix we prove the finiteness of \eqref{eq:smc-forward-moment} for any $\epsilon>0$ and $M>0$,
\begin{align}
    \label{eq:forwardmomentfractional}
    B_{\alpha+\epsilon}^X(0;M)=\left\langle\frac{1}{\mu^{\alpha+\epsilon}}\right\rangle_X^{M}<\infty,\quad X=+-,++.
\end{align}
To start, consider the following contour integral,
\begin{align}
    \oint_{\Gamma_R}\frac{\dd s}{2\pi\mathrm{i}}\frac{s R^{\mathcal{L}(0)}}{(s^2+R^2)^{1+\mathcal{L}(0)/2}}\mathcal{A}_{+-+-}^h(s,t),
\end{align}
where the contour $\Gamma_R$ is two counter-clockwise circles surrounding $s=\pm\mathrm{i}R$, each of radius $R/2$. When $t<0$, we can deform the two circles to a large circle at infinity whose contribution vanishes, leaving an integration over discontinuities which we call $H_R(t)$,
\begin{align}
    \label{eq:HRt}
    H_R(t)\equiv&\,\left\langle\frac{\mu^2R^{\mathcal{L}(0)}}{(\mu^2+R^2)^{1+\mathcal{L}(0)/2}}d_{2h,2h}^J\left(1+\frac{2t}{\mu}\right)\right\rangle_{+-}^{m_1^{+-}}\nonumber\\&+\left\langle\frac{\mu(\mu+t)R^{\mathcal{L}(0)}}{((\mu+t)^2+R^2)^{1+\mathcal{L}(0)/2}}d_{0,0}^J\left(1+\frac{2t}{\mu}\right)\right\rangle_{++}^{m_1^{++}}.
\end{align}
The choice of powers involving $\mathcal{L}(0)$ guarantees that the contribution from the graviton pole vanishes from this contour. At fixed $t<0$, we can use the Regge boundedness \eqref{eq:Regge} and the fact that $|H_R(t)|$ is bounded from above by $C\sup_{s\in\Gamma_R}|\mathcal{A}_{+-+-}^h(s,t)|$ for some constant $C$ to obtain
\begin{align}
\label{eq:HRtlimit}
    \lim_{R\to\infty}\frac{H_R(t)}{R^\alpha}=0, \quad \text{at fixed }t<0.
\end{align}
Note that this does not necessarily hold at $t=0$. We can instead prove a weaker uniform finite bound inside the complex disk $|t|<a$ for any $0<a< \min(m_1^{+-},m_1^{++})^2$ using \eqref{eq:HRt},
\begin{align}
\label{eq:HRtuniform}
    \sup_{|t|<a}|H_R(t)|< C_a R^{\mathcal{L}(0)}\left(B_{\mathcal{L}(0)}^{+-}(a;m_0^{+-})+B_{\mathcal{L}(0)}^{++}(a;m_0^{++})\right)<\infty.
\end{align}
Given this uniform bound, which is valid at $t=0$, $H_R(0)$ can only mildly violate \eqref{eq:HRtlimit}. In particular we find that for any $\epsilon>0$,
\begin{align}
\label{eq:Hr0lim}
    \lim_{R\to\infty}\frac{H_R(0)}{R^{\alpha+\epsilon/2}}=0.
\end{align}
This follows from \eqref{eq:HRtlimit} and \eqref{eq:HRtuniform} by using a Taylor approximation of $H_R(t)$ with sufficiently large degree and the classical Remez inequality. For the technical bounds that are necessary to demonstrate this, see \cite{BRUDNYI_YOMDIN_2016}. Now consider the following integral with $0<M<\min(m_1^{+-},m_1^{++})$, which is finite due to \eqref{eq:Hr0lim},
\begin{align}
\label{eq:HRaeintfinite}
    \int_{M^2}^{\infty}\dd R\frac{1}{R^{1+\alpha+\epsilon}}H_R(0)<\infty.
\end{align}
We can change the order of integration, resulting in the lower bound,
\begin{align}
    \int_{M^2}^{\infty}\dd R\frac{1}{R^{1+\alpha+\epsilon}}H_R(0)=&\,\left\langle \int_{M^2}^{\infty}\dd R\frac{1}{R^{1+\alpha+\epsilon}}\frac{\mu^2R^{\mathcal{L}(0)}}{(\mu^2+R^2)^{1+\mathcal{L}(0)/2}}\right\rangle_{+-}^{m_1^{+-}}\nonumber\\
    &+\left\langle \int_{M^2}^{\infty}\dd R\frac{1}{R^{1+\alpha+\epsilon}}\frac{\mu^2R^{\mathcal{L}(0)}}{(\mu^2+R^2)^{1+\mathcal{L}(0)/2}}\right\rangle_{++}^{m_1^{++}}\\
    \geq &\,\left\langle \int_{\mu}^{2\mu}\dd R\frac{1}{R^{1+\alpha+\epsilon}}\frac{\mu^2R^{\mathcal{L}(0)}}{(\mu^2+R^2)^{1+\mathcal{L}(0)/2}}\right\rangle_{+-}^{m_1^{+-}}\nonumber\\
    &+\left\langle \int_{\mu}^{2\mu}\dd R\frac{1}{R^{1+\alpha+\epsilon}}\frac{\mu^2R^{\mathcal{L}(0)}}{(\mu^2+R^2)^{1+\mathcal{L}(0)/2}}\right\rangle_{++}^{m_1^{++}}\\
    \label{eq:B+Bapp}
    =&\int_{1}^{2}\dd x\frac{x^{\mathcal{L}(0)-1-\alpha-\epsilon}}{(1+x^2)^{1+\mathcal{L}(0)/2}}\left(\left\langle \frac{1}{\mu^{\alpha+\epsilon}}\right\rangle_{+-}^{m_1^{+-}}+\left\langle  \frac{1}{\mu^{\alpha+\epsilon}}\right\rangle_{++}^{m_1^{++}}\right).
\end{align}
Because of \eqref{eq:HRaeintfinite}, and each term in \eqref{eq:B+Bapp} is positive, we get \eqref{eq:forwardmomentfractional} for $M=m_1^X$ for both $X=+-,++$. Finally this must also be true for any $M>m_1^X$, because the integrands are positive and raising the subtraction point can only decrease the weighted average.
\section{Properties of crossing anomaly coefficients}
\label{app:B}
In this Appendix, we prove the properties \eqref{eq:f0sign} and \eqref{eq:f0<v00} of the crossing anomaly coefficients $f^0_{J,k,q}$ and $f^{\lambda}_{J,k,q}$. Here we assume $J$ is even in $f^0_{J,k,q}$, while $J\geq \lambda$ in $f^\lambda_{J,k,q}$.

First, let us define the generating functions $F^0_J(x,y)$ and $F^\lambda_J(x,y)$ for these coefficients, respectively
\begin{align}
    \label{eq:F0gen}
    &F^0_J(x,y)\equiv\sum_{k\geq0}\sum_{q=0}^k(-1)^{k+1}{k\choose q}f^0_{J,k,q}x^{k-q}y^{q},\\
    \label{eq:Fhgen}
    &F^\lambda_J(x,y)\equiv\sum_{k\geq0}\sum_{q=0}^k(-1)^{k+1}{k-\lambda\choose q-\lambda}f^\lambda_{J,k,q}x^{k-q}y^{q}.
\end{align}
Using the explicit expressions of the $f$-coefficients in terms of $v$-coefficients, one can show,
\begin{align}
\label{eq:F0resum}
    &F^0_J(x,y)=\frac{d_{0,0}^J(1+2x)-d_{0,0}^J(-1-2y)}{1+x+y},\\
    \label{eq:Fhresum}
    &F^\lambda_J(x,y)=\frac{\left(\frac{-y}{1+x}\right)^{\lambda}d_{\lambda,\lambda}^{J}(1+2x)-d_{\lambda,\lambda}^{J}(-1-2y)}{1+x+y}.
\end{align}
To prove \eqref{eq:f0sign}, we note that the diagonal Wigner $d$-matrices have a positive expansion in Chebyshev polynomials \eqref{eq:Wignerfactorization},
\begin{align}
    d_{\lambda,\lambda}^J(1+2x)=\sum_{j=0}^{J}c^J_{j,\lambda}T_j(1+2x),\quad c^J_{j,\lambda}\geq 0.
\end{align}
Consider then the generating function
\begin{align}
    \Phi(x,y,t)&=\sum_{j\geq 0}\frac{T_j(1+2x)-T_j(-1-2y)}{1+x+y}t^j=\frac{2t(1-t^2)}{\left((1-t)^2-4tx\right)\left((1+t)^2+4ty\right)}
\end{align}
Consequently, Taylor expanding $ \Phi(x,y,t)$ around $x,y=0$ allows us to extract the sign of the $x^{k-q}y^q$ coefficient. Explicitly this coefficient is
\begin{align}
\label{eq:f0expansioncoeff}
    \Phi_{k,q}(t)=\frac{2(-1)^q}{(1-t^2)^{2q+1}}\frac{4^{k}t^{k+1}}{(1-t)^{2(k-2q)}}
\end{align}
As long as $k\geq 2q$, the sign of this coefficient is $(-1)^q$ for $0<t<1$.

Given that $d_{0,0}^J(1+2x)$ has a positive Chebyshev expansion, this applies also to \eqref{eq:F0gen}, giving for $k\geq 2q$ after extracting each $t^j$ coefficient and doing a sum over $j$ weighted by $c_{j,0}^J$,
\begin{align}
    (-1)^{k+q+1}f^0_{J,k,q}\geq 0.
\end{align}
The generating function for $f^\lambda_{J,k,q}$ is not in the right form to apply the same argument, because of the factor $\left(\frac{-y}{1+x}\right)^{\lambda}$. Consider instead the auxiliary generating function with this factor removed,
\begin{align}
    \label{eq:~Fhresum}
    \widetilde{F}^\lambda_J(x,y)\equiv\frac{d_{\lambda,\lambda}^{J}(1+2x)-d_{\lambda,\lambda}^{J}(-1-2y)}{1+x+y}.
\end{align}
The difference between $F^\lambda_J$ and $\widetilde{F}^\lambda_J$ is a polynomial in $y$ of degree $\lambda-1$,
\begin{align}
    F^\lambda_J(x,y)-\widetilde{F}^\lambda_J(x,y)=\frac{\left(\frac{-y}{1+x}\right)^{\lambda}-1}{1+x+y}d_{\lambda,\lambda}^J(1+2x),
\end{align}
because the numerator has one zero at $y=-1-x$. Thus, the $x^{k-q}y^q$ coefficients of $F^\lambda_J(x,y)$ and $\widetilde{F}^\lambda_J(x,y)$ agree as long as $q\geq \lambda$.

The same argument using the positive Chebyshev expansion can be used to prove that for $k\geq 2q$ and $q\geq \lambda$,
\begin{align}
    (-1)^{k+q+1}f^\lambda_{J,k,q}\geq 0.
\end{align}
The remainder of this Appendix is devoted to proving for $k\geq 2q$,
\begin{align}
\label{eq:|f0|<v00app}
    \binom{k}{q}\left|f^0_{J,k,q}\right|\leq v^{0,0}_{J,k-q}.
\end{align}
This implies \eqref{eq:f0<v00} because $v^{0,0}_{J,q}\geq 0$. For this, define the generating function
\begin{align}
    \Psi(x,t)=\sum_{j\geq0}T_j(1+2x)t^j=\frac{1-t(1+2x)}{1-2t(1+2x)+t^2}
\end{align}
which has as its $x^{k-q}$ coefficient,
\begin{align}
\label{eq:v00expansioncoeff}
    \Psi_{k-q}(t)=\frac{2^{2(k-q)}t^{k-q}}{2(1-t)^{2(k-q)+1}}(1+t),\quad k-q>0
\end{align}
The following identity between $\Psi_{k-q}(t)$ and $\Phi_{k,q'}(t)$ will be useful,
\begin{align}
    \Psi_{k-q}(t)=(-1)^q\Phi_{k,q}(t)+\sum_{q'=0}^q(-1)^{q-q'}\Phi_{k-q'-1,q-q'}(t)
\end{align}
Each term on the right-hand side is non-negative for $0<t<1$ and $k\geq 2q$, with the first term generating coefficients that can be used to construct $f^0_{J,k,q}$, by extracting each $t^j$ coefficient and do a sum over $j$ weighted by $c_{j,0}^J$. If we do this, we get \eqref{eq:|f0|<v00app}.

\section{Numerical implementation}
\label{app:numimp}
In this Appendix, we explain the details of the numerical tests resulting in Figures \ref{fig:+-firstisolatedstate}, \ref{fig:++firstisolatedstate}, and \ref{fig:gapnumerics}. The bounds on the isolated state couplings are obtained using the Semidefinite program solver SDPB \cite{Simmons-Duffin:2015qma}. For the test in Figures \ref{fig:+-firstisolatedstate}, \ref{fig:++firstisolatedstate}, we restrict to $h=1$ and $G=0$, so that we can use forward limit dispersion relations in SDPB without needing to smear over a finite range of $t$ as in \cite{CaronHuotEtAl2021}. For the test in Figure \ref{fig:gapnumerics}, we restrict to $h=2$ and $G>0$.

We assume $\alpha=2$, and the subtraction points $m^X=0$ so that $\mathcal{J}(0)=2$ when $G=0$ and $\mathcal{J}(0)=3$ when $G>0$, with a low energy expansion given by \eqref{eq:lowenergyexpansion}, which we write again including the contribution to $f(s,t)$ which is regular in $s,t,u$
\begin{align}
\label{eq:lowenergyexpansionNEW}
    f(s,t)= 8\pi G\frac{u^{4-2h}}{stu}
       -\frac{\beta_\phi^2}{u}
       +\delta_{h,2}\beta_{R^3}^2\frac{st}{u}+\sum_{k=0}^{\infty}\sum_{q=0}^{k}f_{k,q}s^{k-q}t^q
\end{align}
with $f_{k,k-q}=f_{k,q}$. The coefficients $f_{k,q}$ trivialize the crossing constraints of the elastic four-photon sector, and are related linearly to the over-complete Wilson coefficients defined in Section \ref{sec:setup}. For instance, the coefficient $f_{0,0}$ is equal to $a^{(+-)}_{2,0}$ when $h=1$, or $a^{(+-)}_{4,0}$ when $h=2$. In general when $G>0$, it is not possible to derive forward limit dispersion relations involving $G$. As in \cite{CaronHuotEtAl2021}, we can derive an improved dispersion relation for fixed $t<0$, which gives a dispersive representation for a finite linear combination of Wilson coefficients involving $G$. 

When $h=1$, this improved dispersion relation involving $G$ is equal to
\begin{align}
     -\frac{8\pi G}{t}+f_{0,0}=\left\langle \mathcal{C}^{++}_{\text{imp},2,1,t}(\mu,J)\right\rangle_{++}^{m_1^{++}}+\left\langle \mathcal{C}^{+-}_{\text{imp},2,1,t}(\mu,J)\right\rangle_{+-}^{m_1^{+-}}
\end{align}
and when $h=2$, it is equal to
\begin{align}
    -\frac{8\pi G}{t}=\left\langle \mathcal{C}^{++}_{\text{imp},2,2,t}(\mu,J)\right\rangle_{++}^{m_1^{++}}+\left\langle \mathcal{C}^{+-}_{\text{imp},2,2,t}(\mu,J)\right\rangle_{+-}^{m_1^{+-}}
    \label{eq:improvedsumrule}
\end{align}
where
\begin{subequations}
   \begin{align}
    &\mathcal{C}^{++}_{\text{imp},2,h,t}(\mu,J)=\frac{1}{(\mu+t)^2}d^J_{0,0}\left(1+\frac{2t}{\mu}\right)+\frac{t}{\mu^3}\frac{(\mathcal{J}^2+1)t^2+(\mathcal{J}^2+3)t\mu+3\mu^2}{(\mu+t)^2},\\
    &\mathcal{C}^{+-}_{\text{imp},2,h,t}(\mu,J)=\frac{1}{\mu(\mu+t)}d^J_{2h,2h}\left(1+\frac{2t}{\mu}\right)-\frac{t}{\mu^3}\frac{(\mathcal{J}^2-4-4h^2)t+3\mu}{\mu-t}.
\end{align} 
\end{subequations}
When $h=1$ and $G=0$, $f_{0,0}$ has the forward limit dispersive representation,
\begin{align}
    f_{0,0}=\sum_{m_p^{+-}}\sum_{J=2}^{J_p^{+-}}(g_{p,J}^{+-})^2+\sum_{m_p^{++}}\sum_{\substack{J=0\\\text{even}}}^{J_p^{++}}(g_{p,J}^{++})^2+\left\langle\frac{1}{\mu^2}\right\rangle_{+-}^{\Lambda}+\left\langle\frac{1}{\mu^2}\right\rangle_{++}^{\Lambda}\geq 0.
\end{align}

\subsection{Null functionals}
\label{sapp:Nullconstraints}
There are three infinite families of null functionals which are implied by the crossing relations \eqref{eq:subtractedcrossing}, which we generically denote as $\mathcal{N}^X_{\ell,t}(\mu,J)$, valid for every even $\ell\geq 2$ when $G=0$ and every even $\ell\geq 4$ when $G>0$, obeying
\begin{align}
    \left\langle\mathcal{N}^{++}_{\ell,t}(\mu,J)\right\rangle_{++}^{m_1^{++}}+\left\langle\mathcal{N}^{+-}_{\ell,t}(\mu,J)\right\rangle_{+-}^{m_1^{+-}}=0.
\end{align}
We write here each of the three infinite families explicitly, denoting them as $\mathcal{X}^X_{\ell,t}(\mu,J)$, $\mathcal{Y}^X_{\ell,t}(\mu,J)$, and $\mathcal{Z}^X_{\ell,t}(\mu,J)$. These can be derived using the general procedure described in Appendix A.1 of \cite{CaronHuotVanDuong2021}, applied to each of the three elastic amplitudes $\mathcal{A}_{+-+-}$, $\mathcal{A}_{+--+}$, and $\mathcal{A}_{++--}$, respectively
\begin{subequations}
\begin{align}
     \mathcal{X}^{++}_{\ell,t}(\mu,J)=&\frac{1}{t(\mu+t)}\frac{\mu d_{0,0}^J\left(1+\frac{2t}{\mu}\right)}{(\mu t(\mu+t))^{\ell/2}}\nonumber\\
     &-\text{Res}_{t'=0}\left(\frac{2t'+\mu}{(\mu+t')t'(\mu+t+t')(t-t')}\frac{\mu d_{0,0}^J\left(1+\frac{2t'}{\mu}\right)}{(\mu t'(\mu+t'))^{\ell/2}}\right),\\
    \mathcal{X}^{+-}_{\ell,t}(\mu,J)=&\frac{1}{ t}\frac{d_{2h,2h}^J\left(1+\frac{2t}{\mu}\right)}{(\mu t(\mu+t))^{\ell/2}}-\text{Res}_{t'=0}\left(\frac{\mu-t'}{ t'(t-t')(\mu-t)}\frac{d_{2h,2h}^J\left(1+\frac{2t'}{\mu}\right)}{(\mu t'(\mu+t'))^{\ell/2}}\right)\nonumber\\
    &-\text{Res}_{t'=0}\left(\frac{(2\mu+t')(-1)^{J-2h}}{(\mu+t')(\mu-t)(\mu+t+t')}\frac{d_{2h,-2h}^J\left(1+\frac{2t'}{\mu}\right)}{(\mu t'(\mu+t'))^{\ell/2}}\right),
\end{align}
\end{subequations}
\begin{subequations}
    \begin{align}
     \mathcal{Y}^{++}_{\ell,t}(\mu,J)=&-\text{Res}_{t'=0}\left(\frac{2t'+\mu}{(\mu+t')t'(\mu-t)}\frac{ d_{0,0}^J\left(1+\frac{2t'}{\mu}\right)}{(\mu t'(\mu+t'))^{\ell/2}}\right),\\
    \mathcal{Y}^{+-}_{\ell,t}(\mu,J)=&\frac{2\mu+t}{ t(\mu+t)}\frac{(-1)^{J-2h}d_{2h,-2h}^J\left(1+\frac{2t}{\mu}\right)}{(\mu t(\mu+t))^{\ell/2}}\nonumber\\
    &\hspace{-2.3cm}-\text{Res}_{t'=0}\left(\frac{(2\mu+t')(-1)^{J-2h}}{t'(\mu+t')(t-t')}\frac{d_{2h,-2h}^J\left(1+\frac{2t'}{\mu}\right)}{(\mu t'(\mu+t'))^{\ell/2}}+\frac{t'-\mu}{ t'(\mu+t')(\mu+t+t')}\frac{d_{2h,2h}^J\left(1+\frac{2t'}{\mu}\right)}{(\mu t'(\mu+t'))^{\ell/2}}\right),
\end{align}
\end{subequations}
\begin{subequations}
\begin{align}
     \mathcal{Z}^{++}_{\ell,t}(\mu,J)=&\frac{1}{t}\frac{d_{0,0}^J\left(1+\frac{2t}{\mu}\right)}{(\mu t(\mu+t))^{\ell/2}}+\text{Res}_{t'=0}\left(\frac{(2t'+\mu)(\mu+t)}{(\mu+t')t'(\mu+t+t')(t'-t)}\frac{ d_{0,0}^J\left(1+\frac{2t'}{\mu}\right)}{(\mu t'(\mu+t'))^{\ell/2}}\right),\\
    \mathcal{Z}^{+-}_{\ell,t}(\mu,J)=&\frac{\mu}{ t(\mu+t)}\frac{d_{2h,2h}^J\left(1+\frac{2t}{\mu}\right)}{(\mu t(\mu+t))^{\ell/2}}+\text{Res}_{t'=0}\left(\frac{(t'-\mu)(\mu+t'-t)}{ t'(t'-t)(t-\mu)(\mu+t')}\frac{d_{2h,2h}^J\left(1+\frac{2t'}{\mu}\right)}{(\mu t'(\mu+t'))^{\ell/2}}\right)\nonumber\\
    &+\text{Res}_{t'=0}\left(\frac{(2\mu+t')(t+t')(-1)^{J-2h}}{t'(t-\mu)(\mu+t')(\mu+t+t')}\frac{d_{2h,-2h}^J\left(1+\frac{2t'}{\mu}\right)}{(\mu t'(\mu+t'))^{\ell/2}}\right).
\end{align}
\end{subequations}
Each coefficient in the Taylor series expansion around $t=0$ of these null functionals generates a forward limit null constraint. Each null constraint obtained in this way is homogeneous in $\mu$, scaling like $1/\mu^{k}$ for $k\geq4$. When $G>0$, there is a linear combination of null functionals that can be used when $\ell=2$, because they are derived from a combination of amplitudes that suppresses the Regge growth of the graviton exchange,
\begin{align}
    &\mathcal{Z}^X_{2,t}(\mu,J)-\mathcal{X}^X_{2,t}(\mu,J).
\end{align}
When $h=2$ and $G>0$, there is an additional null constraint coming from the $t^0$ coefficient of $\mathcal{Y}_{2,t}^X(\mu,J)$,
\begin{align}
\label{eq:k=4null}
    -\left\langle\frac{\mathcal{J}^2}{\mu^4}\right\rangle_{++}^{m_1^{++}}+\left\langle\frac{\mathcal{J}^2-20}{\mu^4}\right\rangle_{+-}^{m_1^{+-}}=0
\end{align}
where $\mathcal{J}^2\equiv J(J+1)$.

There are two additional families of forward null constraints that are not captured by these functionals. The first comes from the crossing relation $a^{(++)}_{3q,2q}-\widetilde{a}^{(+-)}_{3q,q}=0$ for each $q\geq 2h$. The second is special to $h=2$, coming from the fact that $a^{(++)}_{3+q,q}=0$ when $q\geq3$. Finally when $h=1$ and $G=0$, there is another single null constraint, obtained in~\cite{HenrikssonEtAl2022WGC},
\begin{align}
    \left\langle\frac{\mathcal{J}^2}{\mu^3}\right\rangle_{++}^{m_1^{++}}+\left\langle\frac{\mathcal{J}^2-7}{\mu^3}\right\rangle_{+-}^{m_1^{+-}}=0.
\end{align}

For the following optimization problems, we compile all forward limit null constraints obtained in this way into a single sequence $N^X_{i}(\mu,J)$ for each integer $i\geq 1$. This sequence is ordered such that the scale factor $k$ in $1/\mu^{k}$ is monotonically increasing with $i$.
\subsection{Sequential spin constraints}
\label{app:SSCnum}
In Figures \ref{fig:+-firstisolatedstate} and \ref{fig:++firstisolatedstate}, we bound $(g^X_{1,J})^2/f_{0,0}$ as a function of the number of null constraints we use in the optimization problem. Using the null constraints $N^X_{i}(\mu,J)$ we can write for any $a$ and $b_i$,
\begin{align}
af_{0,0}=&\,\sum_{J=2}^{J_1^{+-}}(g_{1,J}^{+-})^2\left(a+m_1^4\sum_i b_iN_i^{+-}(m_1^2,J)\right)+\sum_{\substack{J=0\\\text{even}}}^{J_1^{++}}(g_{1,J}^{++})^2\left(a+m_1^4\sum_i b_iN_i^{++}(m_1^2,J)\right)\nonumber\\&+\left\langle\frac{a}{\mu^2}+\sum_i b_iN_i^{+-}(\mu,J)\right\rangle_{+-}^{\Lambda}+\left\langle\frac{a}{\mu^2}+\sum_i b_iN_i^{++}(\mu,J)\right\rangle_{++}^{\Lambda}
\end{align}
where we choose $g^{+-}_{1,J}$ and $g^{++}_{1,J}$ to be couplings for states at $m_1^2=1$, and choose $\Lambda^2=1.2$, assuming there are no isolated states in between.

To bound $(g^{+-}_{1,J})^2/f_{0,0}$ with $J=J_1^{+-}$, we pose the following SDP problem
\begin{align}
\label{eq:SDPB}
    \text{Minimize:}& && a,\nonumber\\
    \text{While maintaining:}& && a-1+m_1^4\sum_i b_iN_i^{+-}(m_1^2,J_1^{+-})\geq0\nonumber\\
    & && a +m_1^4\sum_i b_iN_i^{+-}(m_1^2,J)\geq0,\quad\forall J<J_1^{+-},\,J\in\mathcal{S}_{+-}\nonumber\\
    & && a +m_1^4\sum_i b_iN_i^{++}(m_1^2,J)\geq0,\quad\forall J\leq J_1^{++},\,J\in\mathcal{S}_{++}\nonumber\\
    & && \frac{a}{\mu^2}+\sum_i b_iN_i^{X}(\mu,J)\geq0,\quad \forall\mu\geq\Lambda^2,\,J\in\mathcal{S}_X,\,X=++,+-.
\end{align}
A similar optimization problem can be formulated for bounding $(g^{++}_{1,J})^2/f_{0,0}$ with $J=J_1^{++}$.

The SDPB parameters we use to obtain the data points in Figures \ref{fig:+-firstisolatedstate} and \ref{fig:++firstisolatedstate} are
\begin{itemize}
    \item We include all null constraints with scale factor $k\leq k_{\text{max}}$, with $k_{\text{max}}=3,\dots,15$.
    \item In \eqref{eq:SDPB} we impose positivity for all spins $J\in\mathcal{S}_X$ up to some maximum $J_{\text{max}}$, which depends on the number of null constraints included. For $k_{\text{max}}\leq8$, $J_{\text{max}}=300$ is sufficient for convergence. For larger $k_{\text{max}}$ we gradually increase $J_{\text{max}}$ until the bound converges, with typical values including 500, 700, and 1000. We also impose positivity in the $J\to\infty$ limit.
    \item We use a floating point precision of 2048 bits, with a maximum number of iterations fixed at 20,000. All precision thresholds are set to $10^{-16}$.
\end{itemize}

\subsection{Sequential mass constraints with $G>0$}
\label{sapp:rung}

We now turn to the numerical test of Figure \ref{fig:gapnumerics}. Unlike the photon case with $G=0$ above, the graviton pole forbids a forward-limit expansion of the twice-subtracted dispersion relations. We therefore treat it at leading logarithmic order, as in ~\cite{Caron-Huot:2021rmr}. The relation that sees the pole is smeared over a range of momentum transfer, other null constraints are used in the forward limit.

We take $h=2$ and $\alpha=2$, and work in units with a UV cutoff $\Lambda^2=1$. Below $\Lambda^2$ the only massive state is a single isolated $+-$-channel spin-four state at $m_4^2=\Lambda^2/R$. 

The graviton pole appears only in the twice-subtracted relations. We use the improved sum rule \eqref{eq:improvedsumrule} which we write again with the explicit isolated state assumptions, 
\begin{align}
\label{eq:improveddispersion}
    -\frac{8\pi G}{t}=m_4^8(g_{1,4}^{+-})^2\mathcal{C}^{+-}_{\text{imp},2,2,t}(m_4^2,4)+\left\langle \mathcal{C}^{++}_{\text{imp},2,2,t}(\mu,J)\right\rangle_{++}^{\Lambda}+\left\langle \mathcal{C}^{+-}_{\text{imp},2,2,t}(\mu,J)\right\rangle_{+-}^{\Lambda}.
\end{align}
Avoiding $t=0$, we instead write $t=-p^2$ and integrate \eqref{eq:improveddispersion} over the range $p_{\text{min}}\leq p\leq \Lambda$, weighted by the function $\psi(p)$
\begin{equation}
\psi(p)=\sum_{n=1}^{20}a_n\Big(1-\frac{p^2}{\Lambda^2}\Big)p^n.
\end{equation}
The graviton contribution is cut at $p_{\min}=m_{\rm IR}$, which gives $8\pi G\,(a_1\log(\Lambda/m_{\rm IR})+\text{finite})$. At leading logarithmic order only $8\pi G\,a_1\log(\Lambda/m_{\rm IR})$ survives. All couplings are therefore in units of $8\pi G \log(\Lambda/m_{\rm IR})$. We set $p_{\text{min}}=0$ for all other integrals.

During the optimization, we will also impose the constraints $(\beta_\phi)^2\geq 0$ and $(\beta_{R^3})^2\geq 0$. For this we need their dispersive representations,
\begin{align}
    &(\beta_\phi)^2=m_4^2(g_{1,4}^{+-})^2+\left\langle\frac{1}{\mu^3}\right\rangle_{+-}^{\Lambda}-\left\langle\frac{1}{\mu^3}\right\rangle_{++}^{\Lambda},\\
    &(\beta_{R^3})^2=\frac{(g_{1,4}^{+-})^2}{m_4^2}+\left\langle\frac{21-\mathcal{J}^2}{\mu^5}\right\rangle_{+-}^{\Lambda}-\left\langle\frac{\mathcal{J}^2}{\mu^5}\right\rangle_{++}^{\Lambda}.
\end{align}

To bound $(g_{1,4}^{+-})^2m_4^8/(8\pi G\log(\Lambda/m_{\text{IR}}))$, we pose the following SDP problem 
\begin{align}
\label{eq:SDPB2}
    \text{Minimize:}& && a_1,\nonumber\\
    \text{While maintaining:}& && \int_{p_{\text{min}}}^\Lambda \dd p \psi(p) \mathcal{C}^{+-}_{\text{imp},2,2,-p^2}(m_4^2,4)-1+\sum_i b_iN_i^{+-}(m_4^2,4)-\frac{x_{\phi}}{m_4^6}-\frac{x_{R^3}}{m_4^{10}}\geq0,\nonumber\\
    & && \int_{p_{\text{min}}}^\Lambda \dd p \psi(p) \mathcal{C}^{+-}_{\text{imp},2,2,-p^2}(\mu,J)+\sum_i b_iN_i^{+-}(\mu,J)-\frac{x_\phi}{\mu^3}-x_{R^3}\frac{21-\mathcal{J}^2}{\mu^5}\geq0,\nonumber\\
    & &&\qquad\qquad\qquad\qquad\qquad\forall \mu\geq \Lambda^2, \,J\in\mathcal{S}_{+-},\nonumber\\
    & && \int_{p_{\text{min}}}^\Lambda \dd p \psi(p) \mathcal{C}^{++}_{\text{imp},2,2,-p^2}(\mu,J)+\sum_i b_iN_i^{++}(\mu,J)+\frac{x_\phi}{\mu^3}+x_{R^3}\frac{\mathcal{J}^2}{\mu^5}\geq0,\nonumber\\
    & &&\qquad\qquad\qquad\qquad\qquad\forall \mu\geq \Lambda^2, \,J\in\mathcal{S}_{++},\nonumber\\
    & && \int_{p_{\text{min}}}^\Lambda \dd p\psi(p)J_0(bp)\geq 0,\quad \forall b\geq 0,
\end{align}
and keeping $x_\phi,x_{R^3}\geq 0$. Here the last positivity condition comes from the fixed impact parameter regime $b=(2J+1)/\sqrt{\mu}$ as $\mu\to\infty$. Positivity is imposed:
\begin{itemize}
\item on the continuum, for all spins $J\le60$ on $100$ masses in $\Lambda^2\le\mu\le400\Lambda^2$ (uniform in $1/\mu$), and for sparse spins up to $J=300$ on $40$ masses;
\item as $J\to\infty$ at fixed $\mu$, through polynomial positivity of the parts that grow with $J$;
\item at $\mu=\infty$, on an impact-parameter grid $0\le b\le200/\Lambda$ with step $1/8$;
\item for $b>200/\Lambda$, through the $2\times2$ polynomial-matrix condition on the large-$b$ expansion~\cite{Caron-Huot:2021rmr}.
\end{itemize}

Kernels are computed with $510$ significant digits. SDPB~\cite{Simmons-Duffin:2015qma,Landry:2019qug} runs at $1024$ bits of precision, with duality-gap, primal-error and dual-error thresholds of $10^{-30}$ and at most $5000$ iterations. 

We bound $(g_{1,4}^{+-})^2m_4^8/(8\pi G \log(\Lambda/m_{\text{IR}}))$ and collect the data into Figure \ref{fig:gapnumerics} for the following values of $R$ and $k_{\text{max}}$,
\begin{itemize}
\item $R\in\{3,4,4.5,5,6,8\}$,
\item $k_{\max}=8,10,12,14$.
\end{itemize}

\end{document}

%% file: figures/Experimentalplot.tex
\begin{tikzpicture}[
  x=1.90cm,y=.95cm,
  axis/.style={black,line width=.8pt,-{Stealth[length=5.5pt]}},
  tick/.style={black,line width=.65pt},
  axis label/.style={font=\small,inner sep=1pt},
  state label/.style={font=\footnotesize,inner sep=1.2pt},
  stroke/.style={line width=1.15pt,line cap=round},
  pics/state/.style args={#1/#2}{code={
    \draw[stroke,#1] (-2.6pt,2.6pt) -- (2.6pt,-2.6pt);
    \draw[stroke,#2] (-2.6pt,-2.6pt) -- (2.6pt,2.6pt);
  }},
  pics/pp/.style={state=ppchannel/ppchannel},
  pics/pm/.style={state=pmchannel/pmchannel},
  pics/both/.style={state=ppchannel/pmchannel},
  pics/unresolved/.style={state=unknownchannel/unknownchannel},
  pics/smcbound/.style={state=boundcolor/boundcolor},
  pics/candidate/.style={code={
    \draw[boundcolor,fill=white,line width=1pt,line join=round]
      (0,3pt) -- (3pt,0) -- (0,-3pt) -- (-3pt,0) -- cycle;
  }}
]
  \colorlet{ppchannel}{blue!82!black}
  \colorlet{pmchannel}{red!82!black}
  \colorlet{unknownchannel}{black!58}
  \colorlet{boundcolor}{green!55!black}
  \def\axisend{9}
  \def\axistop{6.80}

  \def\lowmassstates{%
    parapositronium/.00102199, pion/.1349768, sigma/.475, kaons/.497611, eta/.547862,
    etaprime/.95778, ascalar/.980, fscalar/.990}
  \foreach \id/\m in \lowmassstates {
    \coordinate (\id) at ({\m*\m},0);
  }
  \def\higherstates{%
    fthirteen/1.350/0/pp, afourteen/1.439/0/pp,
    etafourteen/1.476/0/pp, fseventeen/1.723/0/pp,
    etaseventeen/1.751/0/pp, xscalar/2.539/0/pp, etacharm/2.98409/0/pp,
    ftwelve/1.2754/2/both, athirteen/1.3182/2/both,
    fprime/1.5173/2/pm, fsixteen/1.571/2/unresolved,
    aseventeen/1.706/2/pm, fseventeenfive/1.755/2/pm, feighteen/1.815/2/pm,
    etaTwo/1.842/2/pp, fnineteen/1.936/2/pm,
    anineteen/2.050/2/unresolved, ftwothree/2.297/2/pm,
    ffour/2.018/4/pm}
  \foreach \id/\m/\j/\kind in \higherstates {
    \coordinate (\id) at ({\m*\m},\j);
  }

  \draw[axis] (0,0) -- ({\axisend+.12},0);
  \node[axis label,anchor=north east] at (\axisend,-.53)
    {$m^2\;[\mathrm{GeV}^2]$};
  \draw[axis] (0,0) -- (0,\axistop) node[above left=1pt] {$J$};
  \foreach \j in {0,...,6} {
    \draw[tick] (0,\j) ++(-2.6pt,0) -- ++(5.2pt,0);
    \node[axis label,left=4pt] at (0,\j) {$\j$};
  }
  \foreach \n in {1,...,\axisend} {
    \draw[tick] (\n,0) -- ++(0,-3.7pt);
    \node[axis label,below=4pt] at (\n,0) {$\n$};
  }

  \node[state label,below right=3pt] at (pion) {$\pi^0$};
  \node[state label,above=4pt,xshift=5pt] at (sigma) {$f_0(500)$};
  \node[state label,above=4pt] at (fscalar) {$f_0(980)$};
  \node[state label,above=4pt] at (ftwelve) {$f_2(1270)$};
  \node[state label,above=4pt] at (ffour) {$f_4(2050)$};
  \foreach \id/\m in \lowmassstates { \pic at (\id) {pp}; }
  \foreach \id/\m/\j/\kind in \higherstates { \pic at (\id) {\kind}; }

  \def\smcTwoMass{1.270}
  \def\smcFourMass{2.050}
  \coordinate (bound-three) at ({((\smcTwoMass+\smcFourMass)/2)^2},3);
  \pic at (bound-three) {smcbound};
  \node[state label,above=4pt] at (bound-three) {$\tau_{3}^{+-}$};
  \coordinate (bound-six) at ({(2*\smcFourMass-\smcTwoMass)^2},6);
  \pic at (bound-six) {smcbound};
  \node[state label,above=4pt] at (bound-six) {$\tau_{6}^{+-}$};

  \coordinate (a-three) at ({1.875^2},3);
  \pic at (a-three) {candidate};
  \node[state label,above=4pt] at (a-three) {$a_3(1875)$};

  \coordinate (f-six) at ({2.470^2},6);
  \pic at (f-six) {candidate};
  \node[state label,above=4pt] at (f-six) {$f_6(2510)$};

  \foreach \x/\y/\kind/\descr in {
    .26/6.45/pp/{\(++\)-channel},
    .26/6.02/pm/{\(+-\)-channel},
    .26/5.59/both/{Both helicities reported},
    2.45/6.45/unresolved/{Helicity unresolved},
    2.45/6.02/smcbound/{SMC threshold bound},
    2.45/5.59/candidate/{Unconfirmed \(\gamma\gamma\) coupling}
  } {
    \pic at (\x,\y) {\kind};
    \node[state label,right=6pt] at (\x,\y) {\descr};
  }
\end{tikzpicture}

%% file: figures/ChewFrautschi.tex
\newcommand{\cutoffchannel}{X}
\newcommand{\spinlevel}[1]{2h\ifnum#1>0\relax+#1\fi}

\begin{tikzpicture}[
  x=1cm, y=.94cm,
  axis/.style={black, line width=.8pt, -{Stealth[length=6pt]}},
  tick/.style={black, line width=.7pt},
  top label/.style={above=5pt, inner sep=0pt, font=\small},
  axis label/.style={inner sep=0pt, font=\small},
  pics/state/.style={code={
    \draw[#1,line width=1.15pt,line cap=round]
      (-2.5pt,-2.5pt) -- (2.5pt,2.5pt)
      (-2.5pt,2.5pt) -- (2.5pt,-2.5pt);
  }}
]
  \colorlet{pmchannel}{red!82!black}
  \colorlet{ppchannel}{blue!82!black}
  \def\cutoffposition{11.65}
  \def\axisend{13.35}
  \def\axistop{7.15}
  \def\firstspinrow{1.2} 

  \fill[red!15] (\cutoffposition,0) rectangle (\axisend,\axistop);
  \draw[pmchannel,line width=1pt] (\cutoffposition,0) -- (\cutoffposition,\axistop);

  \draw[axis] (0,0) -- (\axisend,0) node[right=4pt] {$m^2$};
  \draw[axis] (0,0) -- (0,\axistop) node[above left=2pt] {$J$};
  \node[axis label,left=7pt] at (0,0) {$0$};
  \node[axis label,left=7pt] at (0,{.5*\firstspinrow}) {$\vdots$};
  \foreach \k in {0,...,5} {
    \draw[tick] (0,{\firstspinrow+\k}) ++(-3pt,0) -- ++(6pt,0);
    \node[axis label,left=7pt] at (0,{\firstspinrow+\k}) {$\spinlevel{\k}$};
  }

  \foreach \x/\p/\helicities/\ink/\offsets/\haszero in {
    0.95/1/{+-}/pmchannel/{0}/0,
    2.80/1/{++}/ppchannel/{0}/1,
    5.00/2/{+-}/pmchannel/{0,1,2}/0,
    7.50/3/{+-}/pmchannel/{0,2,3,4}/0,
    9.55/2/{++}/ppchannel/{0,2,4}/1%
  } {
    \draw[tick] (\x,0) ++(0,-3.5pt) -- ++(0,7pt);
    \ifnum\haszero=1\relax
      \pic at (\x,0) {state=\ink};
    \fi
    \foreach \k in \offsets {
      \pic at (\x,{\firstspinrow+\k}) {state=\ink};
    }
    \pgfmathtruncatemacro{\topoffset}{max(\offsets)}
    \node[top label] at (\x,{\firstspinrow+\topoffset}) {$J_{\p}^{\helicities}$};

    \node[axis label,below=8pt] (mass) at (\x,0) {$(m_{\p}^{\helicities})^2$};
    \node[axis label,below=3pt of mass] (eq) {\rotatebox{90}{$=$}};
    \node[axis label,below=3pt of eq] {$\tau_{\spinlevel{\topoffset}}^{\helicities}$};
  }

  \draw[tick] (\cutoffposition,0) ++(0,-3.5pt) -- ++(0,7pt);
  \node[axis label,below=8pt] (cutoff) at (\cutoffposition,0)
    {$\vphantom{(m_1^{+-})^2}\Lambda^2$};
  \node[axis label,below=3pt of cutoff] (eq-cutoff) {\rotatebox{90}{$=$}};
  \node[axis label,below=3pt of eq-cutoff] {$\tau_{\ell\geq 2h+5}^{\cutoffchannel}$};
\end{tikzpicture}

%% file: figures/spectralplot.tex
\begin{tikzpicture}[
  >={Stealth[length=5pt]},
  axis/.style={black, line width=.7pt},
  singularity/.style={red!75!black, line width=.95pt, line cap=round},
  singularity label/.style={
    text=red!75!black, inner sep=1pt, font=\footnotesize
  },
  branch cut/.style={
    singularity, decorate,
    decoration={snake, amplitude=1.4pt, segment length=6pt}
  },
  mass marker/.style={green!53!black, line width=1pt, line cap=round},
  mass label/.style={text=green!53!black, inner sep=1pt, font=\footnotesize},
  contour/.style={blue!75!black, line width=.95pt, line cap=round},
  contour arrow/.style={contour, -{Stealth[length=6pt,width=4.5pt]}},
  pics/pole/.style={code={
    \draw[singularity]
      (-2.4pt,-2.4pt) -- (2.4pt,2.4pt)
      (-2.4pt,2.4pt) -- (2.4pt,-2.4pt);
  }}
]

\def\lefttip{-7.4}
\def\righttip{7.0}
\def\axisheight{3.65}
\def\axisdepth{1.18}
\def\leftthreshold{-6.48}
\def\rightthreshold{5.75}
\def\leftouterpole{-4.55}
\def\rightouterpole{4.21}
\def\leftmassmarker{-2.97}
\def\rightmassmarker{2.59}
\def\crossedpole{0.55}
\def\labelbaseline{-0.78}
\def\contourheight{0.34}
\def\originradius{0.29}
\def\diagramtitle{\mathcal{A}^{h}_{+-+-}}
\def\planevariable{s}
\def\massivepoles{
  \leftouterpole/{-t-(m_{n^{++}}^{++})^2},
  -1.43/{-t-(m_1^{++})^2},
   1.16/{(m_1^{+-})^2},
  \rightouterpole/{(m_{n^{+-}}^{+-})^2}
}

\pgfmathsetmacro{\leftmidpole}{(\leftouterpole+\leftmassmarker)/2}
\pgfmathsetmacro{\rightmidpole}{(\rightouterpole+\rightmassmarker)/2}
\pgfmathsetmacro{\leftarrowposition}{(\lefttip+\leftmidpole)/2}
\pgfmathsetmacro{\rightarrowposition}{(\righttip+\rightmidpole)/2}

\coordinate (left-tip)  at (\lefttip,0);
\coordinate (right-tip) at (\righttip,0);
\coordinate (left-cut-end)  at ([xshift=7pt]left-tip);
\coordinate (right-cut-end) at ([xshift=-7pt]right-tip);

\draw[axis,<->] (0,-\axisdepth) -- (0,\axisheight);
\draw[axis] (\leftthreshold,0) -- (\rightthreshold,0);
\draw[axis,->] (left-cut-end) -- (left-tip);
\draw[axis,->] (right-cut-end) -- (right-tip);
\draw[branch cut] (\leftthreshold,0) -- (left-cut-end);
\draw[branch cut] (\rightthreshold,0) -- (right-cut-end);

\draw[contour] (\lefttip,\contourheight) -- (\leftmidpole,\contourheight)
  arc[start angle=90,end angle=-90,radius=\contourheight]
  -- (\lefttip,-\contourheight);
\draw[contour] (\righttip,-\contourheight) -- (\rightmidpole,-\contourheight)
  arc[start angle=270,end angle=90,radius=\contourheight]
  -- (\righttip,\contourheight);
\foreach \x in {\leftarrowposition,\rightarrowposition} {
  \draw[contour arrow] (\x,\contourheight) -- +(0.30,0);
  \draw[contour arrow] (\x,-\contourheight) -- +(-0.30,0);
}

\draw[contour] (0,0) circle[radius=\originradius];
\draw[contour arrow] (0.05,\originradius) -- (-0.15,\originradius);

\foreach \x/\cutlabel in {
  \leftthreshold/{-t-\Lambda^2}, \rightthreshold/{\Lambda^2}
}{
  \draw[singularity] (\x,-.12) -- (\x,.12);
  \node[singularity label,anchor=base] at (\x,\labelbaseline) {$\cutlabel$};
}

\foreach \x/\masslabel in {
  \leftmassmarker/{-t-(m^{++})^2}, \rightmassmarker/{(m^{+-})^2}
}{
  \draw[mass marker] (\x,-.12) -- (\x,.12);
  \node[mass label,above=11pt] at (\x,0) {$\masslabel$};
}

\foreach \x/\polelabel in \massivepoles {
  \pic at (\x,0) {pole};
  \node[singularity label,anchor=base] at (\x,\labelbaseline) {$\polelabel$};
}
\pic at (\leftmidpole,0) {pole};
\pic at (\rightmidpole,0) {pole};
\pic at (0,0) {pole};
\pic at (\crossedpole,0) {pole};
\node[singularity label,anchor=south east] at (-.30,.36) {$0$};
\node[singularity label,above=10pt] at (\crossedpole,0) {$-t$};
\foreach \x in {\leftmassmarker,\rightmassmarker} {
  \node[singularity label,anchor=base,font=\large]
    at (\x,\labelbaseline) {$\cdots$};
}

\node[anchor=north east,minimum size=13pt,inner sep=2pt,
      outer sep=0pt,font=\large]
  (plane-label) at (\righttip,\axisheight) {$\planevariable$};
\draw[axis] (plane-label.north west) -- (plane-label.south west)
  -- (plane-label.south east);
\node[anchor=base east,inner sep=0pt,font=\large]
  at ([xshift=-12pt]plane-label.base west) {$\diagramtitle$};
\end{tikzpicture}

%% file: figures/SMCNumerics.tex
    \usepgfplotslibrary{fillbetween}
    \definecolor{curveblue}{HTML}{0072B2}
\definecolor{curveorange}{HTML}{C95000}
\definecolor{curvegreen}{HTML}{007E64}
\definecolor{curvepurple}{HTML}{87388C}
\colorlet{curveblend}{red!50!teal!70!black}

\pgfplotsset{
  curve/.style={line width=1pt},
  first curve/.style={
    red, mark=*, mark size=2pt,
    mark options={solid, fill=red, line width=0.85pt},
  },
  second curve/.style={
    curveorange, mark=diamond*, mark size=2pt,
    mark options={solid, fill=orange, line width=0.85pt, xscale=1.3333},
  },
  third curve/.style={
   blue, mark=square*, mark size=2pt,
    mark options={solid, fill=blue, line width=0.85pt},
  },
  fourth curve/.style={
    teal!70!black, mark=*, mark size=2pt,
    mark options={solid, fill=teal!70!black, line width=0.45pt},
  },
}
\begin{tikzpicture}
\begin{axis}[
  scale only axis, width=13.5cm, height=7.6cm,
  xmin=0, xmax=20, ymin=2, ymax=16,
  xlabel={$\tau_{\ell}^{+-}/\tau_4^{+-}$}, ylabel={$\ell$},
  ylabel style={rotate=-90},
  xtick={0,2,...,20}, ytick={2,4,...,16},
  grid=major, major grid style={draw=black!12},
  axis line style={draw=black!65},
  tick style={draw=black!65},
  tick align=outside,
  clip marker paths=false,
  legend columns=2,
  legend cell align=left,
  legend style={
    at={(0.98,0.04)}, anchor=south east, draw=none, font=\small,
    /tikz/every even column/.append style={column sep=1.25em},
  },
]
  \addplot[curve,red,domain=2:20,samples=201,name path=bluecurve,forget plot]
    {2*(-3+2*sqrt(2)+sqrt(x))/(sqrt(2)-1)};
  \addplot[curve,orange,domain=1:20,samples=201,forget plot]
    {2*sqrt(x)+2};
  \addplot[curve,blue,domain=1:20,samples=2,forget plot]
    {2*x+2};
  \addplot[curve,teal!70!black,domain=2:20,samples=201,name path=purplecurve,forget plot]
    {2*ln(x)/ln(2)+4};

  \addplot[fill=curveblend,fill opacity=0.20,draw=none,forget plot]
    fill between[of=bluecurve and purplecurve];

  \addlegendimage{curve,first curve}
  \addlegendentry{$\sqrt{\tau}$ SMC}
  \addlegendimage{curve,second curve}
  \addlegendentry{Forward-anchored}
  \addlegendimage{curve,third curve}
  \addlegendentry{Linear}
  \addlegendimage{curve,fourth curve}
  \addlegendentry{$\log(\tau)$ SMC}
  
  \addplot[only marks,first curve,forget plot] coordinates {
    (2,6)
    ({(2*sqrt(2)-1)^2},8)
    ({(3*sqrt(2)-2)^2},10)
    ({(4*sqrt(2)-3)^2},12)
    ({(5*sqrt(2)-4)^2},14)
    ({(6*sqrt(2)-5)^2},16)
  };
  \addplot[only marks,second curve,forget plot] coordinates {
    (1,4) (4,6) (9,8) (16,10)
  };
  \addplot[only marks,third curve,forget plot] coordinates {
    (1,4) (2,6) (3,8) (4,10) (5,12) (6,14) (7,16)
  };
  \addplot[only marks,fourth curve,forget plot] coordinates {
    (2,6) (4,8) (8,10) (16,12)
  };
\end{axis}
\end{tikzpicture}

%% file: figures/mixedChewFrautschi.tex
\begin{tikzpicture}[
  x=1cm, y=1.03cm,
  axis/.style={black, line width=.8pt, -{Stealth[length=6pt]}},
  tick/.style={black, line width=.7pt},
  spin label/.style={anchor=south, inner sep=0pt, yshift=5pt, font=\small},
  mass label/.style={anchor=north, inner sep=0pt, yshift=-8pt, font=\small},
  stacked label/.style={font=\small, inner sep=0pt, outer sep=0pt},
  pics/state/.style={code={
    \draw[#1,line width=1.1pt,line cap=round]
      (-2.5pt,-2.5pt) -- (2.5pt,2.5pt)
      (-2.5pt,2.5pt) -- (2.5pt,-2.5pt);
  }}
]
  \def\axisbase{1}
  \def\axistop{8.1}
  \def\cutoffposition{11.55}
  \def\axisend{13.2}
  \colorlet{bluechannel}{blue!82!black}
  \colorlet{redchannel}{red!82!black}
  \colorlet{greenchannel}{green!61!black}

  \newif\ifhatchedcutoff
  \hatchedcutofffalse
  \ifhatchedcutoff
    \foreach \y in {1.20,2.62,4.04,5.46,6.88} {
      \draw[redchannel,line width=.9pt]
        ({\cutoffposition+.16},\y) -- ++(.90,.95);
    }
  \else
    \fill[red!15] (\cutoffposition,\axisbase) rectangle (\axisend,\axistop);
  \fi
  \draw[redchannel,line width=1pt]
    (\cutoffposition,\axisbase) -- (\cutoffposition,\axistop);

  \draw[axis] (0,\axisbase) -- (\axisend,\axisbase)
    node[anchor=west,xshift=4pt] {$m^2$};
  \draw[axis] (0,\axisbase) -- (0,\axistop)
    node[anchor=south east,xshift=-4pt] {$J$};
  \foreach \j in {2,...,7} {
    \draw[tick] ([xshift=-3pt]0,\j) -- ([xshift=3pt]0,\j);
    \node[anchor=east,inner sep=0pt,xshift=-7pt,font=\small] at (0,\j) {$\j$};
  }

  \foreach \x/\massindex/\helicities/\spins/\ink [count=\columnindex] in {
     .95/1/{h,+-}/{2}/bluechannel,
    2.75/1/{h,-h}/{4}/redchannel,
    4.86/3/{h,+-}/{2,3,5,6}/bluechannel,
    7.00/2/{h',+-}/{4,5,6}/greenchannel,
    9.45/2/{h,-h}/{4,5,7}/redchannel%
  } {
    \draw[tick] ([yshift=-3pt]\x,\axisbase) -- ([yshift=3pt]\x,\axisbase);
    \node[mass label] (mass-\columnindex) at (\x,\axisbase)
      {$(m_{\massindex}^{\helicities})^2$};
    \foreach \j in \spins {
      \pic at (\x,\j) {state=\ink};
    }
    \pgfmathsetmacro{\highestspin}{max(\spins)}
    \node[spin label] at (\x,\highestspin) {$J_{\massindex}^{\helicities}$};
  }
  \draw[tick] ([yshift=-3pt]\cutoffposition,\axisbase)
    -- ([yshift=3pt]\cutoffposition,\axisbase);
  \node[mass label] at (\cutoffposition,\axisbase) {$\Lambda^2$};

  \foreach \columnindex/\secondmass/\thirdmass in {
    2/{m_2^{h,+-}}/{m_1^{h',+-}},
    5/{m_4^{h,+-}}/{m_3^{h',+-}}%
  } {
    \node[stacked label,below=3pt of mass-\columnindex] (first-equals)
      {\rotatebox{90}{$=$}};
    \node[stacked label,below=3pt of first-equals] (second-mass)
      {$\bigl(\secondmass\bigr)^2$};
    \node[stacked label,below=3pt of second-mass] (second-equals)
      {\rotatebox{90}{$=$}};
    \node[stacked label,below=3pt of second-equals]
      {$\bigl(\thirdmass\bigr)^2$};
  }
\end{tikzpicture}

%% file: figures/kinematics.tex
\begin{tikzpicture}[
  momentum/.style={line width=1.05pt, line cap=round,
    -{Straight Barb[length=5.5pt,width=5pt]}, shorten >=3.5pt},
  leg label/.style={inner sep=2pt}
]
  \def\scatteringangle{45} 
  \def\leglength{3.7cm}
  \def\angleradius{1.05cm}

  \coordinate (O) at (0,0);
  \coordinate (p1) at (180:\leglength);
  \coordinate (p2) at (0:\leglength);
  \coordinate (p3) at ({180+\scatteringangle}:\leglength);
  \coordinate (p4) at (\scatteringangle:\leglength);

  \foreach \leg in {p1,p2,p3,p4}
    \draw[momentum] (\leg) -- (O);

  \node[leg label,above right] at (p1) {$p_1,\lambda_1$};
  \node[leg label,above]       at (p2) {$p_2,\lambda_2$};
  \node[leg label,below]       at (p3) {$p_3,\lambda_3$};
  \node[leg label,right]       at (p4) {$p_4,\lambda_4$};

  \draw[line width=.65pt] (0:\angleradius)
    arc[start angle=0,end angle=\scatteringangle,radius=\angleradius];
  \node at ({\scatteringangle/2}:{\angleradius+9pt}) {$\theta$};
\end{tikzpicture}